\documentclass[11pt]{article}
\usepackage{amsmath}
\usepackage{amsthm}
\newtheorem{theorem}{Theorem}[section]

\newtheorem{corollary}[theorem]{Corollary}
\newtheorem{lemma}[theorem]{Lemma}
\theoremstyle{plain}
      \newtheorem{assumption}{Assumption}
\usepackage{hyperref}
\usepackage{wasysym}
\usepackage[font=footnotesize]{caption}
\usepackage[T1]{fontenc}
\usepackage{latexsym}
\usepackage[english]{babel}
\usepackage{cite}
\usepackage{enumerate}
\usepackage[shortlabels]{enumitem}
\pdfoutput=1
\usepackage[utf8]{inputenc}
\usepackage{dsfont}
\usepackage{diagbox}
\usepackage{amsfonts}
\usepackage{mathtools}
\allowdisplaybreaks[4]         
\usepackage{amssymb}
\usepackage{euscript}     
\usepackage{braket}
\usepackage{amssymb}
\usepackage{starfont}
\usepackage{color,soul}         
\usepackage{braket}
\usepackage{tensor}        
\usepackage{amsthm}
\usepackage{graphicx}
\usepackage{slashed}
\usepackage{leftidx}
\usepackage{subfigure}
\usepackage{bbm}
\usepackage{empheq}
\usepackage[dvipsnames]{xcolor}
\usepackage{tikz}                                                    
\colorlet{figreg}{blue!60!black}\colorlet{figregfill}{blue!12}       
\colorlet{figbig}{green!45!black}\colorlet{figbigfill}{green!10}     
\colorlet{figord}{red!70!black}                                      
\colorlet{figdis}{orange!80!black}\colorlet{figdisfill}{orange!15}   
\tikzset{figball/.style={fill=figregfill,draw=figreg,thick},
         figbig/.style={fill=figbigfill,draw=figbig,thick},
         figtwist/.style={draw=figdis,very thick,densely dashed},
         figframe/.style={draw=black!35},
         figface/.style={draw,thick,rounded corners=4pt,align=center,inner sep=4pt},
         figsimplex/.pic={\filldraw[fill=figregfill,draw=figreg,thick] (-0.38,-0.26) -- (0.38,-0.26) -- (0,0.4) -- cycle;
                          \fill (-0.38,-0.26) circle (1.5pt) (0.38,-0.26) circle (1.5pt) (0,0.4) circle (1.5pt);},
         figdisk/.pic={\filldraw[fill=figdisfill,draw=figdis,very thick] (0,0.04) circle (0.34);}}
\definecolor{outerspace}{rgb}{0.25, 0.29, 0.3}
\definecolor{scarlet}{rgb}{1.0, 0.13, 0.0}
\definecolor{princetonorange}{rgb}{1.0, 0.56, 0.0}
\definecolor{WildStrawberry}{rgb}{1.0, 0.26, 0.64}
\definecolor{rossocorsa}{rgb}{0.83, 0.0, 0.0}
\definecolor{navyblue}{rgb}{0.0, 0.0, 0.5}
\usepackage[numbers,sort&compress]{natbib}  
\usepackage{float}
\usepackage[paper=a4paper,margin=1in]{geometry}
\newtheorem{defi}[theorem]{Definition}

\newtheorem{prop}[theorem]{Proposition}

\usepackage{titlesec}

\newcommand{\req}[1]{(\ref{#1})} 
\renewcommand{\req}[1]{eq.~(\ref{#1})}

\newcommand{\la}{\lambda}

\pdfoutput=1
\usepackage{amsmath}
\usepackage{color}
\usepackage{amsfonts}
\usepackage{amssymb}
\usepackage{graphicx}
\usepackage{geometry}
\usepackage{amssymb,epsfig,subfigure}
\usepackage{amssymb}
\usepackage{hyperref}
\usepackage{comment}
\usepackage[font=footnotesize]{caption}
\usepackage[T1]{fontenc}
\usepackage[utf8]{inputenc}
\usepackage{latexsym}

\usepackage{cancel}

\usepackage[numbers,sort&compress]{natbib}  
\usepackage{float}

\usepackage{dsfont}
\usepackage{diagbox}

\usepackage{mathtools}
\allowdisplaybreaks[4]

\usepackage{euscript}     
\usepackage{braket}
\usepackage{starfont}
\usepackage{color,soul}         
\usepackage{tensor}        
\usepackage{amsthm}

\usepackage{slashed}
\usepackage{leftidx}
\usepackage{bbm}

\makeatletter
\renewcommand\section{\@startsection {section}{1}{\z@}%
                                 {-3.5ex \@plus -1ex \@minus -.2ex}
                                   {2.3ex \@plus.2ex}%
                                   {\normalfont\large\bfseries}}
\renewcommand\subsection{\@startsection{subsection}{2}{\z@}%
                                   {-3.25ex\@plus -1ex \@minus -.2ex}%
                                     {1.5ex \@plus .2ex}%
                                     {\normalfont\bfseries}}
\renewcommand\subsubsection{\@startsection{subsubsection}{3}{\z@}%
                                   {-3.25ex\@plus -1ex \@minus -.2ex}%
                                     {1.5ex \@plus .2ex}%
                                     {\normalfont\itshape}}
\makeatother

\def\pplogo{\vbox{\kern-\headheight\kern -29pt
\halign{##&##\hfil\cr&{\ppnumber}\cr\rule{0pt}{2.5ex}&\ppdate\cr}}}
\makeatletter
\def\ps@firstpage{\ps@empty \def\@oddhead{\hss\pplogo}%
  \let\@evenhead\@oddhead 
}
\def\maketitle{\par
 \begingroup
 \def\thefootnote{\fnsymbol{footnote}}
 \def\@makefnmark{\hbox{$^{\@thefnmark}$\hss}}
 \if@twocolumn
 \twocolumn[\@maketitle]
 \else \newpage
 \global\@topnum\z@ \@maketitle \fi\thispagestyle{firstpage}\@thanks
 \endgroup
 \setcounter{footnote}{0}
 \let\maketitle\relax
 \let\@maketitle\relax
 \gdef\@thanks{}\gdef\@author{}\gdef\@title{}\let\thanks\relax}
\makeatother

\numberwithin{equation}{section}

\newcommand\eea{\end{eqnarray}}
\newcommand\bea{\begin{eqnarray}}

\def\la{\langle}
\def\ra{\rangle}
\def\beq{\begin{equation}}
\def\eeq{\end{equation}}

\def\la{\langle }
\def\ra{\rangle }
\newcommand{\be}{\begin{equation}}
\newcommand{\ee}{\end{equation}}
\newcommand{\ba}{\begin{align}}
\newcommand{\ea}{\end{align}}
\newcommand{\bg}{\begin{gather}}
\newcommand{\eg}{\end{gather}}
\newcommand{\bseq}{\begin{subequations}}
\newcommand{\eseq}{\end{subequations}}

\renewcommand{\t}{\tilde}

\usepackage{hyperref}
\hypersetup{
    colorlinks,
    citecolor=rossocorsa,
    filecolor=navyblue,
    linkcolor=navyblue,
    urlcolor=navyblue
}

\newcommand{\dg}{^{\dagger}}                         
\newcommand{\one}{\mathds{1}}
\newcommand{\id}{\mathrm{id}}
\DeclareMathOperator{\Hom}{Hom}

\DeclareMathOperator{\Ad}{Ad}
\newcommand{\gen}[1]{\langle #1\rangle}               
\newcommand{\Sym}{\mathcal{S}}                        
\newcommand{\stat}{\epsilon}                           
\newcommand{\opp}{{\rm opp}}                        
\newcommand{\cT}{\mathcal{T}}                         
\newcommand{\ib}{\bar\iota}
\newenvironment{aside}{\par\noindent\textit{Aside.}\ }{{\unskip\nobreak\hfil\penalty50\hskip1em\null\nobreak\hfil$\triangleleft$\parfillskip=0pt\finalhyphendemerits=0\par}}
\begin{document} 

\begin{titlepage}

\begin{center}

\phantom{ }
\vspace{3cm}
\begin{center}
{\bf \Large{Three faces of symmetry}}
\end{center}
\vskip 0.5cm
Javier M. Mag\'an
\vskip 0.05in
\small{ \textit{Instituto de Física Teórica IFT-UAM/CSIC,}}
\vskip -.4cm
\small{\textit{c/ Nicolás Cabrera 13, Universidad Autónoma de Madrid, 28049, Madrid, Spain}}

\small{ \textit{Instituto Balseiro, Centro At\'omico Bariloche}}
\vskip -.4cm
\small{\textit{ 8400-S.C. de Bariloche, R\'io Negro, Argentina}}

\begin{abstract}

We discuss three faces of symmetry and their relations within local relativistic quantum physics. These faces are the generalized symmetry and Doplicher-Haag-Roberts (DHR)  categories, and the Haag duality violations.  Our main unifying observation is that the existence of a generalized order parameter associated with a region $R$, intrinsically defined as an operator violating Haag duality, generates a DHR sector in the region and, at the same time, a topological map in the complementary region $R'$.  Therefore the DHR and symmetry categories (their fusion rules and $F$ matrices) can be derived from the order parameters and their OPE. In particular we show that the symmetry category of a region is equivalent to the DHR category of the complementary region, with opposite product, and is the Morita dual of the DHR category of the region itself. This provides a natural basis for the generalized Landau paradigm, linking in an intrinsic manner order parameters and symmetries.

\end{abstract}

\vspace{-.5cm}

\end{center}

\small{\vspace{5.0 cm}\noindent 
javier.magan@ift.csic.es
}

\end{titlepage}

\setcounter{tocdepth}{1}

{\parskip = .4\baselineskip \tableofcontents}
\newpage


\section{Introduction}\label{SecI}

There are three first-principles approaches to symmetries in local relativistic quantum physics, one that starts from the superselection sectors (SS) and, in the algebraic approach, gives the Doplicher-Haag-Roberts (DHR) category of endomorphisms  \cite{Doplicher:1971wk,Doplicher:1973at,doplicher1990there}, one based on the symmetry category \cite{Gaiotto:2014kfa}, motivated by topological Euclidean field theory approaches and string theory, and one based on Haag duality violations \cite{Casini:2020rgj,Casini:2021zgr,Casini:2025lfn}, which rests on basic features of the net of operator algebras. Our objective is to describe the precise relations between these three faces of symmetry, and ultimately provide a simple unified view. Let us start by briefly describing each face.

\noindent \textbf{The DHR category:} The DHR approach \cite{Doplicher:1971wk,Doplicher:1973at,doplicher1990there} starts from the analysis of the SS of the theory that satisfy a particular locality criterion. The original criterion was that the SS is indistinguishable from the vacuum, when considered outside of a sufficiently large ball-shaped region.  A very simple argument shows that such a SS can be equivalently described by a localized endomorphism of the observables. In what follows, and in a convenient abuse of language, we will call such an endomorphism ``a DHR sector''. This simple but key observation brings fusion category theory to the center of the analysis: endomorphisms can be composed and added in direct sums, there is a canonical criterion of irreducibility, and DHR sectors can therefore be decomposed into irreducible ones. Also, in the context of relativistic local quantum physics, each DHR sector of finite statistics has a conjugate sector. Finally, assuming the ``transportability'' of DHR sectors, which intuitively says that the localization ball can be moved freely without altering the nature of the sector, it was shown that the DHR category is necessarily symmetric in $d>1$ spatial dimensions, meaning certain intertwining spaces of the fusion category provide unitary representations of the permutation group, while it is braided in $d=1$, meaning certain intertwining spaces of the fusion category provide unitary representations of the braid group. These results, using only the basic postulates of relativity, quantum mechanics and locality, explain the existence of the fermion-boson alternative in $d>1$, and the possibility of more general anyon statistics in $d=1$. Furthermore, the question about statistics becomes entangled and inseparable from the one about the internal symmetries of the theory, leading to the Doplicher-Roberts reconstruction theorem \cite{doplicher1990there}, which constructs the charged fields, with Bose or Fermi commutation relations, and classifies the possible global internal symmetries in terms of compact groups for $d>1$ spatial dimensions.

\noindent \textbf{The symmetry category:} This approach was famously put forward in \cite{Gaiotto:2014kfa}, and it has recently seen a large burst of attention, see recent reviews on the subject \cite{McGreevy:2022oyu,Schafer-Nameki:2023jdn,Brennan:2023mmt,Bhardwaj:2023kri,Shao:2023gho,Costa:2024wks}. It builds over a long history of developments, which can be traced back to the seminal contribution by 't Hooft \cite{tHooft:1977nqb}, where he introduced the disorder parameter for confinement, and understood the fixed commutation relations with the Wilson loop \cite{PhysRevD.10.2445}. The symmetry category approach is a new powerful generalization of the concept of symmetry in QFT, where it was noticed that symmetries might act on multidimensional objects, and that they can be very elegantly defined as ``topological operators'' in the theory. The defining property of such a topological operator is that ``they can be freely moved over spacetime'', unless they cross a charged operator. As for the DHR sectors, which need not be automorphisms, it was soon realized that the abstract definition of symmetry operators, whose only defining feature is being ``topological'', does not force the operator to be invertible. In particular, it is usually assumed (see \cite{McGreevy:2022oyu,Schafer-Nameki:2023jdn,Brennan:2023mmt,Bhardwaj:2023kri,Shao:2023gho,Costa:2024wks}) that such operators form a fusion category of some type, including groups but more general structures as well. One of the main strengths of this approach rests on its versatility, as it can be readily applied to disparate systems, ranging from topological field theories to local quantum many-body systems, with or without relativistic invariance. Particularly known examples of this versatility are the formulation of gauging in two dimensions \cite{Bhardwaj:2017xup}, new approaches to selection rules in two-dimensional RG flows \cite{Chang:2018iay}, and a simple formulation of two-group symmetries \cite{Cordova:2018cvg,Benini:2018reh}.  

\noindent \textbf{Haag duality violations:} This approach was initiated in Refs. \cite{Casini:2020rgj,Casini:2021zgr}, as a natural generalization of the ideas put forward in \cite{Casini:2019kex} concerning the imprint of internal symmetries in entanglement entropy. Such contributions noticed a subtle mismatch between two well-known ideas of ``locality'' in local relativistic quantum physics, namely the idea that operators supported in large chunks of spacetime are generated by operators supported in smaller chunks, and the idea that operators at spatial distance commute. These two notions can be given different names, with the first one being ``additivity'' of the operator algebras, and the second one being ``causality''. Although it is tempting to think that both notions should coincide in realistic (non-pathological) QFTs, it turns out that many of the most interesting examples are characterized by how these two notions do differ. The central observation of \cite{Casini:2020rgj,Casini:2021zgr} is that the operators that create this tension between the two notions are operators ``violating Haag duality'' in a certain spacetime region, and that these operators serve as an intrinsic definition of generalized order/disorder parameters. That there is an intimate relation between this algebraic approach and the symmetry category approach was noticed already in \cite{Casini:2020rgj,Casini:2021zgr} in the context of pure non-abelian gauge theories, where the fact that the gluons are charged forces the Haag duality violating operators to be labeled by a discrete abelian group, and the commutation relations between such operators are fixed, paralleling the description in terms of generalized symmetries \cite{Gaiotto:2014kfa}.

\noindent \textbf{This contribution:} In this three-face context, there are various problems and obscure areas to clarify. With respect to the first approach, it lacks a proper generalization, and subsequent analysis, to localization regions different from balls (double-cones), paralleling the generalization developed within the symmetry category. While higher form generalized symmetries or spontaneously broken symmetry scenarios do not give rise to SS, the structure of localized transportable endomorphisms (DHR category) is more fundamental and generalizes to these cases as well \cite{Casini:2025lfn}. Relatedly, it is important to understand, given a QFT, how to derive the generalized DHR category. With respect to the second, while the definition of symmetry category is clear in the topological field theory scenario (given that everything is topological there), it is less clear how to define the symmetry category within local relativistic quantum mechanics and, to our knowledge, there is no general procedure to derive such a category/mathematical structure from the theory itself. Put differently, given such a local theory, there should be a protocol to derive the category.  This parallels the case of the first approach. Moreover, and related to this issue, in the standard formulation it is not obvious which objects of the category should be considered simple or irreducible. Finally, with respect to the third, it is unclear what the precise relation between such order parameters and the DHR and symmetry categories is. In particular, order parameters generally satisfy an OPE, and it has been difficult in the past to relate such OPE structure to fusion category theory.

Given this context, the main outcomes below are: unraveling the  precise connections between these three faces; the derivation of the generalized DHR and symmetry categories from the order parameters (the Haag duality violations); the clarification of the subtle distinction between the symmetry category, the OPE of the topological maps, and the OPE of the operators that generate the topological maps. These results follow from a simple driving idea/observation:

\begin{quote}

        \vspace{0.5em}
        \large\textit{A generalized order parameter associated with a region $R$ creates a generalized DHR sector in region $R$ and a topological map in the complementary region $R'$. This way, the order/disorder parameters and their OPE determine the generalized DHR/symmetry categories, with their fusion rules and $F$ matrices.}
        \vspace{0.5em}
 \end{quote}

\noindent Here the OPE is understood as an identity between operators, with coefficients in the additive algebra. Its numerical coefficients alone constrain the $F$ matrices through a bootstrap equation, but in general they do not determine them (section \ref{SecIIIF}).

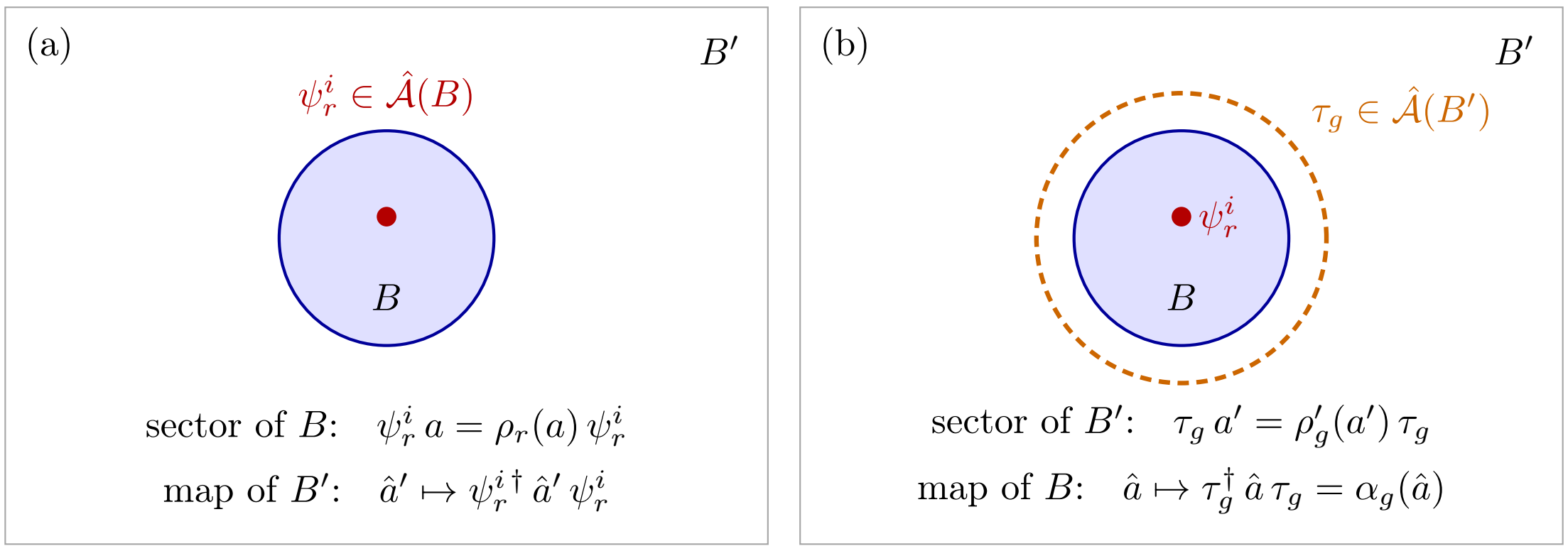
\begin{figure}[ht]
\centering
\begin{tikzpicture}[>=stealth,every node/.style={font=\small}]
\begin{scope}
\draw[figframe] (-0.35,-2.6) rectangle (6.75,2.4);
\node[anchor=north west] at (-0.3,2.35) {(a)};
\draw[figball] (3.2,0.25) circle (1.0);
\node at (3.2,-0.3) {$B$};
\node at (6.3,2.0) {$B'$};
\fill[figord] (3.2,0.45) circle (2.6pt);
\node[text=figord] at (3.2,1.6) {$\psi_r^i\in\hat{\cal A}(B)$};
\node at (3.2,-1.5) {sector of $B$:\quad $\psi_r^i\,a=\rho_r(a)\,\psi_r^i$};
\node at (3.2,-2.1) {map of $B'$:\quad $\hat a'\mapsto\psi_r^{i\,\dagger}\,\hat a'\,\psi_r^i$};
\end{scope}
\begin{scope}[xshift=7.4cm]
\draw[figframe] (-0.35,-2.6) rectangle (6.75,2.4);
\node[anchor=north west] at (-0.3,2.35) {(b)};
\draw[figball] (3.2,0.25) circle (1.0);
\node at (3.2,-0.3) {$B$};
\node at (6.3,2.0) {$B'$};
\fill[figord] (3.2,0.45) circle (2.6pt);
\node[text=figord] at (3.55,0.45) {$\psi_r^i$};
\draw[figtwist] (3.2,0.25) circle (1.35);
\node[text=figdis] at (5.25,1.45) {$\tau_g\in\hat{\cal A}(B')$};
\node at (3.2,-1.5) {sector of $B'$:\quad $\tau_g\,a'=\rho'_g(a')\,\tau_g$};
\node at (3.2,-2.1) {map of $B$:\quad $\hat a\mapsto\tau_g\dg\,\hat a\,\tau_g=\alpha_g(\hat a)$};
\end{scope}
\end{tikzpicture}
\caption{The main statement and the doubling of the structure for a ball $B$ in a phase where a finite group $G$ is completely broken (example (A) of section \ref{SecII}). (a) A charged field of the ball: an order parameter of $B$. (b) A twist on a shell around the ball: a disorder parameter of $B'$.}
\label{fig:oneball}
\end{figure}

\noindent Figure \ref{fig:oneball} illustrates this statement in the paradigmatic example of a symmetry, a finite group $G$ spontaneously broken, for a region formed by a single ball $B$. A charged field $\psi_r^i$ of the ball (panel (a)) is an order parameter in the sense of Landau. It commutes with the neutral operators outside the ball, so it is a non-local operator of $B$. It creates the sector $\rho_r$ of the neutral algebra ${\cal A}(B)$, and it implements the topological map $\psi_r^{i\,\dagger}(\cdot)\,\psi_r^i$ of the complementary region $B'$, under which the twists are charged. A twist $\tau_g$, a unitary localized in a shell around the ball whose adjoint action $\tau_g\dg(\cdot)\,\tau_g$ is the group element $g$ on the ball (panel (b)), is a disorder parameter of $B'$. It creates a sector of ${\cal A}(B')$, and it implements the symmetry $\alpha_g$ on the ball, under which the charged fields transform. The order parameter and the symmetry thus come together, and each of them plays a second role in the other region: this is the doubling of the structure discussed in section \ref{SecVI}. The statement holds for any region with a Haag duality violation. A second example, two balls with an unbroken symmetry, is described in section \ref{SecII}. In a quantum field theory with local degrees of freedom each of the three faces gives rise to the other two, and the three come with a topological element, the transportability of the non-local operators, which makes the structures depend only on the topology of the region (section \ref{SecV}).

\noindent \textbf{Previous work:} Apart from the works mentioned above, this work is inspired by related previous work on some of these subjects. First we have the seminal work on subfactor theory applied to QFT by Longo and Rehren \cite{Longo:1994xe}, where the topological nature of symmetry is made precise within the rigorous concept of standard net of inclusions. Our notion of transportability \cite{Casini:2025lfn} is the natural generalization of this idea and it matches perfectly the notion of an operator being topological, as we prove below. Second we have Ref. \cite{Kawahigashi:1999jz} on the relation between Haag duality violations and DHR theory in $2d$ rational conformal nets. Third we have an insightful recent series of articles by Bischoff, Del Vecchio and Giorgetti \cite{Bischoff:2016jmy,Bischoff:2020iac,Bischoff:2021snn,Bischoff:2022fxf}, where completely positive bimodular maps were classified under certain restrictions in the context of subfactor theory. This analysis is very relevant for the notion of generalized symmetries since it provides the right set of ideas to develop, and indeed it explains some of the non-invertible symmetries in $2d$ chiral nets. From a mathematical perspective, our work can be seen as a generalization of those ideas that removes these restrictions and allows us to describe the generic algebra of topological maps, which goes beyond hypergroups and their double-cosets. From a physical perspective, our work points out the commutant origin of completely positive bimodular maps, allowing a precise understanding of generalized symmetries that in principle covers a wide range of scenarios (including non-diagonal completions in $2d$ CFTs and other more mundane scenarios). Let us comment here that a conceptually similar approach to non-invertible symmetries, i.e. as quantum operations on local systems was described more recently by Okada and Tachikawa \cite{Okada:2024qmk}. Fourth we have work by Ahmad, Klinger, and Wang \cite{ahmad2026facesnoninvertiblesymmetries}, and by Molina-Villaplana, Sierra and Zhang \cite{Molina-Vilaplana:2025vzt}, where relations between these three faces are also considered. Finally, there is very recent related work on lattice systems by  Seifnashri and Shao \cite{seifnashri2026noninvertiblequantumcellularautomata}, asking for the structure of non-invertible symmetries, framing those as quantum channels as well, and relating them to the existence of circuit defects. Here we notice that genuinely charged operators, the order parameters, also generate topological maps. The manner in which we write the operator is not the relevant feature in our discussion. What will be relevant is the intrinsic feature of being an operator that violates Haag duality in a certain region.

\noindent \textbf{Comments on assumptions:} We work within the assumptions of \cite{Casini:2025lfn}, to which we refer for a discussion of each of them. Sections \ref{SecII} to \ref{SecIV} use only four, stated in section \ref{SecII}: locality, type III factors, strong additivity (with the irreducibility of the net) and finite index. Topological transportability enters only in section \ref{SecV}. The split property and essential duality are not used explicitly; they enter through the examples, e.g. in the existence of the twists. The set is not intended to be optimal. Most are common in the algebraic approach to QFT. Indeed, the assumptions are a generalization to higher dimensions of the notion of complete rationality for chiral conformal nets \cite{Kawahigashi:1999jz}. The only addition is the notion of topological transportability, which is at the core of this discussion, as we describe below. We expect these assumptions to hold in e.g. CFTs, QFTs defined by perturbing CFTs with relevant operators, asymptotically free gauge theories. But we note that  most of the ideas do not depend on this setting, and we expect them to generalize, for example to lattice many-body systems. The mathematical advantage of being in the relativistic scenario is that it leads to subfactors of type III algebras, allowing a full understanding of the different faces. We comment on generalizations (e.g. non-irreducible subfactors and lattice models) in the discussion. The framework concerns symmetries that leave untouched a subalgebra of the maximal algebra of a region, which is what produces an inclusion and its Haag duality violation. Charges that act non-trivially on all the local operators leave nothing fixed: the higher conserved charges of integrable models act on the stress tensor, and so do the spacetime symmetries. They define no subfactor, so our ideas do not apply.

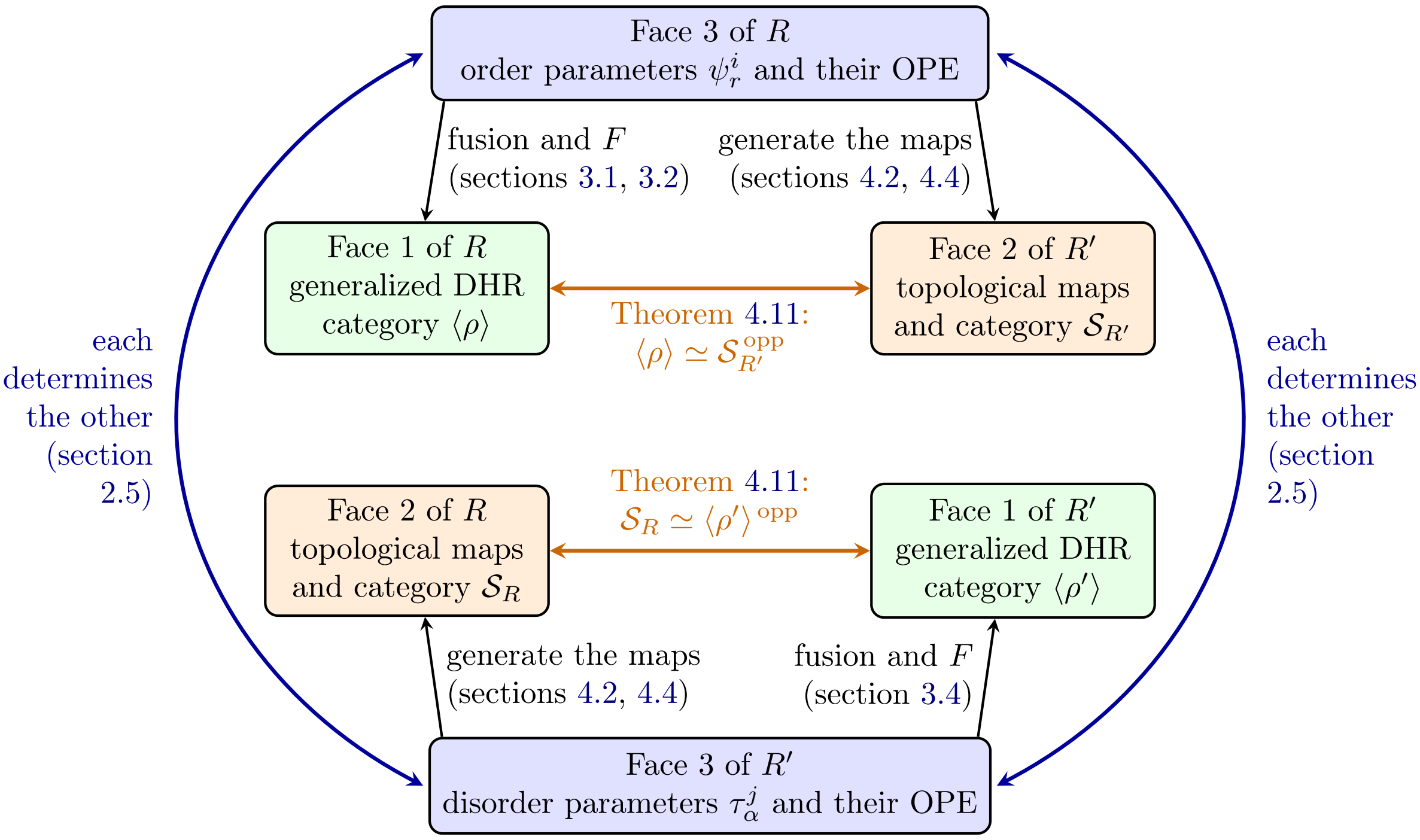
\begin{figure}[ht]
\centering
\begin{tikzpicture}[>=stealth,every node/.style={font=\small}]
\def\ra{5.9}\def\rb{4.8}\def\t{57.5}
\draw[<->,very thick,figreg] (\t:\ra cm and \rb cm) arc[start angle=\t,end angle=-\t,x radius=\ra cm,y radius=\rb cm];
\draw[<->,very thick,figreg] (180-\t:\ra cm and \rb cm) arc[start angle=180-\t,end angle=180+\t,x radius=\ra cm,y radius=\rb cm];
\node[text=figreg,align=left,anchor=west] at (\ra+0.12,0) {each\\ determines\\ the other\\ (section\\ \ref{SecIIcomp})};
\node[text=figreg,align=right,anchor=east] at (-\ra-0.12,0) {each\\ determines\\ the other\\ (section\\ \ref{SecIIcomp})};
\node[figface,fill=figregfill,minimum width=6.15cm] (N) at (0,{\rb*sin(\t)}) {Face 3 of $R$\\ order parameters $\psi_r^i$ and their OPE};
\node[figface,fill=figregfill,minimum width=6.15cm] (S) at (0,{-\rb*sin(\t)}) {Face 3 of $R'$\\ disorder parameters $\tau_\alpha^j$ and their OPE};
\node[figface,fill=figbigfill,text width=2.85cm] (UL) at (-3.35,1.45) {Face 1 of $R$\\ generalized DHR\\ category $\gen\rho$};
\node[figface,fill=figdisfill,text width=2.85cm] (UR) at (3.35,1.45) {Face 2 of $R'$\\ topological maps\\ and category $\Sym_{R'}$};
\node[figface,fill=figdisfill,text width=2.85cm] (LL) at (-3.35,-1.45) {Face 2 of $R$\\ topological maps\\ and category $\Sym_{R}$};
\node[figface,fill=figbigfill,text width=2.85cm] (LR) at (3.35,-1.45) {Face 1 of $R'$\\ generalized DHR\\ category $\gen{\rho'}$};
\draw[->,thick] ([xshift=1.5mm]N.south west) -- node[right,align=left] {fusion and $F$\\ (sections \ref{SecIIIlayers}, \ref{SecIIIF})} ([xshift=2mm]UL.north);
\draw[->,thick] ([xshift=-1.5mm]N.south east) -- node[left,align=right] {generate the maps\\ (sections \ref{SecIVtwo}, \ref{SecIVext})} ([xshift=-2mm]UR.north);
\draw[->,thick] ([xshift=1.5mm]S.north west) -- node[right,align=left] {generate the maps\\ (sections \ref{SecIVtwo}, \ref{SecIVext})} ([xshift=2mm]LL.south);
\draw[->,thick] ([xshift=-1.5mm]S.north east) -- node[left,align=right] {fusion and $F$\\ (section \ref{SecIIIdual})} ([xshift=-2mm]LR.south);
\draw[<->,very thick,figdis] (UL.east) -- node[below,text=figdis,align=center] {Theorem \ref{thmcentral}:\\ $\gen\rho\simeq\Sym_{R'}^{\,\opp}$} (UR.west);
\draw[<->,very thick,figdis] (LL.east) -- node[above,text=figdis,align=center] {Theorem \ref{thmcentral}:\\ $\Sym_R\simeq\gen{\rho'}^{\,\opp}$} (LR.west);
\end{tikzpicture}
\caption{The three faces of symmetry of a region $R$ and of its complement $R'$, with the sections where their relations are derived.}
\label{fig:faces}
\end{figure}

\noindent \textbf{Structure of the article:} Section~\ref{SecII} introduces the third approach and the basics of subfactor theory. This approach is introduced first since it follows from the locality principles themselves. Section~\ref{SecIII} discusses how to derive from it the ``generalized DHR categories''. In particular, we describe how to derive the fusion and the $F$ (associativity) matrices, and how the $R$ (braiding) matrices arise from the HDV of different regions. Section~\ref{SecIV} contains the main results. There we introduce the topological maps, the unital completely positive (ucp) bimodule maps attached to a Haag duality violation, as the right notion of generalized symmetry. We find the canonical category associated to such maps, the OPE of such maps, and various equivalent forms for them. In particular we highlight one already envisioned in Refs. \cite{Casini:2020rgj,Casini:2021zgr}, namely that generalized symmetries (the topological maps) arise from the action of the Haag duality violations of one region on the Haag duality violations of the complementary region. Together with the previous results this will prove our main statement above. Along the way we unravel a subtle distinction between three different aspects that are usually considered one and the same, namely:  the symmetry category, the OPE of topological maps, and the OPE of the generators of the maps. Section~\ref{SecV} shows why the topological maps deserve their name, matching the topological nature of symmetries to the axiom of topological transportability. Finally section~\ref{SecVI} discusses how this framework provides the basis for the generalized Landau paradigm \cite{McGreevy:2022oyu}, linking in an intrinsic manner order parameters, DHR sectors and symmetries. The comments on the mathematics of the categories that are not needed to follow the derivation are marked as asides and end with the mark $\triangleleft$. The relations between the three faces are summarized in figure \ref{fig:faces}. Face 3, the Haag duality violation, appears at the top for $R$, as the order parameters and their OPE, and at the bottom for $R'$, as the disorder parameters and their OPE; each determines the other (section \ref{SecIIcomp}). The order parameters of $R$ determine the generalized DHR category $\gen\rho$ of $R$ (face 1), with its fusion rules and $F$ matrices, and they generate the topological maps of $R'$ (face 2 of $R'$). The disorder parameters do the same with the roles of the two regions exchanged. The horizontal arrows are Theorem \ref{thmcentral}: the symmetry category of each region is the generalized DHR category of the other region with the opposite product.

\section{Haag duality violations and subfactor theory}\label{SecII}

In this section we describe the approach put forward in \cite{Casini:2020rgj,Casini:2021zgr}. It arises unavoidably from first-principles considerations in local relativistic quantum mechanics, and it readily brings subfactor theory to the present discussion.  The starting point, following the axioms mentioned above, is a non-trivial net of algebras $\mathcal{A}(R)$, associated with a class of regions $R$ whose boundaries are tame, $(d-1)$-dimensional piecewise smooth hypersurfaces properly embedded in space (this simplifies the topological considerations), satisfying
\begin{assumption}\label{as:1}
  Locality: algebras for disjoint regions commute,
\be
R_1\cap R_2=\emptyset\, \implies {\cal A}(R_1)\subseteq ({\cal A}(R_2))'\,.
\ee
\end{assumption}
Interestingly, this assumption directly leads to the definition of the {\sl maximal algebra} $\hat{\cal A}(R)$ of a region $R$
\be
\hat{\cal A}(R)\equiv({\cal A}(R'))'\,.
\ee
Therefore, for any $R$ we have the inclusion
\be\label{HDV}
{\cal A}(R)\subseteq \hat{\cal A}(R)\,.
\ee
When ${\cal A}(R)= \hat{\cal A}(R)$ we say there is {\sl Haag duality} for $R$. On the other hand, in the strict inclusion scenario ${\cal A}(R)\subset \hat{\cal A}(R)$, we say  there is a Haag Duality Violation (HDV) for $R$. The operators in $\hat{\cal A}(R)$ that are not in ${\cal A}(R)$ are HDV operators (for $R$). Notice that if there is HDV for $R$ there is also HDV for $R'$, namely
\be
{\cal A}(R)\subset \hat{\cal A}(R)\Longleftrightarrow {\cal A}(R')\subset \hat{\cal A}(R')\;.
\ee
This is a direct consequence of von Neumann's double commutant theorem $({\cal A}(R))''={\cal A}(R)$.

So first-principles considerations on locality and causality leave open the possibility of certain subfactors \eqref{HDV} permeating the net of operator algebras. In principle one could classify them in full generality, but within relativistic quantum field theory they are further constrained by two expected properties. The first is the algebra type, namely

\begin{assumption}\label{as:2} Factor type.
${\cal A}(R)$ for non-trivial $R$ is a type III  factor.
 \end{assumption}
Evidence comes from free models and general derivations for wedges or balls, which give generically the unique type III$_1$ hyperfinite factor \cite{Longo:1979dw,buchholz1987universal,gabbiani1993operator,brunetti1993}, see also \cite{Witten:2018lha} for a recent review.

This minimal structure already leads to the study of irreducible subfactors, namely those for which $({\cal A}(R))'\cap \hat{\cal A}(R)=\mathbb{C}$. A reducible subfactor can be reduced to irreducible ones with the minimal projections of the relative commutant $({\cal A}(R))'\cap\hat{\cal A}(R)$; we comment on this case in section \ref{SecVI}. But in any case, within the relativistic context there is another expected feature that directly leads to irreducible subfactors. This is

\begin{assumption}\label{as:7}
  Strong additivity: for any collection of regions $R_i, i\in I$,
\be
\vee_{i\in I} {\cal A}(R_i)=  {\cal A}({\rm int}(\overline{\cup_{i\in I} R_i}))\;.
\ee
\end{assumption}

This codifies the idea that operators can be formed by other operators with smaller support, and also that the algebra of a double cone can be produced by a set of smaller double cones covering the spatial ball at its base (a ``time slice axiom'' for bounded regions), see e.g. \cite{haag1962postulates,araki1964neumann,araki1963lattice} and see similar use in \cite{Kawahigashi:1999jz} for the case $d=1$. It is termed ``strong'' because it implies that the algebras of disjoint open regions with a common piece of their $(d-1)$-dimensional boundaries generate the algebra of a region without any gap in the common boundary. This property is suggested because smearing a field operator in a $(d-1)$-dimensional spatial surface is not enough to form an operator in Hilbert space.

Given strong additivity, we call an operator in ${\cal A}(R)$ an {\sl additive operator} of $R$. In contrast, the operators of $\hat{\cal A}(R)$ that are not additive in $R$, the HDV operators, will also be called \emph{non-local operators} of $R$.

From this assumption several other known properties follow, namely: isotony of additive algebras, $R_1\subseteq R_2\rightarrow {\cal A}(R_1)\subseteq {\cal A}(R_2)$; isotony of maximal algebras $R_1\subseteq R_2\rightarrow \hat{{\cal A}}(R_1)\subseteq \hat{{\cal A}}(R_2)$; (together with assumption~\ref{as:1} and the irreducibility of the net, ${\cal A}(R)\vee{\cal A}(R')=B({\cal H})$) ${\cal A}(R)$ are factors; algebras of disjoint regions have trivial intersection. Finally, it implies that the intersection of any family of maximal algebras is the maximal algebra of the intersection
\be
 \cap_{i\in I} \hat{{\cal A}}(R_i)=  \hat{{\cal A}}(\textrm{int}(\cap_{i\in I} R_i))\,.
\ee
Then $\hat{{\cal A}}(R')\cap \hat{{\cal A}}(R)=({\cal A}(R))'\cap \hat{{\cal A}}(R)=\mathbb{C}$,
and ${\cal A}(R)$ is an irreducible subfactor of $\hat{{\cal A}}(R)$.

The previous three assumptions are natural in the local relativistic framework. We now make one further assumption, for simplicity. It allows us to reach the conclusions with full rigor. Most of the constructions of this paper, such as the main statement quoted in the introduction, are not expected to depend on it; for example, we expect them to hold for the actions of compact groups. The assumption is

\begin{assumption}\label{as:index}
The inclusion ${\cal A}(R)\subseteq \hat{\cal A}(R)$ is of finite Jones-Kosaki-Longo index $\lambda_R$ \cite{Jones1983,KOSAKI1986123,Longo:1989tt}.
 \end{assumption}

Intuitively, this implies $\hat{\cal A}(R)$ is generated by ${\cal A}(R)$ and a finite set of non-local operators.

\begin{figure}[ht]
\centering
\begin{tikzpicture}[>=stealth,every node/.style={font=\small}]
\begin{scope}
\draw[figframe] (-0.35,-2.6) rectangle (6.75,2.4);
\node[anchor=north west] at (-0.3,2.35) {(a)};
\draw[figball] (1.5,0) circle (0.9);
\draw[figball] (4.9,0) circle (0.9);
\node at (1.5,-0.42) {$B_1$};
\node at (4.9,-0.42) {$B_2$};
\node at (3.2,2.0) {$R=B_1\cup B_2$};
\node at (6.3,2.0) {$R'$};
\draw[figord,thick,densely dotted] (1.78,0.26) .. controls (2.5,1.3) and (3.9,1.3) .. (4.62,0.26);
\fill[figord] (1.7,0.18) circle (2.6pt);
\draw[figord,thick,fill=white] (4.7,0.18) circle (2.6pt);
\node[text=figord] at (3.2,1.36) {$\psi_r\in\hat{\cal A}(R)$};
\node at (3.2,-1.5) {sector of $R$:\quad $\psi_r\,a=\rho_r(a)\,\psi_r$};
\node at (3.2,-2.1) {map of $R'$:\quad $\hat a'\mapsto\psi_r\dg\,\hat a'\,\psi_r$};
\end{scope}
\begin{scope}[xshift=7.4cm]
\draw[figframe] (-0.35,-2.6) rectangle (6.75,2.4);
\node[anchor=north west] at (-0.3,2.35) {(b)};
\draw[figball] (1.5,0) circle (0.9);
\draw[figball] (4.9,0) circle (0.9);
\node at (1.5,-0.42) {$B_1$};
\node at (4.9,-0.42) {$B_2$};
\node at (6.3,2.0) {$R'$};
\draw[figord,thick,densely dotted] (1.78,0.26) .. controls (2.5,1.3) and (3.9,1.3) .. (4.62,0.26);
\fill[figord] (1.7,0.18) circle (2.6pt);
\draw[figord,thick,fill=white] (4.7,0.18) circle (2.6pt);
\node[text=figord] at (3.75,1.3) {$\psi_r$};
\draw[figtwist] (1.5,0) circle (1.25);
\node[text=figdis] at (1.5,1.62) {$\tau_\alpha\in\hat{\cal A}(R')$};
\node at (3.2,-1.5) {sector of $R'$:\quad $\tau_\alpha\,a'=\rho'_\alpha(a')\,\tau_\alpha$};
\node at (3.2,-2.1) {map of $R$:\quad $\hat a\mapsto\tau_\alpha\dg\,\hat a\,\tau_\alpha$};
\end{scope}
\end{tikzpicture}
\caption{Example (B): a region formed by two balls, $R=B_1\cup B_2$, in a theory with a finite symmetry group $G$, unbroken, drawn as example (A) in figure \ref{fig:oneball}. (a) An order parameter of $R$: a charge in $B_1$ and its anticharge in $B_2$. (b) A disorder parameter of $R'$: a twist on a shell around $B_1$ (for non-abelian $G$, the neutral combination of the twists of a conjugacy class $\alpha$).}
\label{fig:twoballs}
\end{figure}
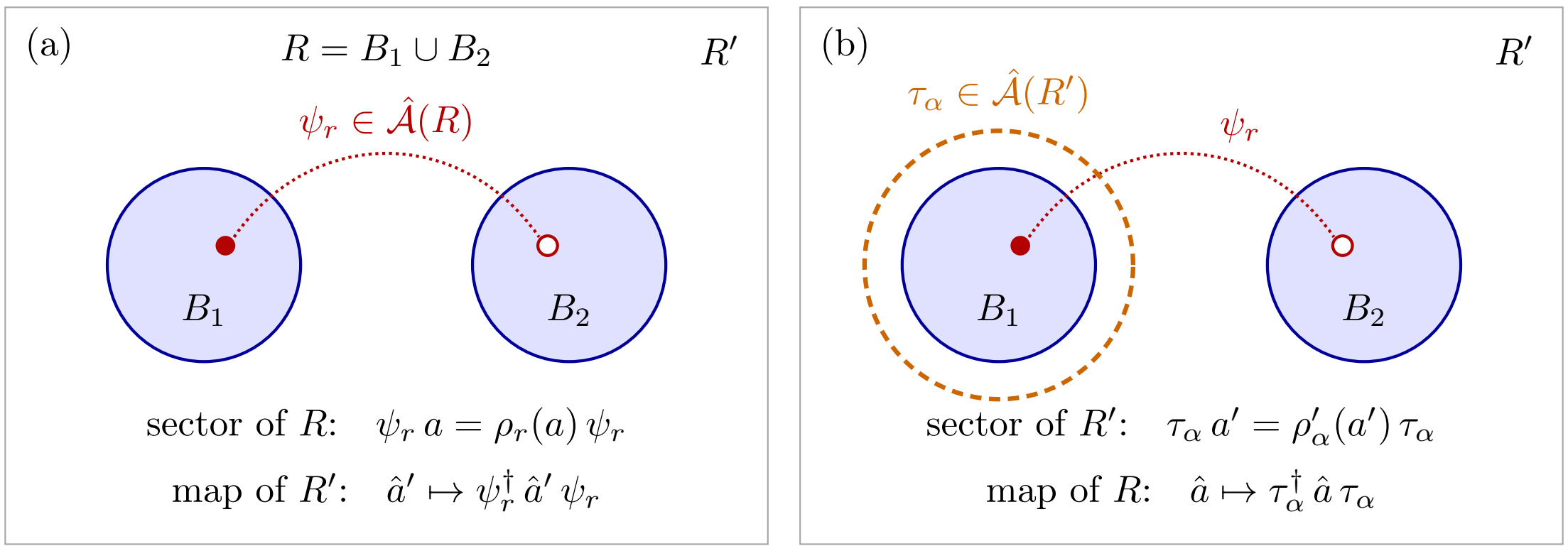

\noindent\textbf{Two examples.} It will help to keep two simple examples in mind, to which we return after the main constructions. (A) A single ball $B$ in a phase where a finite global symmetry group $G$ is spontaneously and completely broken. The charged fields of the ball commute with the neutral operators outside it, so they belong to $\hat{\cal A}(B)$, and ${\cal A}(B)$ is the subalgebra of the elements of $\hat{\cal A}(B)$ that are invariant under $G$ (\cite{Casini:2025lfn}, section 3.6). Example (A) is the inclusion of the fixed points of a finite group, the simplest inclusion of all, and every general statement below can be checked on it. (B) Two balls in a theory with the finite global symmetry group $G$, unbroken. The region is $R=B_1\cup B_2$, ${\cal A}(R)$ is generated by the neutral operators of the two balls, the non-local operators of $R$ are the neutral pairs formed by a charge in one ball and its anticharge in the other, and those of $R'$ are built from the twists, which implement the symmetry in one ball and not in the other (\cite{Casini:2019kex}; \cite{Casini:2020rgj}, section 2.1); for non-abelian $G$ only their sums over conjugacy classes are neutral. Example (A) is drawn in figure \ref{fig:oneball}, and example (B) in figure \ref{fig:twoballs}.

\subsection{General endomorphisms, intertwiners and the canonical endomorphism}\label{SecIIendo}

Assumptions \ref{as:1} to \ref{as:index} constitute the main working assumptions. In the context of QFT we further have a state, namely the vacuum $\vert \Omega\rangle$. This vacuum is a cyclic and separating vector for both algebras ${\cal A}(R)$ and $\hat{{\cal A}}(R)$.\footnote{By the Reeh-Schlieder property the vacuum is cyclic for ${\cal A}(R)$ and for ${\cal A}(R')$, and then it is cyclic and separating for ${\cal A}(R)$ and for $\hat{\cal A}(R)=({\cal A}(R'))'$. For an unbroken internal symmetry the balls have no HDV, and the symmetry is analyzed in two-ball regions, as in \cite{Kawahigashi:1999jz,Casini:2019kex}.}  To avoid burdening the notation, in what follows we omit the dependence on the region $R$, until it is really needed (only in section \ref{SecV}, when we discuss transportability). But one should keep in mind that everything we say is attached to a particular region. For a region $R$ we write ${\cal A}\equiv{\cal A}(R)$ for the additive algebra and $\hat{\cal A}\equiv\hat{\cal A}(R)=({\cal A}(R'))'$ for the maximal algebra. Elements are denoted $a\in{\cal A}$, $\hat a\in\hat{\cal A}$, $a'\in{\cal A}(R')$, $\hat a'\in\hat{\cal A}(R')$. All algebras are type III factors in a separable Hilbert space ${\cal H}$, the inclusion ${\cal A}\subset\hat{\cal A}$ is irreducible, and it has finite index $\lambda$. Defining $j(\cdot)\equiv J \,\cdot \, J$, and similarly  $\hat{j}(\cdot)\equiv \hat J \,\cdot \,\hat J$, where $J\equiv J_{{\cal A}(R)}$ and $\hat{J}\equiv J_{\hat{\cal A}(R)}$ are the modular conjugations associated with each algebra and the vector $|\Omega\rangle$, one can consider the {\sl canonical endomorphism} \cite{Longo:1989tt}, defined as
\be  \label{canon}
\gamma (\hat{{\cal A}})\equiv j\hat{j} (\hat{{\cal A}})\subset \mathcal{A}\;.
\ee
For the reader less familiar with modular theory: for an algebra ${\cal M}$ with a cyclic and separating vector there is an antiunitary operator $J_{\cal M}$, the modular conjugation of Tomita-Takesaki theory, with $J_{\cal M}\,{\cal M}\,J_{\cal M}={\cal M}'$; for the algebra of a wedge in the vacuum it is the CPT operator composed with a rotation \cite{Bisognano:1975ih}. This property is all we need. Since $\hat j$ maps $\hat{\cal A}$ onto $\hat{\cal A}'\subset{\cal A}'$, and $j$ maps ${\cal A}'$ onto ${\cal A}$, the composition $\gamma=j\hat j$ maps $\hat{\cal A}$ into ${\cal A}$: it ``pushes'' the large algebra into the small one.

This is an endomorphism for $\hat{{\cal A}}$ but it defines a \emph{dual} canonical endomorphism in the subalgebra $\mathcal{A}$ by restricting the action, $\rho\equiv\gamma\vert_{\mathcal A}$, with $\rho({\cal A})\subset\gamma(\hat{\cal A})\subset{\cal A}$. So the inclusion itself produces an endomorphism $\rho$ of ${\cal A}(R)$; its irreducible parts will be the generalized DHR sectors of $R$. Physically, $\rho$ is the list of all the charges that the non-local operators of $R$ can create, each counted with its multiplicity, as we will see in section \ref{SecIIorder}.

With the canonical endomorphism comes the language of endomorphisms and intertwiners, which we borrow from the theory of subfactors and of DHR sectors \cite{Longo:1989tt,Longo:1994xe,bischoff2015tensor}. It is the natural language for Haag duality violations. A non-local operator $\psi$ of a region does not commute with the additive operators, but it can be moved across them at the price of transforming them, $\psi\,a=\rho_r(a)\,\psi$. The map $\rho_r$ is an endomorphism of the additive algebra, and it is the charge carried by $\psi$; an operator with this property is called an intertwiner. All the structures of the paper, from the OPE of the order parameters to the topological maps, are written in terms of these two notions. We recall them now, with the few standard facts that we use.

An endomorphism $\mu$ of an algebra ${\cal M}$ is a map of ${\cal M}$ into itself that respects sums, products and adjoints. All endomorphisms are unital and normal. Physically, the endomorphisms are the generalized sectors. In the DHR analysis a charge localized in a region is described by an endomorphism of the observables that acts trivially outside the region, and the irreducible parts $\rho_r$ of $\rho$ play the same role for the non-local operators of $R$. For endomorphisms $\mu,\nu$ of ${\cal M}$, $\Hom(\mu,\nu)$ is the space of $t\in{\cal M}$ with $t\,\mu(m)=\nu(m)\,t$ for all $m\in{\cal M}$. These are the intertwiners, the operators that change the charge $\mu$ into the charge $\nu$. An endomorphism is irreducible when it cannot be split into simpler ones, and this has an intrinsic meaning, the triviality of the relative commutant: if $\mu$ is irreducible, $\Hom(\mu,\mu)=\mu({\cal M})'\cap{\cal M}=\mathbb{C}$, and $t\dg t'$ defines a scalar product in $\Hom(\mu,\nu)$. The product of two endomorphisms is their composition, which is the fusion of the two charges.

The dimension of $\mu$ is $d_\mu=[{\cal M}:\mu({\cal M})]^{1/2}$ \cite{Longo:1989tt}. This is the statistical dimension of the sector. The index $[{\cal M}:\mu({\cal M})]$ measures how much smaller the image $\mu({\cal M})$ is than ${\cal M}$, and it plays the role of a number of states: for the sector of a representation of a group, $d_\mu$ is the dimension of the representation. The dimension is multiplicative under composition \cite{Longo:1989tt}.

\subsection{The Q-system}\label{SecIIQ}

A reducible charge can be split into its irreducible parts, and charges can be added. Both operations are done with isometries (\cite{bischoff2015tensor}, section 2.1). The \emph{direct sum} of endomorphisms $\mu_i$ is $\mu(m)\equiv\sum_i s_i\,\mu_i(m)\,s_i\dg$, with isometries $s_i\in{\cal M}$ such that $s_i\dg s_j=\delta_{ij}\one$ and $\sum_i s_is_i\dg=\one$, which exist because ${\cal M}$ is of type III; a different choice of the $s_i$ changes $\mu$ by an inner automorphism, and $s_i\in\Hom(\mu_i,\mu)$. A \emph{decomposition} is the inverse operation. A family of orthogonal projections $p_i\in\Hom(\mu,\mu)$ with $\sum_ip_i=\one$ gives the endomorphisms $\mu_i(m)\equiv s_i\dg\mu(m)\,s_i$, with $s_i\in{\cal M}$ isometries such that $s_is_i\dg=p_i$, and $\mu$ is their direct sum. More generally, a subsector of $\nu$ is an endomorphism of the form $W\dg\nu(\cdot)W$, with $W\in{\cal M}$ an isometry such that $WW\dg\in\Hom(\nu,\nu)$: the projection $WW\dg$ selects a part of $\nu$, and $W$ presents this part again as an endomorphism of the whole algebra. The decomposition into irreducible sectors uses minimal projections. In an algebra of this type every non-zero projection is the range of an isometry, and this is what allows us to describe a sum of sectors, and each of its parts, with endomorphisms of the same algebra. The dimension is additive under direct sums \cite{Longo:1989tt}. This is the analogue of the decomposition of a tensor product of representations into irreducible ones, with the isometries $s_i$ in the role of the embeddings of each irreducible piece.

For finite index subfactors we have that the Jones-Kosaki-Longo index equals the dimensions of the canonical endomorphism and of its dual \cite{Longo:1994xe}, i.e. $d_{\gamma} =d_{\rho}=\lambda$. Since the dimension of an endomorphism is additive, this implies that both are finitely reducible
\be \label{decomp}
\gamma\simeq \oplus_{\alpha} n_{\alpha}\, \gamma_{\alpha}\,,\qquad\qquad\rho \simeq \oplus_r N_{r}\, \rho_{r} \;,
\ee
for some finite set of irreducible endomorphisms $\gamma_{\alpha}$ of $\hat{{\cal A}}$ and $\rho_{r}$ of $\mathcal{A}$, and where $n_{\alpha}$ and $N_{r}$ are some finite integer multiplicities.
In example (A), $\rho\simeq\oplus_r d_r\,\rho_r$, where $r$ runs over the irreducible representations of $G$ and each one appears as many times as its dimension, as in the regular representation, and $\gamma\simeq\oplus_{g\in G}\alpha_g$, the sum of the automorphisms of $\hat{\cal A}$ given by the group elements, each appearing once. The index is $\lambda=|G|=\sum_r d_r^2$ (\cite{Longo:1994xe}, sections 2.1 and 5; for $\gamma$, \cite{Bischoff:2020iac}, Propositions 9.2 and 9.3, together with Corollary \ref{corext} below). So $\rho$ knows the charges and $\gamma$ knows the symmetry, a first glimpse of the main statement of the introduction. In this example the two algebras of self-intertwiners are also simple. Since $\gamma$ is the sum of $|G|$ inequivalent automorphisms, each appearing once, $\Hom(\gamma,\gamma)\simeq\mathbb{C}^{|G|}$ is commutative, with one minimal projection for each group element: it is the algebra of functions on $G$. Since each $\rho_r$ appears $d_r$ times in $\rho$, $\Hom(\rho,\rho)\simeq\oplus_r M_{d_r}(\mathbb{C})$, which is the group algebra of $G$. The two algebras have the same dimension, $\sum_rd_r^2=|G|$. This is not a coincidence: in general $\sum_\alpha n_\alpha^2=\sum_rN_r^2$ (section \ref{SecIIIdual}), and in section \ref{SecIVfourier} the two algebras will appear as the two sides of a Fourier transform, which for a group is the Fourier transform on $G$.

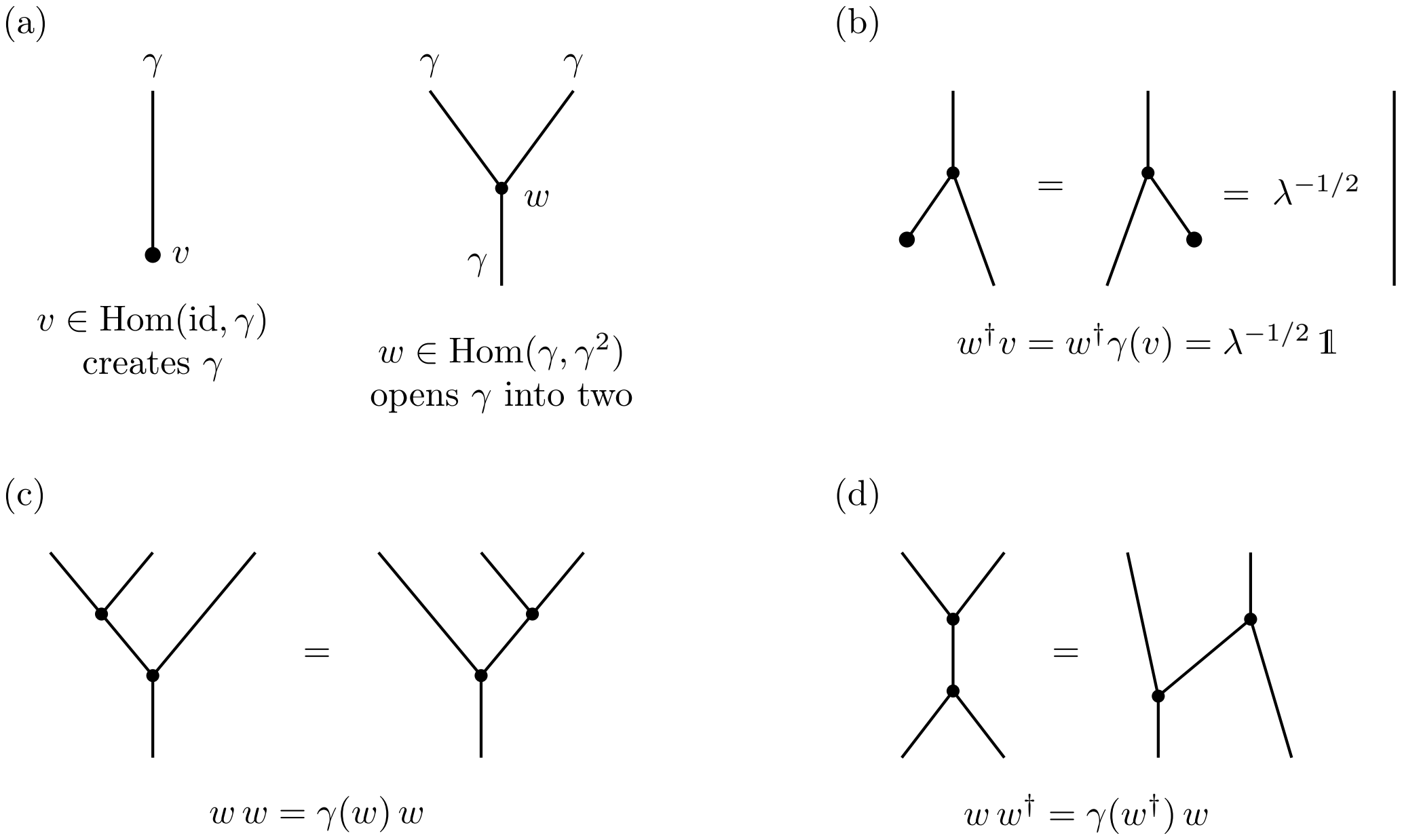
\begin{figure}[ht]
\centering
\begin{tikzpicture}[scale=1,>=stealth,every node/.style={font=\small}]
\begin{scope}
\node[anchor=west] at (-1.6,2.55) {(a)};
\draw[thick] (0,0.3) -- (0,1.9);
\fill (0,0.3) circle (2.2pt);
\node[right] at (0.05,0.3) {$v$};
\node[above] at (0,1.9) {$\gamma$};
\node[align=center] at (0,-0.55) {$v\in\Hom(\id,\gamma)$\\ creates $\gamma$};
\begin{scope}[xshift=3.4cm]
\draw[thick] (0,0) -- (0,0.95);
\draw[thick] (0,0.95) -- (-0.7,1.9);
\draw[thick] (0,0.95) -- (0.7,1.9);
\fill (0,0.95) circle (1.8pt);
\node[right] at (0.08,0.85) {$w$};
\node[left] at (0,0.2) {$\gamma$};
\node[above] at (-0.7,1.9) {$\gamma$};
\node[above] at (0.7,1.9) {$\gamma$};
\node[align=center] at (0,-0.85) {$w\in\Hom(\gamma,\gamma^2)$\\ opens $\gamma$ into two};
\end{scope}
\end{scope}
\begin{scope}[xshift=7.8cm]
\node[anchor=west] at (-1.3,2.55) {(b)};
\draw[thick] (0.4,0) -- (0,1.1);
\draw[thick] (-0.45,0.45) -- (0,1.1);
\fill (-0.45,0.45) circle (2.2pt);
\draw[thick] (0,1.1) -- (0,1.9);
\fill (0,1.1) circle (1.8pt);
\node at (0.95,0.95) {$=$};
\begin{scope}[xshift=1.9cm]
\draw[thick] (-0.4,0) -- (0,1.1);
\draw[thick] (0.45,0.45) -- (0,1.1);
\fill (0.45,0.45) circle (2.2pt);
\draw[thick] (0,1.1) -- (0,1.9);
\fill (0,1.1) circle (1.8pt);
\end{scope}
\node at (3.3,0.95) {$=\ \lambda^{-1/2}$};
\draw[thick] (4.3,0) -- (4.3,1.9);
\node at (1.9,-0.55) {$w\dg v=w\dg\gamma(v)=\lambda^{-1/2}\,\one$};
\end{scope}
\begin{scope}[yshift=-4.6cm]
\node[anchor=west] at (-1.6,2.55) {(c)};
\draw[thick] (0,0) -- (0,0.8);
\draw[thick] (0,0.8) -- (-1.0,2.0);
\draw[thick] (-0.5,1.4) -- (0,2.0);
\draw[thick] (0,0.8) -- (1.0,2.0);
\fill (0,0.8) circle (1.8pt);
\fill (-0.5,1.4) circle (1.8pt);
\node at (1.6,1.0) {$=$};
\begin{scope}[xshift=3.2cm]
\draw[thick] (0,0) -- (0,0.8);
\draw[thick] (0,0.8) -- (1.0,2.0);
\draw[thick] (0.5,1.4) -- (0,2.0);
\draw[thick] (0,0.8) -- (-1.0,2.0);
\fill (0,0.8) circle (1.8pt);
\fill (0.5,1.4) circle (1.8pt);
\end{scope}
\node at (1.6,-0.55) {$w\,w=\gamma(w)\,w$};
\end{scope}
\begin{scope}[xshift=7.8cm,yshift=-4.6cm]
\node[anchor=west] at (-1.3,2.55) {(d)};
\draw[thick] (-0.5,0) -- (0,0.65);
\draw[thick] (0.5,0) -- (0,0.65);
\draw[thick] (0,0.65) -- (0,1.35);
\draw[thick] (0,1.35) -- (-0.5,2.0);
\draw[thick] (0,1.35) -- (0.5,2.0);
\fill (0,0.65) circle (1.8pt);
\fill (0,1.35) circle (1.8pt);
\node at (1.1,1.0) {$=$};
\begin{scope}[xshift=2.5cm]
\draw[thick] (-0.5,0) -- (-0.5,0.6);
\draw[thick] (-0.5,0.6) -- (-0.8,2.0);
\draw[thick] (-0.5,0.6) -- (0.4,1.35);
\draw[thick] (0.8,0) -- (0.4,1.35);
\draw[thick] (0.4,1.35) -- (0.4,2.0);
\fill (-0.5,0.6) circle (1.8pt);
\fill (0.4,1.35) circle (1.8pt);
\end{scope}
\node at (1.3,-0.55) {$w\,w\dg=\gamma(w\dg)\,w$};
\end{scope}
\end{tikzpicture}
\caption{The Q-system as vertices, read from bottom to top; all lines are $\gamma$. (a) The vertices $v$ and $w$. (b) The unit relations. (c) Associativity. (d) The Frobenius relation.}
\label{fig:Qsystem}
\end{figure}

Irreducibility of the subfactor implies that the identity endomorphism appears exactly once in both $\gamma$ and $\rho$. The reason is Frobenius reciprocity, which allows us to move the inclusion map $\iota:{\cal A}\to\hat{\cal A}$ from one side of an intertwiner to the other (\cite{Longo:1989tt}; \cite{bischoff2015tensor}, section 2.2). Writing $\gamma=\iota\ib$ and $\rho=\ib\iota$, with $\ib\equiv\iota^{-1}\circ\gamma$ the canonical endomorphism seen as a map from $\hat{\cal A}$ to ${\cal A}$, the spaces $\Hom(\id,\gamma)$ and $\Hom(\id,\rho)$ are both isomorphic to $\Hom(\iota,\iota)$, the space of operators of $\hat{\cal A}$ that commute with ${\cal A}$. This is the relative commutant ${\cal A}'\cap\hat{\cal A}$, which is trivial for an irreducible inclusion. The explicit isomorphisms are given in Lemmas \ref{lemfrob2} and \ref{lemfrob} below. This implies there are two canonical isometries, $v$ and $w$, determined by the inclusion and intertwining the identity representation with its endomorphism:
\bea
v \hat{a}&=& \gamma(\hat{a})v\,,\qquad v,\hat{a}\in \hat{{\cal A}}\,,\nonumber\\
w a&=& \rho(a)w\,,\qquad w,a\in {\cal A}\;.\label{intertw}
\eea
Thus $v\in \Hom(\id,\gamma)$ and $w\in\Hom(\id,\rho)$. Physically, the number of times a sector appears in $\rho$ counts the independent operators of $\hat{\cal A}$ that carry that charge (section \ref{SecIIorder}). For the trivial charge these are the operators of $\hat{\cal A}$ that commute with all the additive operators, and irreducibility says that they are only the multiples of the identity. Hence the identity sector appears exactly once, and the operator that ``creates'' it is the identity itself: under the isomorphism above, $w$ corresponds to $\one$, and so does $v$. In the finite index scenario, and omitting the subindex $R$ in an abuse of notation, the triple $\lbrace\gamma, v,w\rbrace$ is called a ``Q-system''. Q-systems were introduced in \cite{Longo:1994zza}; see \cite{Longo:1994xe,bischoff2015tensor} for a complete introduction and references. In such a triple, $w$ is seen as an intertwiner between $\gamma$ and $\gamma^2$, $w\,\gamma(\hat a)=\gamma^2(\hat a)\,w$, and, besides $v\dg v=w\dg w=\one$, the following relations are satisfied
\bea\label{Qsystem}
w\dg\,v &=& \lambda^{-1/2}\mathds{1}=w\dg\,\gamma (v)\,, \\
w\,w\dg &=&\gamma(w\dg)w\,, \\ w\,w &=&\gamma(w)w\;.\label{Qsystem3}
\eea
They have a simple meaning, and they are drawn in figure \ref{fig:Qsystem}. Each picture is an operator of $\hat{\cal A}$, read from bottom to top: the lines at the bottom are the endomorphisms it intertwines from, and those at the top the ones it intertwines to. The isometry $v$ creates $\gamma$ from the vacuum, and the adjoints are the same pictures upside down. A vertex acting on the left line of a pair is $w$ (or $v$) itself, and on the right line it is $\gamma(w)$ (or $\gamma(v)$). The first one is the normalization of the vacuum channel: the identity sector appears once in $\gamma$ and once in $\rho$, and $\lambda^{-1/2}$ is the overlap of the two isometries that select it. In the figure, a copy of $\gamma$ created from the vacuum and closed with the line, on either side, leaves the line as it was up to this factor. As an intertwiner between $\gamma$ and $\gamma^2$, $w$ is a vertex that opens $\gamma$ into two copies of itself, and the last relation is the associativity of this vertex. The second relation says that opening $\gamma$ into two copies and closing two copies into one can be done in either order; in a C$^*$-tensor category it follows from the other relations (\cite{bischoff2015tensor}, Lemma 3.7). In the language of tensor categories a Q-system is an algebra object, a special C$^*$ Frobenius algebra: a composite charge that contains the vacuum once and comes with an associative fusion vertex.

These relations are the definition of a Q-system, and a Q-system and a subfactor carry the same information. (a) A Q-system $\lbrace\gamma,v,w\rbrace$ in $\hat{\cal A}$ determines the subfactor: ${\cal A}$ is the range of the map $\varepsilon_w(\hat a)=w\dg\gamma(\hat a)\,w$, which is a conditional expectation (\cite{Longo:1994xe}, section 2.7). (b) Conversely, the subfactor determines its Q-system up to unitary equivalence. Another cyclic and separating vector changes $\gamma$ into $\Ad u\circ\gamma$, with $u$ a unitary of ${\cal A}$ (\cite{Longo:1994xe}, section 2.5), and then $v$ and $w$ into $u\,v$ and $u\,w$, up to phases. So the inclusion and the class of its Q-system are the same data. The map $\varepsilon_w$ is the conditional expectation $\varepsilon\equiv\varepsilon_R:\hat{\cal A}\to{\cal A}$, namely the positive unital map onto the subalgebra with $\varepsilon(a_1\hat a\, a_2)=a_1\varepsilon(\hat a)a_2$, which exists and is unique for an irreducible inclusion of finite index,
\be\label{condexp}
\varepsilon(\hat a)=w\dg\,\gamma(\hat a)\,w\;.
\ee
This writes the conditional expectation as a compression: $\gamma$ brings the operator into ${\cal A}$, and $w$ selects the vacuum channel of $\rho$ (then it is clear the conditional expectation acts trivially on the smaller algebra).

Heuristically, the Q-system is a multiplication table for the larger algebra written with operators of the smaller one. As we will see in sections \ref{SecIIorder} and \ref{SecIIOPE}, every operator of $\hat{\cal A}$ can be written as $\hat a=a\,v$ with a unique $a\in{\cal A}$, namely $a=\lambda\,\varepsilon(\hat a\,v\dg)$: the larger algebra is the smaller one times a single operator, $v$. To multiply such operators and to take their adjoints, three rules are enough: how to move $v$ across an additive operator, $v\,a=\rho(a)\,v$; how to multiply two $v$'s, $v\,v=x\,v$ with $x\equiv\gamma(v)\in{\cal A}$; and how to write the adjoint of $v$, $v\dg=\sqrt\lambda\,w\dg x\dg\,v$, which follows from the expression of $\hat a=v\dg$ and the first relation in \req{Qsystem}. Then
\be
(a_1v)\,(a_2v)=a_1\,\rho(a_2)\,x\,v\,,\qquad\qquad (a\,v)\dg=\sqrt\lambda\;w\dg x\dg\rho(a\dg)\,v\,,\qquad\qquad \varepsilon(a\,v)=\lambda^{-1/2}\,a\,w\,.
\ee
All the operations of $\hat{\cal A}$ are then computed inside ${\cal A}$, with the data $\rho$, $w$ and $x$, which form the Q-system as seen from ${\cal A}$ (section \ref{SecIIOPE}). This also explains the converse. Given an algebra ${\cal A}$ and a triple $\lbrace\rho,w,x\rbrace$ satisfying the relations of a Q-system, one can define a larger algebra by adjoining to ${\cal A}$ a new operator $v$ subject to these rules. The relations guarantee that the product is associative and compatible with the adjoint, and the result is, up to isomorphism, the unique extension of ${\cal A}$ with this Q-system (\cite{bischoff2015tensor}, Theorem 3.11). For a finite group this is the familiar construction of the field algebra from the observables and the charged fields.

One subtle comment is in order here. The vacuum is \emph{not} invariant under $\varepsilon$ when there is a genuine HDV. Indeed, if a vector cyclic for ${\cal A}$ gave an $\varepsilon$-invariant state, then $\la a_1\Omega|\,\hat a\, a_2\Omega\ra=\la a_1\Omega|\,\varepsilon(\hat a)\, a_2\Omega\ra$ for all $a_1,a_2\in{\cal A}$ would force $\hat a=\varepsilon(\hat a)$, namely ${\cal A}=\hat{\cal A}$. States invariant under $\varepsilon$ of course exist (any state of the form $\varphi\circ\varepsilon$), but they are not the vacuum. We fix one of them and denote by $|\Omega_\varepsilon\ra$ a cyclic and separating vector for $\hat{\cal A}(R)$ that represents it. This is in contrast with the conditional expectation of a net extension ${\cal A}\subset{\cal B}$ in the vacuum representation of ${\cal B}$, where the vacuum is not cyclic for ${\cal A}(O)$ and is left invariant \cite{Longo:1994xe}.

\subsection{The order parameters}\label{SecIIorder}

With the canonical isometry $v$ one can find charged isometries $\psi_r^i\in \hat{\mathcal{A}}$ for all the irreducible endomorphisms $\rho_r$ appearing in the decomposition of $\rho$. More concretely, choosing a basis of isometries $\omega_r^i\in \mathcal{A}$, where $i=1,\cdots, N_r$ and $\omega_0=w$, which is always possible since the algebras are factors of type III, we can explicitly write the dual canonical endomorphism
\be \label{endoexpl}
\rho(a)=\sum_{r,i}\, \omega_{r}^i\,\rho_r(a)\,\omega_{r}^{i\dagger}\;.
\ee
It follows that $\omega_{r}^i \rho_r(a)=\rho(a) \omega_{r}^i$. Defining
\be \label{chargephi}
\psi_r^i\equiv \sqrt{\frac{\lambda}{d_r}}\,\omega_r^{i\,\dagger}\,v\;,
\ee
we have that $\psi_r^i \, a=\rho_r(a)\,\psi_r^i$, namely the isometries intertwine the identity endomorphism with the irreducible ones.\footnote{Conversely, one can write the canonical isometry $v$ as a linear combination of all the others
\be \label{master}
v=\sum_{r,i}\,\sqrt{\frac{d_r}{\lambda}}\,\omega_r^i\,\psi_r^i\;.
\ee
For this reason we call $v$ the \emph{master charge} of $R$.} They live in the larger algebra, and their charge is seen by the smaller one. We use the same notation $\Hom$ for maps between different algebras: with $\iota:{\cal A}\to\hat{\cal A}$ the inclusion map and $\beta$ an endomorphism of $\hat{\cal A}$, $\Hom(\iota,\beta\iota)$ is the space of $T\in\hat{\cal A}$ with $T\,a=\beta(a)\,T$ for all $a\in{\cal A}$, and $\psi_r^i\in\Hom(\iota,\iota\rho_r)$. These are the charged intertwiners of \cite{Longo:1994xe} (Lemma 4.5 there), with the normalization of \cite{Casini:2025lfn}, in which they are isometries: $\psi_r^{i\dagger}\psi_r^j=\delta_{ij}$ and $\varepsilon(\psi_r^i\psi_s^{j\dagger})=\delta_{rs}\delta_{ij}/d_r$. The second property follows directly from the definitions. Since the $\omega$'s are additive operators and $\varepsilon$ is a bimodule map, $\varepsilon(\psi_r^i\psi_s^{j\dagger})=\lambda\,(d_rd_s)^{-1/2}\,\omega_r^{i\dagger}\,\varepsilon(v\,v\dg)\,\omega_s^j$. By \req{condexp}, $\varepsilon(v\,v\dg)=w\dg\gamma(v)\gamma(v)\dg w=(\gamma(v)\dg w)\dg(\gamma(v)\dg w)=\lambda^{-1}$, because $w\dg\gamma(v)=\lambda^{-1/2}$ by \req{Qsystem}. Then $\omega_r^{i\dagger}\omega_s^j=\delta_{rs}\delta_{ij}$ gives the result. Finally, this algebraic structure can be used to write any operator $\hat{a}\in\hat{\mathcal{A}}$ using only operators from the subalgebra $\mathcal{A}$ and the charged isometries (\cite{Longo:1994xe}, eq.~(4.10)):
\be
\hat{a}=\sum_{r,i}\,d_r\,\varepsilon(\hat{a}\,\psi_r^{i\dagger})\,\psi_r^i=\sum_{r,i} a_{i,r}\, \psi_r^i\;, \label{expa}
\ee
which is the desired expression since $a_{i,r}=d_r\,\varepsilon(\hat a\,\psi_r^{i\dagger})\in\mathcal{A}$ gives the unique operator coefficient in the expansion of $\hat a$. For infinite index, although the isometries $\omega_r^i$ and charged isometries $\psi_r^i$ might exist, the master charge operator $v$ will not. These charged isometries are a finite distinguished set of non-local operators of $R$, and they generate the inclusion. We call them the {\sl order parameters} of $R$, following \cite{Casini:2020rgj}, and we call the endomorphisms $\rho_r$ they create the {\sl generalized DHR sectors} of $R$.

In example (A), the order parameters $\psi_r^i$, $i=1,\dots,d_r$, are the components of a multiplet of charged fields in the representation $r$, normalized as isometries (\cite{Casini:2025lfn}, eq.~(3.53)). In example (B) there is one for each representation $r$, $\psi_r=d_r^{-1/2}\sum_k\phi^{(1)}_{r,k}\,\bar\phi^{(2)}_{r,k}$, with $\bar\phi^{(2)}_{r,k}$ the conjugate multiplet in $B_2$. The neutral pairs $\sum_k\phi^{(1)}_{r,k}\,\phi^{(2)\,\dagger}_{r,k}$ of (\cite{Casini:2019kex}; \cite{Casini:2020rgj}, eq.~(2.12)) differ from it by an additive operator of $B_2$, which is a number only for $d_r=1$.

\subsection{The OPE of the order parameters}\label{SecIIOPE}

Returning to the inclusion ${\cal A}(R)\subset \hat{\cal A}(R)$, in the finite index scenario, eq. (\ref{expa}) gives the maximal algebra in terms of a finite number of non-local (charged) operators with coefficients in the additive algebra. As the operators in (\ref{expa}) close an algebra (namely the larger algebra), the charged operators $\psi_r^i$ close an algebra among themselves with ``OPE coefficients'' in the subalgebra ${\cal A}$. This construction can be seen as a crossed product construction. The larger algebra is the crossed product of the smaller by the charged isometries. In the case of groups, this is the crossed product with the dual of the group. In physical terms, the larger algebra is generated by the neutral operators and the charged ones, as the field algebra of a theory with a global symmetry is generated by the observables and the charged fields. What is interesting is that everything is controlled by the data $\lbrace\gamma, v,w\rbrace$ defining the Q-system, since $\gamma(v)$ can be computed from this data and contains the precise OPE of the charged operators.

Let us make this explicit. Recall $x\equiv\gamma(v)\in{\cal A}$. It intertwines $\rho$ with $\rho^2$, as can be seen from $x\rho(a)=\gamma(v)\gamma(a)=\gamma(va)=\gamma(\gamma(a)v)=\rho^2(a)\gamma(v)=\rho^2(a)x$, and the triple $\lbrace\rho,w,x\rbrace$ is the form of the Q-system inside the additive algebra \cite{Longo:1994xe} (section \ref{SecIIQ}). The two triples are the same data seen from the two algebras, with the roles exchanged: in $\hat{\cal A}$ the vertex is $w$ and the vacuum channel is $v$, and in ${\cal A}$ the vertex is $x$ and the vacuum channel is $w$. The pictures of figure \ref{fig:Qsystem}, with $x$ in place of $w$ and $w$ in place of $v$, are the relations of $\lbrace\rho,w,x\rbrace$; in particular, panel (c) is the associativity of the OPE. Using $v\,a=\rho(a)\,v$ and $v\,v=\gamma(v)\,v=x\,v$ in the product of two charged isometries \req{chargephi}, and then inserting $\one=\sum_{t,k}\omega_t^k\omega_t^{k\dagger}$ in front of $v$, we get
\be\label{OPE}
\psi_r^i\,\psi_s^j=\sum_{t,k}T^{rs,ij}_{t,k}\;\psi_t^k \,,\qquad
T^{rs,ij}_{t,k}=\sqrt{\frac{\lambda\,d_t}{d_r\,d_s}}\;\omega_r^{i\dagger}\,\rho(\omega_s^{j\dagger})\;x\;\omega_t^k
= d_t\,\varepsilon\big(\psi_r^i\,\psi_s^j\,\psi_t^{k\dagger}\big)\,.
\ee
This is the OPE of the order parameters. It is the analogue of the OPE $\phi_r\times\phi_s=\sum_t C_{rst}\,\phi_t$ of conformal field theory, with two differences: it is a finite sum with no dependence on the positions, which is carried by the coefficients, and these coefficients are not numbers but operators of the additive algebra, which carry the neutral dressing of the product. In example (A) it is the decomposition of the product of two charged multiplets into multiplets, and its coefficients contain the Clebsch-Gordan coefficients of $G$ (section \ref{SecIIIF}). It is the operator form, in the present normalization, of the product formulas of \cite{Longo:1994xe} (Proposition 4.7 there). The coefficients $T^{rs,ij}_{t,k}$ are additive operators of $R$ and, by construction, they are intertwiners between $\rho_t$ and $\rho_r\rho_s$, namely $T^{rs,ij}_{t,k}\in\Hom(\rho_t,\rho_r\rho_s)$. They are the ``fusion channels'' of the generalized DHR sectors, the fusion vertices that turn the charge $\rho_t$ into the pair $\rho_r\rho_s$. They belong to the spaces of intertwiners of the sectors, and what depends on the particular larger algebra are their numerical components in a basis of these spaces, which we will call the scalar OPE coefficients. Conversely, the Q-system is recovered from the OPE coefficients,
\be\label{xfromT}
x=\sum_{r,s,t}\sum_{i,j,k}\sqrt{\frac{d_r\,d_s}{\lambda\,d_t}}\;\rho(\omega_s^j)\,\omega_r^i\;T^{rs,ij}_{t,k}\;\omega_t^{k\dagger}\,,
\ee
as follows by inserting \req{OPE} and using the completeness of the $\omega$'s. The form of \req{xfromT} is the most general one. The isometries $\omega_r^i$ decompose $\rho$, $\sum_{r,i}\omega_r^i\omega_r^{i\dagger}=\one$, and the isometries $\omega_r^i\times\omega_s^j=\rho(\omega_s^j)\,\omega_r^i$ decompose $\rho^2$ in the same way: they have orthogonal ranges and $\sum_{r,s,i,j}(\omega_r^i\times\omega_s^j)(\omega_r^i\times\omega_s^j)\dg=\one$. Inserting these two decompositions of the identity on the two sides of any $y\in\Hom(\rho,\rho^2)$ gives
\be\label{genHom}
y=\sum_{r,s,t}\sum_{i,j,k}(\omega_r^i\times\omega_s^j)\;y^{rs,ij}_{t,k}\;\omega_t^{k\dagger}\,,\qquad\qquad y^{rs,ij}_{t,k}=(\omega_r^i\times\omega_s^j)\dg\,y\,\omega_t^k\in\Hom(\rho_t,\rho_r\rho_s)\,,
\ee
with unique components. This is the analogue of writing a matrix in a basis adapted to its irreducible blocks. Nothing is lost and nothing is redundant: both sides have dimension $\sum_{r,s,t}N_rN_sN_t\,N_{rs}^t$, where $N_{rs}^t=\dim\Hom(\rho_t,\rho_r\rho_s)$. The prefactors in \req{xfromT} only convert between the normalization of the $\omega$'s and that of the order parameters: up to them, the components of $x$ are the OPE coefficients. Therefore the OPE of the order parameters and the Q-system are one and the same thing.

Two general properties of the OPE will be important below. The first is a normalization. The product $\psi_r^i\psi_s^j$ is an isometry, so that $\one=\sum\psi_t^{k\dagger}\,T^{rs,ij\,\dagger}_{t,k}\,T^{rs,ij}_{t',k'}\,\psi_{t'}^{k'}$. Here $T^{rs,ij\,\dagger}_{t,k}T^{rs,ij}_{t',k'}$ intertwines $\rho_{t'}$ with $\rho_t$: it vanishes for $t\neq t'$ and it is a number for $t=t'$. Taking this number out, and using that $\psi_t^{k\dagger}\psi_t^{k'}=\delta_{kk'}$ (this operator commutes with ${\cal A}$, hence it is a number by irreducibility, and the $\psi_t^k$ are orthonormal by \req{chargephi}, because the $\omega_t^k$ are), we obtain the ``partial-wave'' normalization
\be\label{pw}
\sum_{t,k}T^{rs,ij\,\dagger}_{t,k}\;T^{rs,ij}_{t,k}=\one\,.
\ee
The second property is associativity. The product of three order parameters can be computed in two orders. Fusing first the first two, \req{OPE} gives
\be
(\psi_r^i\psi_s^j)\,\psi_t^k=\sum_{p,l}T^{rs,ij}_{p,l}\,\psi_p^l\psi_t^k=\sum_{p,l}\sum_{u,m}T^{rs,ij}_{p,l}\,T^{pt,lk}_{u,m}\,\psi_u^m\,.
\ee
Fusing first the last two, and moving the additive coefficient to the left with $\psi_r\,a=\rho_r(a)\,\psi_r$,
\be
\psi_r^i\,(\psi_s^j\psi_t^k)=\sum_{q,n}\psi_r^i\,T^{st,jk}_{q,n}\,\psi_q^n=\sum_{q,n}\rho_r\big(T^{st,jk}_{q,n}\big)\,\psi_r^i\psi_q^n=\sum_{q,n}\sum_{u,m}\rho_r\big(T^{st,jk}_{q,n}\big)\,T^{rq,in}_{u,m}\,\psi_u^m\,.
\ee
The two results are the same operator, and the coefficients of the expansion \req{expa} are unique, so the coefficients of each $\psi_u^m$ coincide:
\be\label{opboot}
\sum_{p,l}T^{rs,ij}_{p,l}\;T^{pt,lk}_{u,m}=\sum_{q,n}\rho_r\big(T^{st,jk}_{q,n}\big)\;T^{rq,in}_{u,m}\,.
\ee
This is an identity between operators of ${\cal A}$. Its numerical content is extracted in section \ref{SecIII}.

\subsection{The complementary region}\label{SecIIcomp}

As emphasized above, a HDV in $R$ implies a HDV in $R'$, and the two inclusions are commutants of each other, ${\cal A}(R')=(\hat{\cal A}(R))'$ and $\hat{\cal A}(R')=({\cal A}(R))'$. This is the origin of the symmetry between $R$ and $R'$ used throughout the paper: every statement about the inclusion ${\cal A}\subset\hat{\cal A}$ has a twin for the inclusion of the complement, obtained by taking commutants. The complementary inclusion has the same index $\lambda$ \cite{Longo:1994xe}, and with respect to the vacuum its canonical endomorphism is $\gamma'=\Ad(\hat J J)$ on $\hat{\cal A}(R')$, with dual canonical endomorphism $\rho'=\gamma'|_{{\cal A}(R')}$. We now show that the Q-system of $R$ completely determines the Q-system of $R'$, and therefore its non-local operators. This result is known in subfactor theory, in a more implicit and abstract form: there the commutant inclusion is identified, up to an anti-isomorphism, with a step of the Jones tunnel, whose Q-system is the dual of the original one (\cite{Longo:1994xe}, section 2.5). Here we make it explicit, in terms of the operators of the two regions. The mechanism is simple and it will be the root of the relation between sectors and symmetries in section \ref{SecIV}.

The tool is the unitary implementation of endomorphisms. Two faithful normal representations of a von Neumann algebra on separable Hilbert spaces are unitarily equivalent if their commutants are properly infinite \cite{TakesakiI}. This holds in particular if the commutants contain a type III factor with the same unit. Roughly speaking, the algebras of type III are so large that all their representations look the same. In particular, an endomorphism $\beta$ of $\hat{\cal A}$ is a faithful representation of $\hat{\cal A}$ in ${\cal H}$, whose commutant $\beta(\hat{\cal A})'$ contains $\hat{\cal A}'$. Hence there is a unitary $U_\beta$ in ${\cal H}$ with
\be
\beta(\hat a)=U_\beta\,\hat a\,U_\beta\dg\,,\qquad \hat a\in\hat{\cal A}\,.
\ee
It is unique up to $U_\beta\to u\,U_\beta$ with $u$ a unitary in $\beta(\hat{\cal A})'$. We always take $U_{\id}=\one$ and $U_\gamma=J\hat J$. So every endomorphism of the maximal algebra is implemented by a unitary of the Hilbert space, which in general does not belong to the algebra.

The adjoint action of $U_\beta\dg$ does not preserve $\hat{\cal A}(R)$ but, because $U_\beta\,{\cal A}(R')\,U_\beta\dg=(\beta(\hat{\cal A}(R)))'\supseteq{\cal A}(R')$, it does map the algebra of the complement into itself. We then define
\be\label{sigmabeta}
\sigma_\beta\equiv \Ad U_\beta\dg\big|_{{\cal A}(R')}\,,\qquad\qquad \sigma(t)\equiv U_{\beta_2}\dg\,t\,U_{\beta_1}\quad \textrm{for}\,\,\, t\in\Hom(\beta_1,\beta_2)\,.
\ee
We call this the {\sl commutant correspondence}. It associates to each endomorphism of the maximal algebra of $R$ an endomorphism of the additive algebra of $R'$, and to each intertwiner in $\hat{\cal A}(R)$ an intertwiner $\sigma(t)\in\Hom(\sigma_{\beta_1},\sigma_{\beta_2})$ in ${\cal A}(R')$. For the canonical endomorphism, the implementing unitary is $U_\gamma=J\hat J$ by \req{canon}, and then
\be
\sigma_\gamma=\Ad(\hat J J)\big|_{{\cal A}(R')}=\rho'\,.
\ee
In words, conjugating with the modular conjugations of the region, the canonical endomorphism of $R$ becomes the dual canonical endomorphism of $R'$.

Two products enter in what follows: the composition of endomorphisms, and the product of intertwiners (\cite{bischoff2015tensor}, section 2). For $t_i\in\Hom(\mu_i,\nu_i)$, with $\mu_i$, $\nu_i$ endomorphisms of the same algebra, the latter is
\be\label{tensor}
t_1\times t_2\equiv t_1\,\mu_1(t_2)=\nu_1(t_2)\,t_1\in\Hom(\mu_1\mu_2,\nu_1\nu_2)\,.
\ee
This is the composition of two fusion vertices that act on different factors. The vertex $t_2$ acts on the second charge in the presence of the first one, which is why it appears as $\mu_1(t_2)$ or $\nu_1(t_2)$. The two expressions in \req{tensor} are equal because $t_1$ intertwines $\mu_1$ with $\nu_1$.

The correspondence respects all the operations except the order of the products, which is reversed, because the adjoints of the implementing unitaries are multiplied in the opposite order. The only subtle point is that the implementing unitary is not unique. A different choice of implementing unitary changes $\sigma_\beta$ by an inner automorphism, so the sector of $\sigma_\beta$ is well defined. We first prove the properties of the correspondence for convenient choices of the unitaries (Proposition \ref{propcomm}). That different choices give equivalent descriptions is Lemma \ref{lemJ}, in the aside that follows the proposition.

\begin{aside}
For the reader familiar with subfactor theory, let us mention two connections with known structures. We will not need them. First, the relation $\sigma_\gamma=\rho'$ is the relation between consecutive steps of the Jones tunnel: since $\gamma(\hat{\cal A})=j({\cal A}(R'))$ and ${\cal A}=j(\hat{\cal A}(R'))$, the inclusion $\gamma(\hat{\cal A})\subset{\cal A}$ is anti-isomorphic to the commutant inclusion ${\cal A}(R')\subset\hat{\cal A}(R')$. The commutant correspondence extends this relation to every endomorphism of $\hat{\cal A}(R)$. Second, compare the reversal of the products with \cite{bischoff2015tensor} (Lemma 3.20 and Corollary 3.21), where, for a category of endomorphisms of a factor, the category with the opposite product is realized in the commutant as its image under the adjoint action of a modular conjugation, through the map that sends each sector to the image of its conjugate.
\end{aside}

\begin{prop}\label{propcomm}
(a) $\sigma_\beta$ is an endomorphism of ${\cal A}(R')$. A different choice of $U_\beta$ changes it by an inner automorphism of ${\cal A}(R')$.

\noindent (b) For $t\in\Hom(\beta_1,\beta_2)$, $\sigma(t)\in\Hom(\sigma_{\beta_1},\sigma_{\beta_2})$. The map $t\mapsto\sigma(t)$ is a linear bijection between these spaces, with $\sigma(t_2\,t_1)=\sigma(t_2)\,\sigma(t_1)$ and $\sigma(t\dg)=\sigma(t)\dg$.

\noindent (c) If $U_{\beta_1\beta_2}=U_{\beta_1}U_{\beta_2}$ then $\sigma_{\beta_1\beta_2}=\sigma_{\beta_2}\,\sigma_{\beta_1}$ and, for $t_i\in\Hom(\beta_i,\beta_i')$ and multiplicative choices also for $\beta_1'\beta_2'$,
\be\label{reversal}
\sigma(t_1\times t_2)=\sigma(t_2)\times\sigma(t_1)\,.
\ee
(d) $d_{\sigma_\beta}=d_\beta$, and $\sigma_\beta$ is irreducible if and only if $\beta$ is irreducible.

\noindent (e) $\sigma_\gamma=\rho'$ for $U_\gamma=J\hat J$, and $\rho'\simeq\oplus_\alpha n_\alpha\,\sigma_{\gamma_\alpha}$.
\end{prop}
\begin{proof}
(a) The unitary $U_\beta$ maps ${\cal A}(R')$ onto the commutant of $\beta(\hat{\cal A})$, which contains ${\cal A}(R')$ because $\beta(\hat{\cal A})$ is contained in $\hat{\cal A}$. Then its inverse maps ${\cal A}(R')$ into itself: $U_\beta\,{\cal A}(R')\,U_\beta\dg=(\beta(\hat{\cal A}))'\supseteq{\cal A}(R')$, hence $U_\beta\dg{\cal A}(R')U_\beta\subseteq{\cal A}(R')$. If $\tilde U_\beta=u\,U_\beta$ with $u\in\beta(\hat{\cal A})'$, then $u'\equiv U_\beta\dg u\,U_\beta$ is a unitary in ${\cal A}(R')$ and $\tilde\sigma_\beta=\Ad u'^\dagger\circ\sigma_\beta$.

\noindent (b) An intertwiner is dressed with the two implementing unitaries, and the result is an additive operator of $R'$ that intertwines the images. For $\hat a\in\hat{\cal A}$, $\sigma(t)\,\hat a=U_{\beta_2}\dg\,t\,\beta_1(\hat a)\,U_{\beta_1}=U_{\beta_2}\dg\beta_2(\hat a)\,t\,U_{\beta_1}=\hat a\,\sigma(t)$, so $\sigma(t)\in{\cal A}(R')$. For $a'\in{\cal A}(R')$, which commutes with $t$, $\sigma(t)\,\sigma_{\beta_1}(a')=U_{\beta_2}\dg\,t\,a'\,U_{\beta_1}=\sigma_{\beta_2}(a')\,\sigma(t)$. The inverse map is $t'\mapsto U_{\beta_2}\,t'\,U_{\beta_1}\dg$, and the algebraic properties are evident.

\noindent (c) The first statement is evident: the adjoint of $U_{\beta_1}U_{\beta_2}$ acts first with $U_{\beta_1}\dg$ and then with $U_{\beta_2}\dg$. For the second, using $\beta_1(t_2)=U_{\beta_1}t_2\,U_{\beta_1}\dg$,
\be
\sigma(t_1\times t_2)=U_{\beta_2'}\dg U_{\beta_1'}\dg\;t_1\,U_{\beta_1}\,t_2\,U_{\beta_1}\dg\;U_{\beta_1}U_{\beta_2}=U_{\beta_2'}\dg\;\sigma(t_1)\;t_2\;U_{\beta_2}\,,
\ee
while $\sigma(t_2)\times\sigma(t_1)=\sigma(t_2)\,\sigma_{\beta_2}(\sigma(t_1))=U_{\beta_2'}\dg\,t_2\,\sigma(t_1)\,U_{\beta_2}$. The two expressions coincide because $t_2\in\hat{\cal A}$ and $\sigma(t_1)\in{\cal A}(R')$ commute.

\noindent (d) By (b), $\Hom(\sigma_\beta,\sigma_\beta)$ and $\Hom(\beta,\beta)$ are isomorphic algebras, so that one of the two endomorphisms is irreducible when the other is. The dimension is the square root of an index, which we compute by taking commutants. For $\beta$ irreducible, the commutant of $\sigma_\beta({\cal A}(R'))=U_\beta\dg{\cal A}(R')U_\beta$ is $U_\beta\dg\hat{\cal A}\,U_\beta\supseteq\hat{\cal A}$, and since the index is invariant under commutants \cite{Longo:1989tt}, $[{\cal A}(R'):\sigma_\beta({\cal A}(R'))]=[U_\beta\dg\hat{\cal A}\,U_\beta:\hat{\cal A}]=[\hat{\cal A}:\beta(\hat{\cal A})]$. The reducible case follows by additivity.

\noindent (e) The first statement was shown above; the isometries $\sigma(W_\alpha^j)$, with $W_\alpha^j\in\Hom(\gamma_\alpha,\gamma)$ the isometries of the decomposition \req{decomp}, give the second by (b).
\end{proof}

\begin{aside}
The implementing unitaries cannot in general be chosen multiplicatively for all the endomorphisms of $\gen\gamma$ at the same time. For arbitrary choices the correspondence reverses the products up to canonical unitaries. The following lemma says that these unitaries are additive operators of $R'$, that they are compatible with all the operations, and that a change in the choices is itself implemented by additive unitaries of $R'$. This is the coherence of the correspondence: it does not depend on the choices in any essential way.

\begin{lemma}\label{lemJ}
For arbitrary choices of implementing unitaries, with $U_{\id}=\one$, define $\Xi_{\beta_1,\beta_2}\equiv U_{\beta_2}\dg\,U_{\beta_1}\dg\,U_{\beta_1\beta_2}$. Then: (a) $\Xi_{\beta_1,\beta_2}$ is a unitary in ${\cal A}(R')$ that intertwines $\sigma_{\beta_1\beta_2}$ with $\sigma_{\beta_2}\sigma_{\beta_1}$, and $\Xi_{\id,\beta}=\Xi_{\beta,\id}=\one$. (b) For $t_i\in\Hom(\beta_i,\beta_i')$, $\Xi_{\beta_1',\beta_2'}\;\sigma(t_1\times t_2)=\big(\sigma(t_2)\times\sigma(t_1)\big)\,\Xi_{\beta_1,\beta_2}$. (c) $\sigma_{\beta_3}(\Xi_{\beta_1,\beta_2})\,\Xi_{\beta_1\beta_2,\beta_3}=\Xi_{\beta_2,\beta_3}\,\Xi_{\beta_1,\beta_2\beta_3}$. (d) If $\tilde U_\beta=u_\beta\,U_\beta$ is another choice, $\eta_\beta\equiv U_\beta\dg u_\beta\,U_\beta$ is a unitary in ${\cal A}(R')$ intertwining $\tilde\sigma_\beta$ with $\sigma_\beta$, with $\eta_{\beta_2}\,\tilde\sigma(t)=\sigma(t)\,\eta_{\beta_1}$ and $\Xi_{\beta_1,\beta_2}\,\eta_{\beta_1\beta_2}=(\eta_{\beta_2}\times\eta_{\beta_1})\,\tilde\Xi_{\beta_1,\beta_2}$.
\end{lemma}
\begin{proof}
All statements follow by writing the operators in terms of the implementing unitaries and using $U_\beta\dg\,\beta(\hat a)=\hat a\,U_\beta\dg$. For example, $\Xi_{\beta_1,\beta_2}\,\hat a=U_{\beta_2}\dg U_{\beta_1}\dg\,\beta_1\beta_2(\hat a)\,U_{\beta_1\beta_2}=\hat a\,\Xi_{\beta_1,\beta_2}$ shows that $\Xi_{\beta_1,\beta_2}\in{\cal A}(R')$, and both sides of (c) are equal to $U_{\beta_3}\dg U_{\beta_2}\dg U_{\beta_1}\dg\,U_{\beta_1\beta_2\beta_3}$. For (b), both sides are equal to $U_{\beta_2'}\dg\,t_2\,U_{\beta_1'}\dg\,t_1\,U_{\beta_1\beta_2}$, by the computation in the proof of \req{reversal}.
\end{proof}

In the language of tensor categories, (a)-(c) say that the correspondence, together with the unitaries $\Xi$, is a tensor functor, namely a map between categories that respects the products of sectors and of intertwiners up to fixed unitaries, from endomorphisms of $\hat{\cal A}$ to endomorphisms of ${\cal A}(R')$ with the opposite product, and (d) says that it does not depend on the choices up to a natural isomorphism \cite{etingof2016tensor}. The equivalence is strict in the following sense: on the pairs $(\beta,U)$ formed by an endomorphism and an implementing unitary, with product $(\beta_1,U_1)(\beta_2,U_2)=(\beta_1\beta_2,U_1U_2)$ (this is again a pair of the same kind, since $U_1U_2$ implements $\beta_1\beta_2$), the correspondence reverses products exactly.
\end{aside}

Applying the correspondence to the decomposition \req{decomp} of $\gamma$, with isometries $W_\alpha^j\in\Hom(\gamma_\alpha,\gamma)\subset\hat{\cal A}(R)$, $j=1,\cdots,n_\alpha$, $W_0=v$, we get the decomposition of $\rho'$ in generalized DHR sectors of $R'$,
\be\label{decomprime}
\rho'\simeq\oplus_\alpha\,n_\alpha\,\rho'_\alpha\,,\qquad \rho'_\alpha\equiv\sigma_{\gamma_\alpha}\,,\qquad \omega'^{\,j}_\alpha\equiv\sigma(W_\alpha^j)=\hat J J\,W_\alpha^j\,U_{\gamma_\alpha}\in{\cal A}(R')\,,
\ee
with the same multiplicities and dimensions, $d_{\rho'_\alpha}=d_{\gamma_\alpha}\equiv d_\alpha$. The same simple manipulations give the full Q-system.

\begin{prop}\label{propdualQ}
Define $w'\equiv \hat J J\,v$ and $v'\equiv\hat J J\,w$. Then $w'\in{\cal A}(R')$ and $v'\in\hat{\cal A}(R')$ are isometries, $w'\in\Hom(\id,\rho')$, $v'\in\Hom(\id,\gamma')$, and $w'^{\dagger}v'=\lambda^{-1/2}\one$. Therefore $\lbrace\gamma',v',w'\rbrace$ is the Q-system of the complementary inclusion ${\cal A}(R')\subset\hat{\cal A}(R')$. It is the image of the Q-system $\lbrace\gamma,v,w\rbrace$ of $R$ under the commutant correspondence, with the roles of the two isometries exchanged: $w'=\sigma(v)$, and $\gamma'(v')=\sigma(w)$ with $w$ seen as an intertwiner between $\gamma$ and $\gamma^2$.
\end{prop}
\begin{proof}
From $\hat J J\,\gamma(\hat a)=\hat a\,\hat J J$ and \req{intertw}, $w'\hat a=\hat J J\,\gamma(\hat a)\,v=\hat a\,w'$, so $w'\in(\hat{\cal A}(R))'={\cal A}(R')$, and $w'a'=\hat J J\,a'\,v=\rho'(a')\,w'$ for $a'\in{\cal A}(R')$, which commutes with $v$. In the same way $v'a=\hat J J\,\rho(a)\,w=a\,v'$ for $a\in{\cal A}(R)$, so $v'\in\hat{\cal A}(R')$, and $v'\hat a'=\hat J J\,\hat a'\,w=\gamma'(\hat a')\,v'$ for $\hat a'\in\hat{\cal A}(R')$. Finally $w'^\dagger v'=v\dg w=\lambda^{-1/2}$. The isometries of an irreducible inclusion are unique up to phases, and the Q-system is written in terms of them (section \ref{SecIIQ}). The last statement follows from $\gamma'(v')=(\hat J J)^2\,w\,J\hat J=\sigma(w)$.
\end{proof}

We can now apply to $R'$ the construction of charged isometries of section \ref{SecIIorder}, \req{chargephi}. These are the non-local operators of $R'$. To distinguish them from the order parameters $\psi_r^i$ of $R$ we call them {\sl disorder parameters} and write
\be\label{tau}
\tau_\alpha^j\equiv\sqrt{\frac{\lambda}{d_\alpha}}\;\omega'^{\,j\,\dagger}_\alpha\,v'=U_{\gamma_\alpha}\dg\,\sqrt{\frac{\lambda}{d_\alpha}}\;W_\alpha^{j\,\dagger}\,w\;\in\hat{\cal A}(R')\,,\qquad \tau_\alpha^j\,a'=\rho'_\alpha(a')\,\tau_\alpha^j\,,\quad a'\in{\cal A}(R')\,.
\ee
The second expression, which follows from \req{decomprime}, gives the disorder parameters of $R'$ directly in terms of the Q-system of $R$. The isometry $v'=\hat J J\,w=\sum_{\alpha,j}\sqrt{d_\alpha/\lambda}\;\omega'^{\,j}_\alpha\,\tau^j_\alpha$ is the master charge of $R'$. In example (B), the disorder parameters are the class sums $\tau_c=\sum_{g\in c}\tau_g$ of the twist operators $\tau_g$, which implement $g$ in $B_1$ and act trivially in $B_2$ (\cite{Casini:2019kex}; \cite{Casini:2020rgj}, eqs.~(2.13) and (2.14)), up to a factor in ${\cal A}(R')$, which is a number only when the class has one element. In example (A) they are the twists that implement the group elements on the ball. What is order and what is disorder is completely conventional in the present framework: the whole structure is symmetric under $R\leftrightarrow R'$. The only fundamental aspect is that they come together. The dual structure of inclusions can be pictured via the quantum complementarity diagram \cite{Casini:2020rgj,Magan:2020ake}
\begin{eqnarray}
\hat{\mathcal{A}}(R) & \overset{\varepsilon_R}{\longrightarrow} & \mathcal{A}(R)\nonumber \\
\updownarrow' &  & \updownarrow'\label{diagram}\\
\mathcal{A}(R') & \overset{\varepsilon_{R'}}{\longleftarrow} & \hat{\mathcal{A}}(R')\,.\nonumber
\end{eqnarray}
The conditional expectations $\varepsilon_R$ and $\varepsilon_{R'}$ are dual to each other  \cite{CONNES1980153,Longo:1994xe}. What we have added to this picture is that the non-local operators on one side of the diagram, with their OPE, are explicitly determined by those of the other side. The diagram is completed with the categories attached to each algebra in section \ref{SecIVcat} (figure \ref{fig:square}).

\section{Generalized DHR categories from Haag duality violations}\label{SecIII}

In the previous section the HDV of a region was encoded in a Q-system, or equivalently in the OPE of its order parameters, which give the larger algebra in terms of the smaller one and a finite set of charged operators with their product formula. This leaves a question. The order parameters create the endomorphisms $\rho_r$, and the coefficients of their OPE are intertwiners between $\rho_t$ and $\rho_r\rho_s$. What is the structure formed by these charges and their vertices, and what are the numbers contained in the OPE? We now describe how the generalized DHR category of the region, with its fusion rules and $F$ matrices, follows from this data, how the braiding or permutation symmetry is obtained from the HDV of other regions, and how the generalized DHR category of the complementary region is computed from that of $R$.

\subsection{The generalized DHR category and the visible sectors}\label{SecIIIlayers}

The order parameters $\psi_r^i$ create the sectors $\rho_r$ appearing in $\rho$. Products of order parameters create compositions $\rho_r\rho_s$, which decompose again into irreducible endomorphisms of ${\cal A}$. We are then led to the following definition.

\begin{defi}\label{defDHR}
The \emph{generalized DHR category} of the region $R$ is the category $\gen\rho$ generated by the dual canonical endomorphism. Its objects are the endomorphisms of ${\cal A}(R)$ obtained from the powers $\rho^k$, $k\geq 0$, by direct sums and by decomposition into sub-endomorphisms. Its arrows are the intertwiners $\Hom(\mu,\nu)\subset{\cal A}(R)$. The product of objects is the composition $\mu\nu$, and the product of intertwiners is the product $t_1\times t_2$ of \req{tensor}.
\end{defi}

The same definition applies to any endomorphism $\mu$: the category $\gen\mu$ generated by $\mu$ has as objects the subsectors of direct sums of powers of $\mu$, and as arrows all their intertwiners. In words, it contains all the charges that are obtained by fusing $\mu$ with itself, and all the vertices between them.

The category $\gen\rho$ is a rigid C$^*$-tensor category: all its sectors have finite dimension and a conjugate \cite{Longo:1989tt,bischoff2015tensor}. It may have infinitely many sectors, since a finite index does not bound the number of sectors appearing in the powers of $\rho$. But only finitely many of them are visible, in the sense defined below, and the OPE of the order parameters closes on these. When $\gen\rho$ has finitely many sectors it is a unitary fusion category \cite{etingof2016tensor}. In words: rigid means that every charge has an anticharge, C$^*$ that the spaces of intertwiners are Hilbert spaces, and fusion that there are finitely many irreducible charges. Nothing in what follows needs this, except where we say so explicitly. Notice also that $\gen\rho$ is generated by one HDV inclusion, and it can be different from the standard DHR category of the net, when the latter makes sense: here we are generalizing the concept from ball-shaped regions to general regions. For example, for regions formed by two balls in $d>1$, or two intervals in $d=1$, $\rho$ is a sum of products $\rho^{(1)}_r\bar\rho^{(2)}_r$ of a DHR sector localized in one component and its conjugate localized in the other \cite{Kawahigashi:1999jz,Casini:2025lfn}. In example (A), $\gen\rho$ is the category ${\rm Rep}\,G$ of the representations of $G$ (\cite{Longo:1994xe}, section 5; \cite{Bischoff:2020iac}, Proposition 9.3), while for the complementary region $B'$ the generalized DHR category $\gen{\rho'}$ is generated by the automorphisms $\rho'_g$ labelled by the group elements, with the fusion rules of the group up to the order of the products (section \ref{SecIIIdual}).

An important feature is that not all sectors of the category have order parameters. We introduce the following terminology.

\begin{defi}\label{defvisible}
An irreducible sector of $\gen\rho$ is \emph{visible} if it is equivalent to one of the $\rho_r$ appearing in $\rho$, and \emph{invisible} otherwise.
\end{defi}

In the language of subfactors, the visible sectors are the irreducible subsectors of the dual canonical endomorphism, which are the ones that have charged intertwiners in the larger algebra, and for an extension of nets ${\cal A}\subset{\cal B}$ they are the sectors of ${\cal A}$ contained in the vacuum representation of ${\cal B}$ (\cite{Longo:1994xe}, Lemma 4.5, Corollary 4.6 and Proposition 3.4).

\begin{prop}\label{propvisible}
(a) An irreducible endomorphism $\mu$ of ${\cal A}(R)$ has a non-zero charged intertwiner in $\hat{\cal A}(R)$, $\psi\, a=\mu(a)\,\psi$, if and only if it is visible, and the space of such intertwiners has dimension $N_\mu\leq d_\mu$, since by Frobenius reciprocity \cite{Longo:1989tt,Longo:1990II} $N_\mu$ is the number of times that the irreducible inclusion map $\iota$, of dimension $\lambda^{1/2}$, is contained in $\iota\mu$, of dimension $\lambda^{1/2}d_\mu$ (the notation is that of section \ref{SecIIorder}). (b) The products of order parameters only contain visible sectors: if $y$ is an intertwiner between an invisible sector $\mu$ and $\rho_r\rho_s$, then $y\dg\,\psi_r^i\psi_s^j=0$.
\end{prop}
\noindent For (b) notice that $y\dg\psi_r^i\psi_s^j\in\hat{\cal A}(R)$ is a charged intertwiner for $\mu$, which must vanish by (a). In general the visible sectors are not closed under fusion, and $\gen\rho$ does contain invisible sectors. For two balls and a non-abelian group $G$ the visible sectors are the products $\rho^{(1)}_r\bar\rho^{(2)}_r$ of the DHR sector of a representation $r$ in one ball and its conjugate in the other, while their fusion contains the invisible sectors $\rho^{(1)}_t\bar\rho^{(2)}_u$, $t\neq u$; for the two-interval inclusion of the Ising model the visible sectors are $(1,\bar 1)$, $(\varepsilon,\bar\varepsilon)$, $(\sigma,\bar\sigma)$ and the invisible ones $(1,\bar\varepsilon)$, $(\varepsilon,\bar 1)$. Invisible sectors appear in the intermediate channels of the category but they are not created from the vacuum by any non-local operator of $R$.

\begin{aside}
This aside summarizes known facts of subfactor theory that clarify what determines what; the reader interested in the physics can skip it. It is important to keep apart two layers of data, and to say which one determines the other. The first is the \emph{category data}, namely $\gen\rho$ as a tensor category: its objects, its intertwiners and its product. Choosing orthonormal bases in the finite dimensional spaces $\Hom(\rho_t,\rho_r\rho_s)$ this is a set of numbers: the fusion multiplicities $N_{rs}^t=\dim\Hom(\rho_t,\rho_r\rho_s)$ and the $F$ matrices defined below, up to the freedom of changing the bases \cite{davidovich2013arithmeticmodularcategories}. A braiding, when there is one, is additional data (section \ref{SecIIIbraid}). The second is the \emph{Q-system data}: one particular object $\rho$ of the category together with the two intertwiners $w\in\Hom(\id,\rho)$ and $x\in\Hom(\rho,\rho^2)$. In terms of numbers, this is given by the multiplicities $N_r$ and the components of $x$ which, by \req{OPE} and \req{xfromT}, are the OPE coefficients of the order parameters. The logic goes in one direction. The HDV inclusion and its Q-system are the same data (section \ref{SecIIQ}). The Q-system determines the category $\gen\rho$, with its fusion rules and its $F$ matrices up to gauge, the dual category $\gen\gamma$ (section \ref{SecIIIdual}), and the OPE. The converse fails: a category carries in general several inequivalent Q-systems, even on the same object, and they give non-isomorphic inclusions. Their dual categories depend only on the Morita class of the Q-system, that is on its category of modules (\cite{bischoff2015tensor}, after Definition 3.8 and section 3.5; \cite{Muger:2003}). Hence the Q-system, that is the HDV inclusion, is the finer datum, and it is the one that fixes the topological maps of section \ref{SecIV}. The following proposition states the two directions.

\begin{prop}\label{propcatQ}
(a) The category determines all its Q-systems: for each object $\rho$ they are the solutions, inside the finite dimensional spaces $\Hom(\id,\rho)$ and $\Hom(\rho,\rho^2)$, of a finite set of polynomial equations whose coefficients are the fusion multiplicities and the $F$ matrices. (b) Conversely, one concrete HDV inclusion ${\cal A}(R)\subset\hat{\cal A}(R)$, equivalently ${\cal A}(R)$ together with the non-local operators of $R$, determines $\gamma,\rho,v,w$ up to unitary equivalence, and therefore the full category $\gen\rho$, including its $F$ matrices.
\end{prop}
\begin{proof}
(a) The relations satisfied by $\lbrace\rho,w,x\rbrace$, namely $x\dg x=\one$, $w\dg x=\rho(w\dg)x=\lambda^{-1/2}\one$, $x\,x=\rho(x)\,x$ and $x\,x\dg=\rho(x\dg)\,x$ (section \ref{SecIIOPE}), are equalities between intertwiners built from $w$ and $x$ by composition, adjoints and products with identities. Expanding $w$ and $x$ in bases they become polynomial identities for the coefficients; these are written explicitly in the next subsection. (b) The canonical endomorphism is determined by the pair of algebras and the vacuum, and a different cyclic and separating vector changes it by an inner automorphism (section \ref{SecIIQ}). The isometries $v$ and $w$ are unique up to phases by irreducibility. The category is by definition generated by the concrete endomorphism $\rho$ of ${\cal A}(R)$, and all its spaces of intertwiners are subspaces of ${\cal A}(R)$.
\end{proof}

Hence nothing is lost: the subfactor determines the category.
\end{aside}

\subsection{Fusion and $F$ matrices from the OPE}\label{SecIIIF}

\begin{figure}[ht]
\centering
\begin{tikzpicture}[scale=0.9,>=stealth,every node/.style={font=\small}]
\begin{scope}
\draw[thick] (0,0) -- (0,1);
\draw[thick] (0,1) -- (-1.2,2.6);
\draw[thick] (-0.6,1.8) -- (0,2.6);
\draw[thick] (0,1) -- (1.2,2.6);
\fill (0,1) circle (1.6pt);
\fill (-0.6,1.8) circle (1.6pt);
\node[above] at (-1.2,2.6) {$r$};
\node[above] at (0,2.6) {$s$};
\node[above] at (1.2,2.6) {$t$};
\node[below left] at (-0.25,1.5) {$p$};
\node[right] at (0,0.45) {$u$};
\node at (0,-0.5) {$e^{rs}_{p}\;e^{pt}_{u}$};
\end{scope}
\node at (3.0,1.3) {$=\ \displaystyle\sum_{q}\,\big[F^{rst}_u\big]_{pq}$};
\begin{scope}[xshift=6.0cm]
\draw[thick] (0,0) -- (0,1);
\draw[thick] (0,1) -- (1.2,2.6);
\draw[thick] (0.6,1.8) -- (0,2.6);
\draw[thick] (0,1) -- (-1.2,2.6);
\fill (0,1) circle (1.6pt);
\fill (0.6,1.8) circle (1.6pt);
\node[above] at (-1.2,2.6) {$r$};
\node[above] at (0,2.6) {$s$};
\node[above] at (1.2,2.6) {$t$};
\node[below right] at (0.25,1.5) {$q$};
\node[right] at (0,0.45) {$u$};
\node at (0,-0.5) {$\rho_r\big(e^{st}_{q}\big)\;e^{rq}_{u}$};
\end{scope}
\end{tikzpicture}
\caption{The two orthonormal bases of $\Hom(\rho_u,\rho_r\rho_s\rho_t)$ as fusion trees, related by the unitary matrix $F^{rst}_u$ of \req{Fdef}.}
\label{fig:Fmove}
\end{figure}
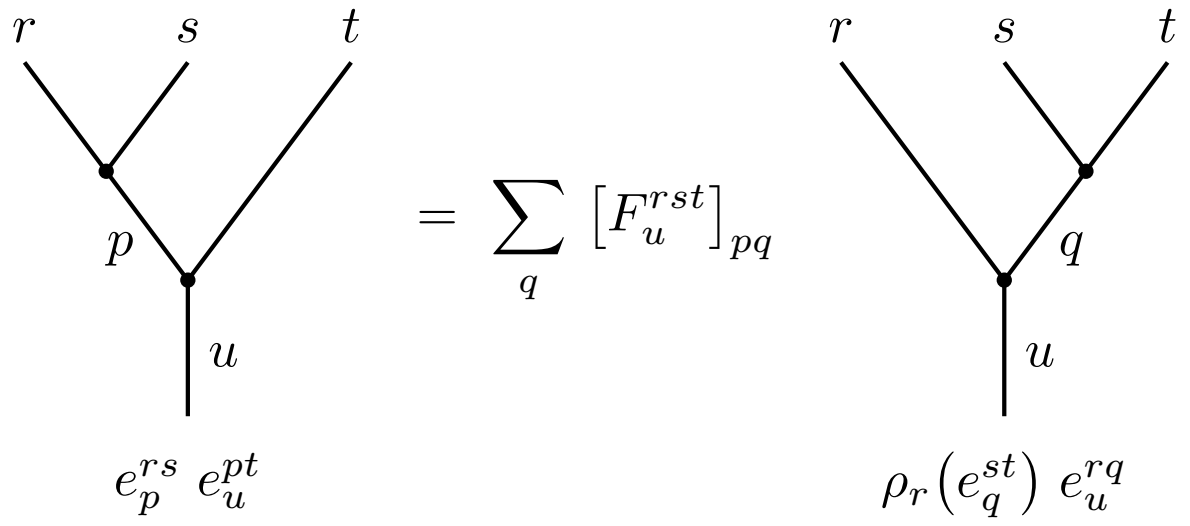

The coefficients of the OPE \req{OPE} are operators. We now extract the numbers they contain, and ask which part of the category these numbers fix; we come back to this question at the end of the subsection. To do so we choose bases in the spaces $\Hom(\rho_t,\rho_r\rho_s)$. To keep the notation light we write the formulas of this section in the simplest case: $\rho$ multiplicity free, so that there is one order parameter $\psi_r$ for each visible sector, and spaces $\Hom(\rho_t,\rho_r\rho_s)$ of dimension at most one. The general case only adds multiplicity and basis indices, and it is written right after the theorem. Let then $e^{rs}_t$ be an isometry spanning $\Hom(\rho_t,\rho_r\rho_s)$. The \emph{scalar OPE coefficients} are the numbers $C^{rs}_t$ defined by
\be\label{scalarOPE}
T^{rs}_{t}=C^{rs}_{t}\;e^{rs}_{t}\,,\qquad\qquad \psi_r\,\psi_s=\sum_t C^{rs}_t\;e^{rs}_t\,\psi_t\,.
\ee
In this language the normalization \req{pw} reads $\sum_{t}|C^{rs}_{t}|^2=1$. The $F$ matrices encode the associativity of the fusion of sectors. The space $\Hom(\rho_u,\rho_r\rho_s\rho_t)$ has two natural orthonormal bases, obtained by fusing first $r$ with $s$ or first $s$ with $t$, and $F$ is the unitary matrix relating them,
\be\label{Fdef}
e^{rs}_{p}\;e^{pt}_{u}=\sum_{q}\big[F^{rst}_u\big]_{pq}\;\rho_r\big(e^{st}_{q}\big)\;e^{rq}_{u}\,.
\ee
Both sides belong to $\Hom(\rho_u,\rho_r\rho_s\rho_t)$. On the left, $e^{pt}_u\in\Hom(\rho_u,\rho_p\rho_t)$, and $e^{rs}_p\in\Hom(\rho_p,\rho_r\rho_s)$ also intertwines $\rho_p\rho_t$ with $\rho_r\rho_s\rho_t$: it is the same operator, $e^{rs}_p\times\one$ in the notation of \req{tensor}. On the right, $e^{st}_q\in\Hom(\rho_q,\rho_s\rho_t)$, so that applying the endomorphism $\rho_r$ gives $\rho_r(e^{st}_q)=\one\times e^{st}_q\in\Hom(\rho_r\rho_q,\rho_r\rho_s\rho_t)$, and $e^{rq}_u\in\Hom(\rho_u,\rho_r\rho_q)$. Each family is orthonormal, because $e^{rs\,\dagger}_{p}e^{rs}_{p'}=\delta_{pp'}$ and $e^{st\,\dagger}_{q}e^{st}_{q'}=\delta_{qq'}$, and each spans the space, because $\rho_r\rho_s\rho_t\simeq\oplus_p\,\rho_p\,\rho_t\simeq\oplus_q\,\rho_r\,\rho_q$. Hence $F^{rst}_u$ is a unitary matrix. The two bases are represented as fusion trees in figure \ref{fig:Fmove}: on the left $r$ and $s$ fuse first into $p$, and then $p$ and $t$ into $u$; on the right $s$ and $t$ fuse first into $q$, and then $r$ and $q$ into $u$. A change of the phases of the $e^{rs}_{t}$ (a ``gauge transformation'') changes the $F$ matrices, and only gauge invariant combinations are data of the category. For a group, these are the Racah-Wigner $6j$ symbols familiar from the recoupling of angular momenta. Our definition \eqref{Fdef} is the convention of \cite{davidovich2013arithmeticmodularcategories} up to complex conjugation.

Inserting \req{scalarOPE} in the associativity relation \req{opboot}, and using \req{Fdef} to write both sides in the same basis, we obtain our first result.

\begin{theorem}[Bootstrap]\label{thmboot}
The OPE coefficients of the order parameters solve a bootstrap equation whose kernel is the $F$ matrix of the generalized DHR category: for visible sectors $r,s,t,u,q$,
\be\label{scboot}
\sum_{p}C^{rs}_{p}\;C^{pt}_{u}\;\big[F^{rst}_u\big]_{pq}
=C^{st}_{q}\;C^{rq}_{u} \,.
\ee
Only matrix elements of $F$ whose six labels are visible appear in this equation. For an invisible $q$ the right hand side vanishes, and the equation becomes the homogeneous condition $\sum_pC^{rs}_pC^{pt}_u[F^{rst}_u]_{pq}=0$.
\end{theorem}

This is the analogue, for HDV operators, of the crossing or bootstrap equations of conformal field theory. We derive it in the general case, with multiplicities.

\noindent\textbf{General form of the bootstrap equation, and proof of the theorem.} Let $e^{rs}_{t,\chi}$, $\chi=1,\cdots,N_{rs}^t$, be an orthonormal basis of $\Hom(\rho_t,\rho_r\rho_s)$, with the scalar product given by $e\dg e'\in\Hom(\rho_t,\rho_t)=\mathbb{C}$. The scalar OPE coefficients are the components
\be\label{scalarOPEgen}
T^{rs,ij}_{t,k}=\sum_\chi C^{rs,ij}_{t,k;\chi}\;e^{rs}_{t,\chi}\,,\qquad\qquad C^{rs,ij}_{t,k;\chi}=e^{rs\,\dagger}_{t,\chi}\;T^{rs,ij}_{t,k}\,,
\ee
the normalization \req{pw} reads $\sum_{t,k,\chi}|C^{rs,ij}_{t,k;\chi}|^2=1$, and the $F$ matrices are defined by
\be\label{Fgen}
e^{rs}_{p,\chi}\;e^{pt}_{u,\chi'}=\sum_{q,\chi'',\chi'''}\big[F^{rst}_u\big]_{(p\chi\chi'),(q\chi''\chi''')}\;\rho_r\big(e^{st}_{q,\chi''}\big)\;e^{rq}_{u,\chi'''}\,.
\ee
The gauge transformations are the unitary changes of the bases $e^{rs}_{t,\chi}$ and of the isometries $\omega_r^i$. Inserting \req{scalarOPEgen} in the left hand side of \req{opboot} we get $\sum C^{rs,ij}_{p,l;\chi}\,C^{pt,lk}_{u,m;\chi'}\;e^{rs}_{p,\chi}\,e^{pt}_{u,\chi'}$, and in the right hand side $\sum C^{st,jk}_{q,n;\chi''}\,C^{rq,in}_{u,m;\chi'''}\;\rho_r(e^{st}_{q,\chi''})\,e^{rq}_{u,\chi'''}$. Using \req{Fgen} in the first expression, and that the operators $\rho_r(e^{st}_{q,\chi''})\,e^{rq}_{u,\chi'''}$ are linearly independent, we obtain, for visible sectors $r,s,t,u,q$ and all the indices,
\be\label{scbootgen}
\sum_{p,l,\chi,\chi'}C^{rs,ij}_{p,l;\chi}\;C^{pt,lk}_{u,m;\chi'}\;\big[F^{rst}_u\big]_{(p\chi\chi'),(q\chi''\chi''')}
=\sum_{n}C^{st,jk}_{q,n;\chi''}\;C^{rq,in}_{u,m;\chi'''} \,.
\ee
This is the general form of \req{scboot}, and it proves Theorem \ref{thmboot}. The sectors $r,s,t,u,p$ that contribute are visible, because the coefficient operators vanish otherwise (Proposition \ref{propvisible}); for an invisible intermediate sector $q$ the right hand side vanishes.

\noindent\textbf{The Q-system in components.} The bootstrap equation can be read in two directions. Given the category, \req{scboot} is a set of quadratic equations for the OPE coefficients. Given the OPE coefficients, it is a set of linear equations for the $F$ matrices. To make this precise we write the relations of a Q-system in terms of the OPE coefficients. In particular, the associativity relation \req{opboot} is the associativity axiom of the Q-system written in components.

Let $\rho\simeq\oplus_r N_r\,\rho_r$ be given, with $\rho_0=\id$, $N_0=1$, isometries $\omega_r^i\in\Hom(\rho_r,\rho)$ and $w=\omega_0$, together with operators $T^{rs,ij}_{t,k}\in\Hom(\rho_t,\rho_r\rho_s)$. Define $x$ by \req{xfromT}, which in the notation of \req{tensor} reads $x=\sum\sqrt{d_rd_s/(\lambda d_t)}\;(\omega_r^i\times\omega_s^j)\;T^{rs,ij}_{t,k}\;\omega_t^{k\,\dagger}$. The relations defining a Q-system are
\be\label{Qax}
w\dg x=\rho(w\dg)\,x=\lambda^{-1/2}\,,\qquad x\,x=\rho(x)\,x\,,\qquad x\dg x=\one\,,\qquad x\,x\dg=\rho(x\dg)\,x\,.
\ee

\begin{prop}\label{propcomp}
The triple $\lbrace\rho,w,x\rbrace$ satisfies \req{Qax} if and only if the operators $T^{rs,ij}_{t,k}$ satisfy:

\noindent (i) the unit relations $T^{0s,j}_{t,k}=T^{s0,j}_{t,k}=\delta_{st}\,\delta_{jk}\,\one$;

\noindent (ii) the associativity relation \req{opboot};

\noindent (iii) the normalization
\be\label{dualnorm}
\sum_{r,s,i,j}\frac{d_r\,d_s}{\lambda\,d_t}\;T^{rs,ij\,\dagger}_{t,k}\,T^{rs,ij}_{t,k'}=\delta_{kk'}\,\one\,;
\ee
(iv) for all labels, $\sum_{p,l}(d_s d_t/d_p)\;T^{rs,ij}_{p,l}\;T^{ts',i'j'\,\dagger}_{p,l}=\sum_{q,n}d_q\;\rho_r\big(T^{qs',nj'}_{s,j}\big)\dg\;T^{rq,in}_{t,i'}$.

\noindent Moreover (iv) follows from (i)-(iii), and the normalization \req{pw} follows from (i)-(iv).
\end{prop}
The proof is a direct computation. The reader interested in the logic rather than in the details only needs the statement: the relations of a Q-system are the unit conditions, the associativity and the normalization of the OPE.

\begin{proof}
An operator in $\Hom(\rho,\rho^2)$ is uniquely written as $\sum(\omega_r^i\times\omega_s^j)\,t^{rs,ij}_{t,k}\,\omega_t^{k\,\dagger}$ with $t^{rs,ij}_{t,k}\in\Hom(\rho_t,\rho_r\rho_s)$, by inserting decompositions of the identity on the two sides, as explained after \req{xfromT}, and similarly for the other spaces involved; the components are extracted using $\omega_t^{k\,\dagger}\omega_{t'}^{k'}=\delta_{tt'}\delta_{kk'}$. The proof consists in computing the components of the two sides of each relation in \req{Qax}, using $\omega_t^{k\,\dagger}\rho(a)=\rho_t(a)\,\omega_t^{k\,\dagger}$. For the first relation in \req{Qax}, with the convention \req{tensor}, $w\dg(\omega_r^i\times\omega_s^j)=w\dg\omega_r^i\,\rho_r(\omega_s^j)=\delta_{r0}\,\omega_s^j$, so that the components of $w\dg x$ are $\sqrt{d_s/(\lambda d_t)}\;T^{0s,j}_{t,k}$, and comparing with $\lambda^{-1/2}\one=\lambda^{-1/2}\sum\omega_t^k\omega_t^{k\,\dagger}$ gives the first unit relation. In the same way, $\omega_r^i\times\omega_s^j=\rho(\omega_s^j)\,\omega_r^i$ gives $\rho(w\dg)\,(\omega_r^i\times\omega_s^j)=\rho(w\dg\omega_s^j)\,\omega_r^i=\delta_{s0}\,\omega_r^i$, and then
\be
\rho(w\dg)\,x=\sum_{r,t,i,k}\sqrt{\frac{d_r}{\lambda\,d_t}}\;\omega_r^i\;T^{r0,i}_{t,k}\;\omega_t^{k\,\dagger}\,.
\ee
Multiplying by $\omega_r^{i\,\dagger}$ on the left and by $\omega_t^k$ on the right, and comparing with $\lambda^{-1/2}\one$, we get $T^{r0,i}_{t,k}=\delta_{rt}\,\delta_{ik}\,\one$, which is the second unit relation. For the second relation in \req{Qax} one finds (multiplicity indices omitted)
\bea
x\,x&=&\sum\frac{\sqrt{d_rd_sd_t}}{\lambda\sqrt{d_u}}\;(\omega_r\times\omega_s\times\omega_t)\Big[\sum_p T^{rs}_p\,T^{pt}_u\Big]\omega_u\dg\,,\nonumber\\
\rho(x)\,x&=&\sum\frac{\sqrt{d_rd_sd_t}}{\lambda\sqrt{d_u}}\;(\omega_r\times\omega_s\times\omega_t)\Big[\sum_q\rho_r(T^{st}_q)\,T^{rq}_u\Big]\omega_u\dg\,,
\eea
which gives (ii). For the third, $x\dg x=\sum (d_rd_s/\lambda)(d_td_{t'})^{-1/2}\;\omega_t^k\;T^{rs\,\dagger}_{t,k}T^{rs}_{t',k'}\;\omega_{t'}^{k'\,\dagger}$, and $T^{rs\,\dagger}_{t,k}T^{rs}_{t',k'}$ vanishes for $t\neq t'$; this is (iii). For the last relation we write $c^{rs}_t\equiv\sqrt{d_rd_s/(\lambda d_t)}$, so that $x=\sum c^{rs}_t\,(\omega_r\times\omega_s)\,T^{rs}_t\,\omega_t\dg$, and we omit again the multiplicity indices. On the left hand side, $\omega_p\dg\omega_{p'}=\delta_{pp'}$ gives
\be\label{xxdag}
x\,x\dg=\sum_{r,s,t,s',p}c^{rs}_p\,c^{ts'}_p\;(\omega_r\times\omega_s)\;T^{rs}_p\,T^{ts'\,\dagger}_p\;(\omega_t\times\omega_{s'})\dg\,.
\ee
On the right hand side, $(\omega_q\times\omega_{s'})\dg=\omega_q\dg\,\rho(\omega_{s'}\dg)$ gives $\rho(x\dg)=\sum c^{qs'}_s\,\rho(\omega_s)\,\rho(T^{qs'\,\dagger}_s)\,\rho(\omega_q\dg)\,\rho^2(\omega_{s'}\dg)$, and we multiply it by $x=\sum c^{rq'}_t\,\rho(\omega_{q'})\,\omega_r\,T^{rq'}_t\,\omega_t\dg$. Four steps bring the product to the form \req{xxdag}. First, $\rho^2(\omega_{s'}\dg)\,\rho(\omega_{q'})=\rho\big(\rho(\omega_{s'}\dg)\,\omega_{q'}\big)=\rho\big(\omega_{q'}\,\rho_{q'}(\omega_{s'}\dg)\big)$. Then $\rho(\omega_q\dg)\,\rho\big(\omega_{q'}\,\rho_{q'}(\omega_{s'}\dg)\big)=\delta_{qq'}\,\rho\big(\rho_q(\omega_{s'}\dg)\big)$. Second, moving $\omega_r$ to the left with $\rho(y)\,\omega_r=\omega_r\,\rho_r(y)$, each term becomes $\rho(\omega_s)\,\omega_r\;\rho_r\big(T^{qs'\,\dagger}_s\big)\;\rho_r\rho_q(\omega_{s'}\dg)\;T^{rq}_t\;\omega_t\dg$. Third, since $T^{rq}_t\in\Hom(\rho_t,\rho_r\rho_q)$, we have $\rho_r\rho_q(\omega_{s'}\dg)\,T^{rq}_t=T^{rq}_t\,\rho_t(\omega_{s'}\dg)$. Fourth, $\rho_t(\omega_{s'}\dg)\,\omega_t\dg=(\omega_t\times\omega_{s'})\dg$. Therefore
\be
\rho(x\dg)\,x=\sum_{r,s,t,s',q}c^{qs'}_s\,c^{rq}_t\;(\omega_r\times\omega_s)\;\rho_r\big(T^{qs'}_s\big)\dg\,T^{rq}_t\;(\omega_t\times\omega_{s'})\dg\,.
\ee
An operator in $\Hom(\rho^2,\rho^2)$ is uniquely written as $\sum(\omega_r\times\omega_s)\,y^{rs}_{ts'}\,(\omega_t\times\omega_{s'})\dg$ with $y^{rs}_{ts'}\in\Hom(\rho_t\rho_{s'},\rho_r\rho_s)$, because $(\omega_r\times\omega_s)\dg(\omega_{r'}\times\omega_{s''})=\delta_{rr'}\delta_{ss''}$. Comparing the components of the two sides,
\be
\sum_p c^{rs}_p\,c^{ts'}_p\;T^{rs}_p\,T^{ts'\,\dagger}_p=\sum_q c^{qs'}_s\,c^{rq}_t\;\rho_r\big(T^{qs'}_s\big)\dg\,T^{rq}_t\,.
\ee
The coefficients are
\be
c^{rs}_p\,c^{ts'}_p=\frac{\sqrt{d_rd_sd_td_{s'}}}{\lambda\,d_p}\,,\qquad\qquad c^{qs'}_s\,c^{rq}_t=\frac{d_q\,\sqrt{d_rd_{s'}}}{\lambda\,\sqrt{d_sd_t}}\,,
\ee
and dividing by $\sqrt{d_rd_{s'}}/(\lambda\sqrt{d_sd_t})$ we get (iv), with the multiplicity indices as in the statement. That the last relation in \req{Qax} is a consequence of the others is shown in \cite{bischoff2015tensor}. Finally, any Q-system comes from a subfactor (\cite{bischoff2015tensor}, Theorem 3.11), in which the operators $\psi_r^i=\sqrt{\lambda/d_r}\,\omega_r^{i\,\dagger}v$ are isometries; then \req{pw} holds, as shown in section \ref{SecIIOPE}.
\end{proof}

\noindent\textbf{What the OPE determines.} Two levels of knowledge of the OPE have to be distinguished. The first is the OPE as an operator identity, \req{OPE}, with the coefficient operators $T^{rs,ij}_{t,k}$ known as operators of ${\cal A}(R)$, on which the endomorphisms $\rho_r$ act. This is the Q-system itself, and it determines the whole category $\gen\rho$, visible and invisible sectors, with its fusion rules and $F$ matrices. Every sector is a subsector of a power of $\rho$, and every intertwiner is an operator of ${\cal A}(R)$ that can in principle be computed (Proposition \ref{propcatQ}(b), in the aside of section \ref{SecIIIlayers}). In this sense the order parameters and their OPE have one and only one category associated with them. The second level is the scalar OPE, the numbers $C^{rs,ij}_{t,k;\chi}$, which are what one would extract, for example, from the correlation functions of the order parameters. Given the category, the bootstrap equation, together with the unit and normalization conditions of Proposition \ref{propcomp}, determines the scalar OPE coefficients of all its Q-systems, up to gauge. In the other direction, the scalar OPE coefficients constrain the $F$ matrices with visible labels, but in general they do not determine them. In the multiplicity free case, for fixed $r,s,t,u$, \req{scboot} only says that the unitary matrix $F^{rst}_u$ sends one given vector, with components $C^{rs}_pC^{pt}_u$, into another given vector, with components $C^{st}_qC^{rq}_u$, and a unitary matrix of size larger than one is not fixed by what it does to a single vector. Moreover, the matrix elements of $F$ with an invisible label enter only through the homogeneous conditions of Theorem \ref{thmboot}, or not at all. Whether the scalar data, perhaps together with the fusion rules, determine the category up to equivalence is a question that, as far as we know, is open in general. These statements are made precise in the aside at the end of this subsection.

In practice, given the category, the Q-systems are found by solving the bootstrap equations, together with the unit and normalization conditions, for the scalar OPE coefficients, modulo gauge. The standard example is the fixed point algebra of a finite group $G$. There the scalar OPE coefficients are the Clebsch-Gordan coefficients of $G$ (\cite{Longo:1994xe}, section 4), and \req{scboot}, in its general form with multiplicities \req{scbootgen}, is the relation between the Clebsch-Gordan coefficients and the $6j$ symbols, the $F$ matrices of ${\rm Rep}\,G$ \cite{davidovich2013arithmeticmodularcategories}: given ${\rm Rep}\,G$, the Clebsch-Gordan coefficients solve it, and conversely they give the $6j$ symbols.

\begin{aside}
In part (b) below, the \emph{coefficient operators of a channel} are the operators $T^{rs,ij}_{t,k}$, for fixed $r,s,t$ and all $i,j,k$, seen as elements of the space $\Hom(\rho_t,\rho_r\rho_s)$. There are $N_rN_sN_t$ of them, and they need not span this space, which has dimension $N_{rs}^t$.

\begin{prop}\label{propdet}
(a) Given the fusion rules and the $F$ matrices, the scalar OPE coefficients of all the Q-systems of the category are the solutions of the bootstrap equations, including those for an invisible intermediate sector $q$, in which the right hand side of \req{scboot} is zero, together with the condition that the products with the identity are trivial and the normalization conditions \req{dualnorm}, modulo gauge transformations. (b) If, for all visible $r,s,t$, the coefficient operators of the channel span $\Hom(\rho_t,\rho_r\rho_s)$, then every $F$ matrix with six visible labels can be computed from them alone: choosing the bases $e^{rs}_{t,\chi}$ among linear combinations of the $T$'s, the matrix elements of $F$ are the scalar products of the two sides of \req{Fdef}, which are products of $T$'s and of their images under the $\rho_r$. (c) In general \req{scboot} constrains, but does not determine, the visible $F$ matrices.
\end{prop}
\begin{proof}
Part (a) is Proposition \ref{propcomp} written in the bases $e^{rs}_{t,\chi}$, and it is Proposition \ref{propcatQ}(a) made explicit: \req{scboot} is $x\,x=\rho(x)\,x$, the unit conditions are $w\dg x=\rho(w\dg)x=\lambda^{-1/2}$, and the normalization condition \req{dualnorm} is $x\dg x=\one$. This last one is ``dual'' to \req{pw}: it sums over the incoming rather than the outgoing sectors. The remaining Q-system relation and \req{pw} then follow. For (b), the matrix elements of $F$ are the scalar products of the two sides of \req{Fdef},
\be
\big[F^{rst}_u\big]_{(p\chi\chi'),(q\chi''\chi''')}\,\one=\big(\rho_r(e^{st}_{q,\chi''})\,e^{rq}_{u,\chi'''}\big)\dg\;e^{rs}_{p,\chi}\,e^{pt}_{u,\chi'}\,,
\ee
which can be evaluated if the basis elements are known as operators, for example as linear combinations of the $T^{rs,ij}_{t,k}$. When the coefficient operators do not span the spaces of intertwiners, the remaining elements have to be obtained from the action of $\rho$ on ${\cal A}(R)$ as in Proposition \ref{propcatQ}(b). This happens, for example, when $N_{rs}^t>1$ while $N_r=N_s=N_t=1$, as for two intervals in a chiral theory whose fusion rules have multiplicities: there is then a single coefficient operator in a channel of dimension larger than one. (c) For fixed $r,s,t,u$, \req{scbootgen} is a linear condition on the unitary matrix $F^{rst}_u$. For each choice of the indices $i,j,k,m$ of the order parameters, it says that the row vector with components $\sum_{l}C^{rs,ij}_{p,l;\chi}C^{pt,lk}_{u,m;\chi'}$ (labelled by $(p\chi\chi')$) is sent by $F^{rst}_u$, acting by multiplication from the right, into the row vector with components $\sum_nC^{st,jk}_{q,n;\chi''}C^{rq,in}_{u,m;\chi'''}$ (labelled by $(q\chi''\chi''')$). A unitary matrix is determined by these conditions only if the first vectors span the whole space, which in general they do not. For instance, in the multiplicity free case there is a single vector for each $r,s,t,u$. Moreover, a row $p$ for which all the coefficients $C^{rs}_p$ vanish does not appear, and the matrix elements of $F$ with an invisible label enter only through the homogeneous conditions, or not at all.
\end{proof}
\end{aside}

\subsection{Braiding and permutation symmetry from the HDV of other regions}\label{SecIIIbraid}

So far, a single region $R$ has given us the charges, their fusion, and the associativity of the fusion, encoded in the $F$ matrices. What is still missing is the statistics of the charges: what happens when two of them are exchanged, which in $d>1$ distinguishes bosons from fermions, and in $d=1$ allows for anyons. This information is not contained in the Haag duality violation of a single region. The OPE of the order parameters \eqref{OPE} and its associativity \eqref{opboot} only involve multiplying the charged operators and composing their fusion vertices: nowhere does one charge go around another. To exchange two charges one has to move one past the other, through a region that separates them, and this is not part of the data of $R$ alone. Indeed, the same OPE is compatible with different statistics; for example, the same coefficients are consistent with a braiding and with its inverse. In the language of tensor categories, the braiding, given by the $R$ matrices, is an additional structure, not determined by the fusion rules and the $F$ matrices (\cite{davidovich2013arithmeticmodularcategories}, section 2.6). This could suggest that the braiding cannot be derived from Haag duality violations. We now show that it can.

In QFT, the braiding comes from the possibility of transporting charges. For two DHR endomorphisms $\mu,\nu$ localized in the same region one chooses a unitary charge transporter $U$ that moves $\mu$ to a spatially separated region, and the statistics operator\footnote{We write $\stat$ for statistics operators to distinguish them from the conditional expectations $\varepsilon$.} is $\stat(\mu,\nu)=\nu(U\dg)\,U\in\Hom(\mu\nu,\nu\mu)$ \cite{Doplicher:1971wk,Fredenhagen:1988fj,Casini:2025lfn}. The key observation is that charge transporters are themselves non-local operators, but of a region with two components: they commute with the additive operators of the complement of the two localization regions, and they cannot be additively generated in them \cite{Casini:2019kex,Casini:2020rgj,Casini:2025lfn}.

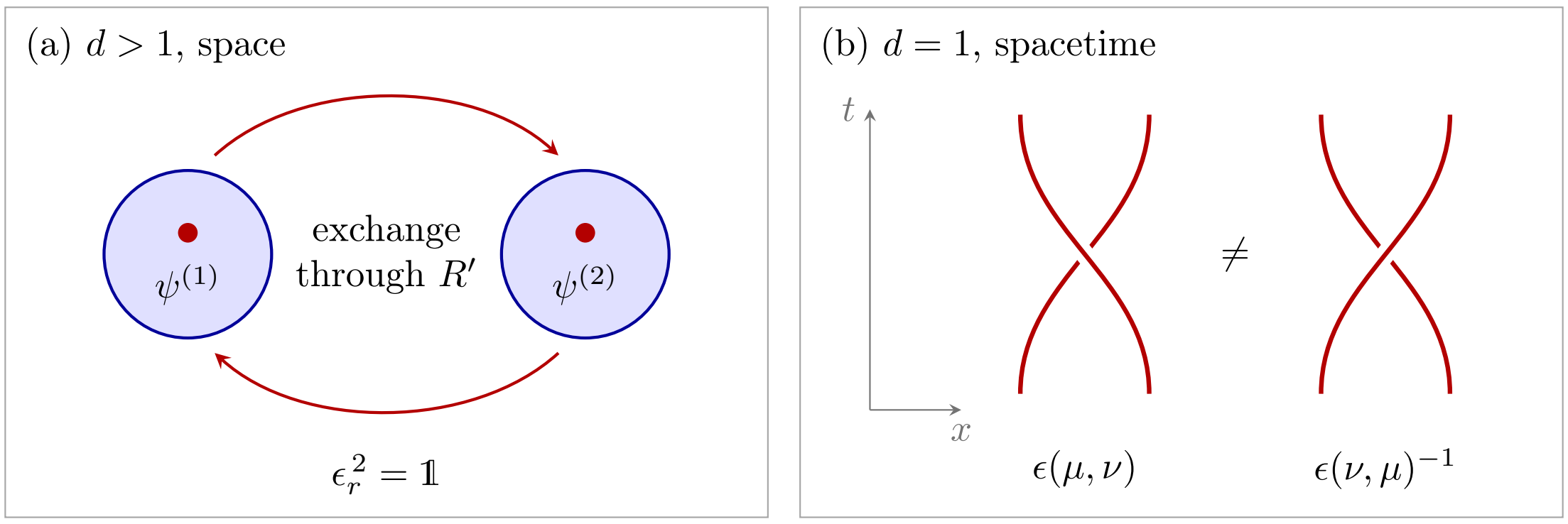
\begin{figure}[ht]
\centering
\begin{tikzpicture}[>=stealth,every node/.style={font=\small}]
\begin{scope}
\draw[figframe] (-0.35,-2.45) rectangle (6.75,2.3);
\node[anchor=north west] at (-0.3,2.25) {(a) $d>1$, space};
\draw[figball] (1.35,0) circle (0.78);
\draw[figball] (5.05,0) circle (0.78);
\fill[figord] (1.35,0.2) circle (2.6pt);
\fill[figord] (5.05,0.2) circle (2.6pt);
\node at (1.35,-0.28) {$\psi^{(1)}$};
\node at (5.05,-0.28) {$\psi^{(2)}$};
\draw[->,thick,figord] (1.6,0.92) .. controls (2.4,1.65) and (4.0,1.65) .. (4.8,0.92);
\draw[->,thick,figord] (4.8,-0.92) .. controls (4.0,-1.65) and (2.4,-1.65) .. (1.6,-0.92);
\node[align=center] at (3.2,0) {exchange\\ through $R'$};
\node at (3.2,-2.05) {$\stat_r^{\,2}=\one$};
\end{scope}
\begin{scope}[xshift=7.4cm]
\draw[figframe] (-0.35,-2.45) rectangle (6.75,2.3);
\node[anchor=north west] at (-0.3,2.25) {(b) $d=1$, spacetime};
\draw[->,black!55] (0.3,-1.45) -- (0.3,1.35) node[left] {$t$};
\draw[->,black!55] (0.3,-1.45) -- (1.15,-1.45) node[below] {$x$};
\draw[very thick,figord] (1.7,-1.3) .. controls (1.7,-0.2) and (2.9,0.2) .. (2.9,1.3);
\draw[line width=5pt,white] (2.9,-1.3) .. controls (2.9,-0.2) and (1.7,0.2) .. (1.7,1.3);
\draw[very thick,figord] (2.9,-1.3) .. controls (2.9,-0.2) and (1.7,0.2) .. (1.7,1.3);
\node at (2.3,-2.0) {$\stat(\mu,\nu)$};
\draw[very thick,figord] (5.7,-1.3) .. controls (5.7,-0.2) and (4.5,0.2) .. (4.5,1.3);
\draw[line width=5pt,white] (4.5,-1.3) .. controls (4.5,-0.2) and (5.7,0.2) .. (5.7,1.3);
\draw[very thick,figord] (4.5,-1.3) .. controls (4.5,-0.2) and (5.7,0.2) .. (5.7,1.3);
\node at (5.1,-2.0) {$\stat(\nu,\mu)^{-1}$};
\node at (3.7,0) {$\neq$};
\end{scope}
\end{tikzpicture}
\caption{The exchange of two charges. (a) In $d>1$, through the complementary region of two balls. (b) In $d=1$, as the two crossings of the world lines.}
\label{fig:exchange}
\end{figure}

The simplest example is example (B), a finite global symmetry group $G$, unbroken, in $d>1$. Let $\psi^{(1)\,i}_r$ and $\psi^{(2)\,i}_r$ be the charged fields of a multiplet $r$ localized in two balls $B_1$ and $B_2$, normalized as isometries. The neutral operator $U_r=\sum_i\psi^{(1)\,i}_r\,\psi^{(2)\,i\,\dagger}_r$ moves the charge $r$ from $B_2$ to $B_1$. It is a charge transporter, and it is the order parameter of the two-ball region of example (B) up to an additive operator of $B_2$ (a number for $d_r=1$): an operator that violates Haag duality for $B_1\cup B_2$. The statistics operator of the sector, $\stat_r=\rho_r(U_r\dg)\,U_r$, which is an additive operator of the region where the charge is localized, is built from it, and one finds
\be
\stat_r=\pm\sum_{i,j}\psi_r^i\,\psi_r^j\,\psi_r^{i\dagger}\,\psi_r^{j\dagger}\,,\qquad\qquad \stat_r^{\,2}=\one\,,
\ee
with $\psi_r^i$ the charged fields of the ball where the sector is localized (\cite{Casini:2025lfn}, eq.~(3.49)). The braiding is a permutation symmetry, and the statistics phase of each sector is a sign: the charges are bosons or fermions \cite{Doplicher:1971wk}. In $d>1$ the two orientations of the exchange are equivalent, because the charges of two balls can go around each other through the complementary region (figure \ref{fig:exchange}(a)). In $d=1$ they cannot. The two ways of exchanging them are the two crossings of the world lines in spacetime, and they give the braiding $\stat(\mu,\nu)$ and the opposite one, $\stat(\nu,\mu)^{-1}$ (figure \ref{fig:exchange}(b)). The braiding of the chiral sectors is obtained in the same way, from the charge transporters between two intervals, which are the non-local operators of the two-interval region.

\begin{aside}
For local extensions of nets the relation between the braiding and the OPE can be written explicitly: in the channels with $C^{rs}_t\neq0$, the $R$ matrices are ratios of OPE coefficients. We state it in the multiplicity free case of section \ref{SecIIIF}.

\begin{theorem}[Exchange relations]\label{thmexch}
For a local extension of a net, the exchange of the order parameters is given by the braiding of the sectors. Let ${\cal A}\subset{\cal B}$ be an extension of nets, with ${\cal B}$ relatively local with respect to ${\cal A}$ and ${\cal A}(O)\subset{\cal B}(O)$ irreducible of finite index, $\rho$ transportable, and charged isometries $\psi_r\in{\cal B}(O)$ with OPE coefficients $T^{rs}_t$. Then ${\cal B}$ is local if and only if $\stat(\rho,\rho)\,x=x$ \cite{Longo:1994xe}, and this holds if and only if, for all visible sectors,
\be\label{exchange}
\stat(\rho_r,\rho_s)\;T^{rs}_{t}=T^{sr}_{t}\,,\qquad\textrm{equivalently}\qquad \stat(\rho_r,\rho_s)\,\psi_r\,\psi_s=\psi_s\,\psi_r\,.
\ee
Writing $\stat(\rho_r,\rho_s)\,e^{rs}_{t}=R^{rs}_t\,e^{sr}_{t}$, this reads $C^{rs}_{t}\,R^{rs}_t=C^{sr}_{t}$: in the channels with $C^{rs}_t\neq0$ the $R$ matrices are ratios of OPE coefficients, and in particular $R^{rr}_t=1$ and $R^{rs}_t\,R^{sr}_t=1$.
\end{theorem}
\begin{proof}
The first statement is quoted. For the second we use the naturality of the braiding: the statistics operators commute with the intertwiners. For $S\in\Hom(\mu,\mu')$ and $T\in\Hom(\nu,\nu')$,
\be\label{natural}
\stat(\mu',\nu')\,(S\times T)=(T\times S)\,\stat(\mu,\nu)\,,
\ee
with the product \req{tensor} of intertwiners \cite{Doplicher:1971wk,Bischoff:2020iac}. Physically, the statistics operator is built by moving one of the two charges to a spacelike separated position and back, with charge transporters. An intertwiner is an additive operator localized with the charge. It can be carried along with the charge by the transporters, and once it is in the spacelike separated region the other endomorphism acts trivially on it. Hence acting with a local intertwiner on one of the charges before or after the exchange gives the same result.

The role of naturality in the argument is the following. The locality criterion is a condition on the braiding of the reducible endomorphism $\rho$ with itself. Naturality, applied to the isometries $\omega_r\in\Hom(\rho_r,\rho)$ that decompose $\rho$, turns it into conditions on the braiding of the irreducible sectors. Taking $S=\omega_r$ and $T=\omega_s$ in \req{natural},
\be\label{natomega}
\stat(\rho,\rho)\,(\omega_r\times\omega_s)=(\omega_s\times\omega_r)\,\stat(\rho_r,\rho_s)\,,\qquad\qquad \omega_r\times\omega_s=\rho(\omega_s)\,\omega_r\,.
\ee
In this notation \req{xfromT} reads $x=\sum_{r,s,t}c_{rst}\,(\omega_r\times\omega_s)\,T^{rs}_t\,\omega_t\dg$, with $c_{rst}=\sqrt{d_rd_s/(\lambda d_t)}$ symmetric in $r$ and $s$. Applying $\stat(\rho,\rho)$ and using \req{natomega} in each term we get the first of the following expressions, and exchanging the names of $r$ and $s$ in \req{xfromT} the second,
\be
\stat(\rho,\rho)\,x=\sum_{r,s,t}c_{rst}\;(\omega_s\times\omega_r)\;\stat(\rho_r,\rho_s)\,T^{rs}_t\;\omega_t\dg\,,\qquad\qquad x=\sum_{r,s,t}c_{rst}\;(\omega_s\times\omega_r)\;T^{sr}_t\;\omega_t\dg\,.
\ee
The isometries $\omega_s\times\omega_r$ have orthogonal ranges for different pairs $(s,r)$, and so do the $\omega_t$. Multiplying the two expressions by $(\omega_s\times\omega_r)\dg$ on the left and by $\omega_t$ on the right, we see that $\stat(\rho,\rho)\,x=x$ if and only if $\stat(\rho_r,\rho_s)\,T^{rs}_t=T^{sr}_t$ for all $r,s,t$. This is the first form of \req{exchange}. For the second form, by \req{OPE},
\be
\stat(\rho_r,\rho_s)\,\psi_r\,\psi_s=\sum_t\stat(\rho_r,\rho_s)\,T^{rs}_t\;\psi_t\,,\qquad\qquad \psi_s\,\psi_r=\sum_tT^{sr}_t\;\psi_t\,,
\ee
and the two are equal if and only if their coefficients are equal, by the uniqueness of the coefficients in \req{expa}. Finally, inserting $T^{rs}_t=C^{rs}_t\,e^{rs}_t$ in the first form gives $C^{rs}_t\,R^{rs}_t=C^{sr}_t$.
\end{proof}

\noindent\textbf{General form of the exchange relations.} For an extension of nets as in Theorem \ref{thmexch}, now with multiplicities, ${\cal B}$ is local if and only if $\stat(\rho_r,\rho_s)\,T^{rs,ij}_{t,k}=T^{sr,ji}_{t,k}$ for all visible sectors and all indices, and then $\stat(\rho_r,\rho_s)\,\psi_r^i\,\psi_s^j=\psi_s^j\,\psi_r^i$. Writing $\stat(\rho_r,\rho_s)\,e^{rs}_{t,\chi}=\sum_{\chi'}[R^{rs}_t]_{\chi\chi'}\,e^{sr}_{t,\chi'}$ for the $R$ matrices, this is $\sum_\chi C^{rs,ij}_{t,k;\chi}\,[R^{rs}_t]_{\chi\chi'}=C^{sr,ji}_{t,k;\chi'}$. The proof is the one given above, with $\stat(\rho,\rho)\,\rho(\omega_s^j)\,\omega_r^i=\rho(\omega_r^i)\,\omega_s^j\,\stat(\rho_r,\rho_s)$.

The link between this theorem and the HDV is literal in $d=1$. In $d=1$, for completely rational nets, the HDV inclusion of a two-interval region is isomorphic to the Longo-Rehren extension \cite{Kawahigashi:1999jz,Longo:1994xe}, which is local, so that Theorem \ref{thmexch} applies to this HDV inclusion as it stands. The braiding that enters is that of the products $\rho^{(1)}_r\bar\rho^{(2)}_r$ of a sector in one interval and its conjugate in the other, with opposite braidings in the two intervals, and \req{exchange} gives $R^{rr}_t=1$ and $R^{rs}_t\,R^{sr}_t=1$ in the channels with $C^{rs}_t\neq0$, whatever the braiding of the chiral sectors: the local fields are bosons. Hence the exchange relations of two intervals hold identically and do not determine the braiding of the chiral sectors. The braiding of the chiral sectors is obtained from the charge transporters between the two intervals, which are non-local operators of the two-interval region, through $\stat(\mu,\nu)=\nu(U\dg)\,U$, and the remaining modular data follow from $F$, $R$ and the dimensions by the standard formulas \cite{davidovich2013arithmeticmodularcategories}.
\end{aside}

The conclusion of this subsection is the following. A single HDV inclusion $\mathcal A(R)\subset\hat{\mathcal A}(R)$ gives its category with the fusion rules and the $F$ matrices, but not the braiding. The braiding of the sectors of $R$, which exists when they can be transported to disjoint regions, is information carried by the HDV of other regions, the regions with more components, whose non-local operators include the charge transporters. In particular, the HDV of the regions with two components determine the DHR category of the theory, that is, the category of the sectors localized in a ball with its braiding. For two balls or two intervals the sectors of $R$ are the products $\rho^{(1)}_r\bar\rho^{(2)}_r$ (section \ref{SecIIIlayers}). Restricting to one component $B_1$ we obtain the sectors $\rho^{(1)}_r$ as endomorphisms of $\mathcal A(B_1)$. Their intertwiners lie in $\mathcal A(B_1)$ and give the fusion rules and the $F$ matrices, and the charge transporters give the braiding.\footnote{The relation of the braiding, and of the mutual action of the two dual structures, with what is called 't Hooft and mixed anomalies in the generalized symmetry literature will be discussed in a separate contribution.}

\subsection{The generalized DHR category of the complementary region}\label{SecIIIdual}

The generalized DHR category $\gen{\rho'}$ of $R'$ is generated by $\rho'$, the image of $\gamma$ under the commutant correspondence of section \ref{SecIIcomp}, which reverses the order of the products. We use the following notation. For a tensor category ${\cal C}$, the \emph{opposite category} ${\cal C}^{\opp}$ has the same objects and arrows as ${\cal C}$, and the opposite product: the product of $\mu$ and $\nu$ in ${\cal C}^{\opp}$ is the product $\nu\mu$ of ${\cal C}$, and the same holds for the arrows (\cite{bischoff2015tensor}, section 3.3 and Remark 4.17). In this notation the commutant correspondence relates the two categories as $\gen{\rho'}\simeq\gen\gamma^{\,\opp}$ (Proposition \ref{propcomm}).

\begin{aside}
In the opposite category the fusion rules are $N^t_{sr}$ in place of $N^t_{rs}$. When ${\cal C}$ is braided, as the standard DHR category of the sectors localized in balls is, the braiding provides an equivalence ${\cal C}\simeq{\cal C}^{\opp}$ (\cite{davidovich2013arithmeticmodularcategories}, section 2.6). A generalized DHR category need not be braided. In example (A), the generalized DHR category of the complement of the ball is generated by the automorphisms $\rho'_g$, with the fusion rules of $G$ up to the order of the products. For a non-abelian group it admits no braiding, since $\rho'_g\rho'_h$ and $\rho'_h\rho'_g$ are then different sectors. It is nevertheless equivalent to its opposite, through $g\mapsto g^{-1}$. For a braided category, Definition 4.16 of \cite{bischoff2015tensor} uses ${\cal C}^{\opp}$ for the same tensor category with the opposite braiding, and Remark 4.17 there shows that the two definitions are equivalent through the braiding. Other conventions are used in the literature, which is why we follow the notation of \cite{bischoff2015tensor}.
\end{aside}

The category $\gen{\rho'}$ can be computed in two ways. The direct one applies sections \ref{SecIIIlayers} and \ref{SecIIIF} to the Q-system of $R'$ (Proposition \ref{propdualQ}), with the disorder parameters in the place of the order parameters. The second one uses only the operators of $R$, namely $\gen\rho$ and the OPE of the order parameters, and it computes the category $\gen\gamma$ generated by the canonical endomorphism of $\hat{\cal A}$.

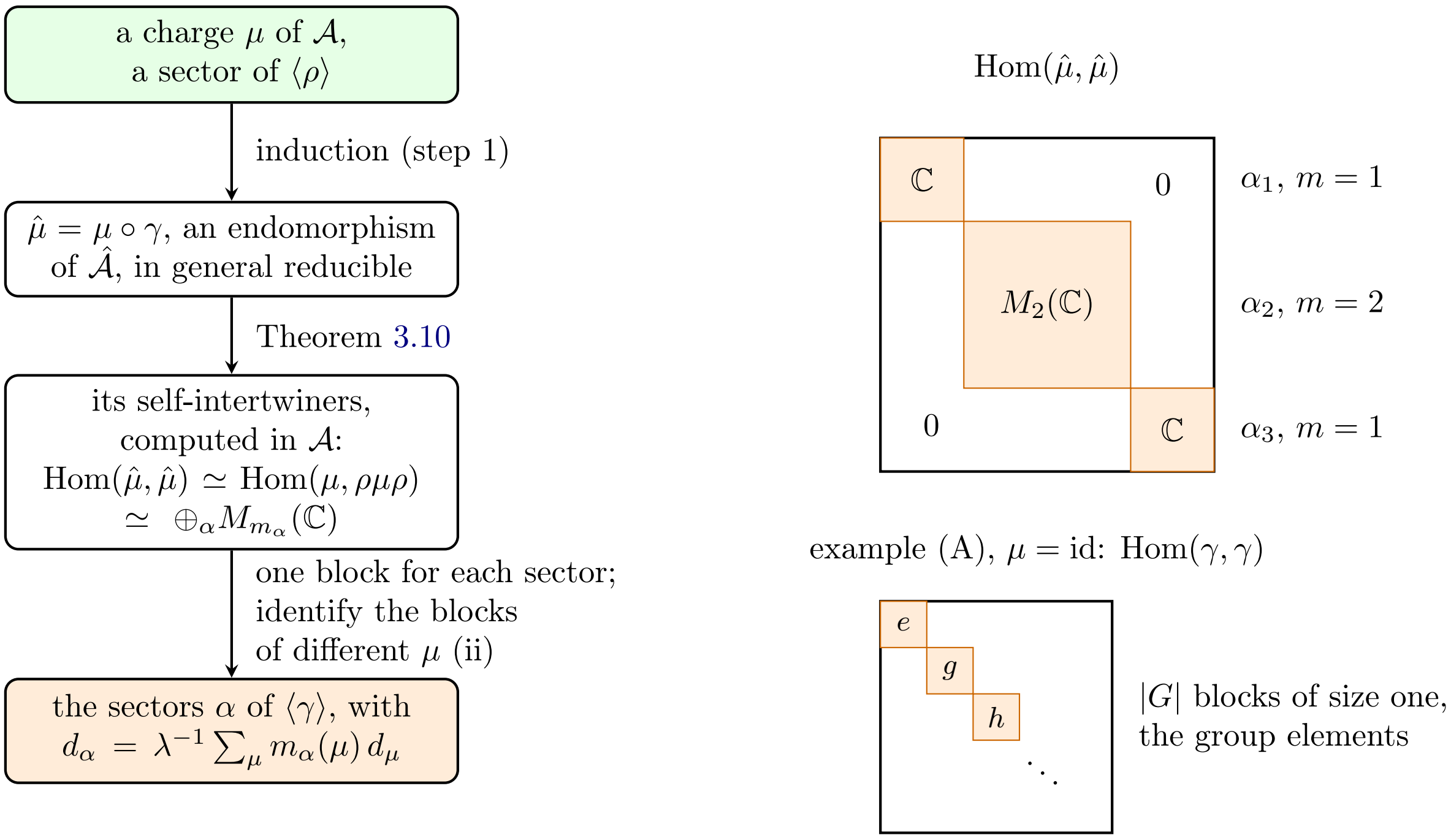
\begin{figure}[ht]
\centering
\begin{tikzpicture}[>=stealth,every node/.style={font=\small}]
\node[figface,fill=figbigfill,text width=4.6cm] (S1) at (0,0) {a charge $\mu$ of ${\cal A}$,\\ a sector of $\gen\rho$};
\node[figface,fill=white,text width=4.6cm] (S2) at (0,-2.1) {$\hat\mu=\mu\circ\gamma$, an endomorphism\\ of $\hat{\cal A}$, in general reducible};
\node[figface,fill=white,text width=4.6cm] (S3) at (0,-4.4) {its self-intertwiners, computed in ${\cal A}$:\\ $\Hom(\hat\mu,\hat\mu)\simeq\Hom(\mu,\rho\mu\rho)$\\ $\simeq\oplus_\alpha M_{m_\alpha}(\mathbb{C})$};
\node[figface,fill=figdisfill,text width=4.6cm] (S4) at (0,-7.3) {the sectors $\alpha$ of $\gen\gamma$, with\\ $d_\alpha=\lambda^{-1}\sum_\mu m_\alpha(\mu)\,d_\mu$};
\draw[->,thick] (S1) -- node[right,align=left] {\ induction (step 1)} (S2);
\draw[->,thick] (S2) -- node[right,align=left] {\ Theorem \ref{thmmorita}} (S3);
\draw[->,thick] (S3) -- node[right,align=left] {\ one block for each sector;\\ \ identify the blocks\\ \ of different $\mu$ (ii)} (S4);
\begin{scope}[xshift=7.0cm,yshift=-0.9cm]
\node at (1.8,0.75) {$\Hom(\hat\mu,\hat\mu)$};
\draw[thick] (0,0) rectangle (3.6,-3.6);
\filldraw[fill=figdisfill,draw=figdis] (0,0) rectangle (0.9,-0.9);
\filldraw[fill=figdisfill,draw=figdis] (0.9,-0.9) rectangle (2.7,-2.7);
\filldraw[fill=figdisfill,draw=figdis] (2.7,-2.7) rectangle (3.6,-3.6);
\node at (0.45,-0.45) {$\mathbb{C}$};
\node at (1.8,-1.8) {$M_2(\mathbb{C})$};
\node at (3.15,-3.15) {$\mathbb{C}$};
\node at (3.05,-0.5) {$0$};
\node at (0.55,-3.1) {$0$};
\node[anchor=west] at (3.75,-0.45) {$\alpha_1$, $m=1$};
\node[anchor=west] at (3.75,-1.8) {$\alpha_2$, $m=2$};
\node[anchor=west] at (3.75,-3.15) {$\alpha_3$, $m=1$};
\end{scope}
\begin{scope}[xshift=7.0cm,yshift=-5.9cm]
\node[anchor=west] at (-0.9,0.55) {example (A), $\mu=\id$: $\Hom(\gamma,\gamma)$};
\draw[thick] (0,0) rectangle (2.5,-2.5);
\foreach \i/\g in {0/e,1/g,2/h} {\filldraw[fill=figdisfill,draw=figdis] (0.5*\i,-0.5*\i) rectangle (0.5*\i+0.5,-0.5*\i-0.5); \node at (0.5*\i+0.25,-0.5*\i-0.25) {\footnotesize $\g$};}
\node at (1.75,-1.75) {$\ddots$};
\node[anchor=west,align=left] at (2.65,-1.25) {$|G|$ blocks of size one,\\ the group elements};
\end{scope}
\end{tikzpicture}
\caption{The computation of $\gen\gamma$ by induction (section \ref{SecIIIdual}). Left: the steps. Right: the block structure of the self-intertwiners of an induced endomorphism, and example (A).}
\label{fig:induction}
\end{figure}

The idea is simple. The symmetry side lives in the larger algebra: we want the sectors of $\hat{\cal A}$ generated by $\gamma$. But what we know are the charges of the smaller algebra, the sectors of $\gen\rho$, and the OPE of the order parameters. Induction is the way to carry a charge of ${\cal A}$ to an endomorphism of $\hat{\cal A}$. First apply $\gamma$, which pushes $\hat{\cal A}$ into ${\cal A}$, and then the charge $\mu$. The result $\hat\mu=\mu\circ\gamma$ is an endomorphism of $\hat{\cal A}$, in general reducible, and all the sectors of $\gen\gamma$ appear inside such induced endomorphisms. To find them we then only have to decompose the $\hat\mu$, and this can be done with operators of ${\cal A}$ alone. Example (A) shows how this works before we write the general formulas. There $\mu=\id$ gives $\hat\mu=\gamma\simeq\oplus_g\alpha_g$: the algebra of self-intertwiners of $\gamma$ is the commutative algebra of functions on $G$, and its minimal projections are the group elements, each appearing once. So decomposing $\gamma$ we find the group, the symmetry, starting from the charges. The computation goes in three steps, summarized in figure \ref{fig:induction}. The right part of the figure shows the block structure described in step (2), and the case $\mu=\id$ of example (A).

\noindent (1) \emph{Induction.} With $\iota:{\cal A}\to\hat{\cal A}$ the inclusion map, recall $\ib\equiv\iota^{-1}\circ\gamma:\hat{\cal A}\to{\cal A}$ (section \ref{SecIIQ}), so that $\gamma=\iota\ib$ and $\rho=\ib\iota$. An endomorphism $\mu$ of ${\cal A}$ in $\gen\rho$ gives the endomorphism $\hat\mu\equiv\iota\mu\ib$ of $\hat{\cal A}$, that is $\hat\mu(\hat a)=\mu(\gamma(\hat a))$. All powers of $\gamma$ are of this form, $\gamma^{k+1}=\widehat{\rho^k}$, and $\hat\mu\,\hat\nu=\widehat{\mu\rho\nu}$, so that every sector of $\gen\gamma$ is contained in some $\hat\mu$. Let us explain this last statement. The sectors of $\gen\gamma$ are, by definition, the irreducible subsectors of the powers of $\gamma$. Taking $\mu=\id$ gives $\hat\mu=\gamma$ itself, whose subsectors are the sectors contained in $\gamma$. The other sectors of $\gen\gamma$ appear first in the higher powers, $\gamma^{k+1}=\widehat{\rho^k}$. Decomposing $\rho^k$ into irreducible sectors $\mu$ of $\gen\rho$, visible or not, the induced endomorphism decomposes accordingly, $\widehat{\rho^k}\simeq\oplus_\mu m_\mu\,\hat\mu$, because induction respects direct sums. Hence every irreducible sector of $\gen\gamma$ is contained in $\hat\mu$ for some irreducible sector $\mu$ of $\gen\rho$, and it is enough to induce the irreducible sectors of $\gen\rho$. The formula $\hat\mu\,\hat\nu=\widehat{\mu\rho\nu}$ says, in addition, that the products of induced endomorphisms are again induced; it will be used in (iv) to compute the fusion rules.

\noindent (2) \emph{Which sectors are irreducible.} The self-intertwiners of $\hat\mu$ form a finite dimensional C$^*$-algebra $\Hom(\hat\mu,\hat\mu)$, because $\hat\mu=\iota\mu\ib$ has finite dimension $d_{\hat\mu}=\lambda\,d_\mu$, so that $\dim\Hom(\hat\mu,\hat\mu)\leq d_{\hat\mu}^{\,2}$ \cite{Longo:1989tt}. As every finite dimensional C$^*$-algebra, it is a direct sum of matrix algebras $M_m(\mathbb{C})$. Its blocks are the irreducible sectors of $\gen\gamma$ contained in $\hat\mu$, and the size $m$ of a block is the multiplicity of its sector in $\hat\mu$. This is Schur's lemma, as for the representations of a group. Decompose $\hat\mu\simeq\oplus_\alpha m_\alpha\,\gamma_\alpha$ into inequivalent irreducible sectors $\gamma_\alpha$, with $m_\alpha$ copies of each. An intertwiner between two irreducible sectors vanishes if they are inequivalent, and it is a number if they are the same. So a self-intertwiner of $\hat\mu$ can only mix the copies of the same sector among themselves, and it is a block diagonal matrix, with one block $M_{m_\alpha}(\mathbb{C})$ for each $\alpha$. Every irreducible sector contained in $\hat\mu$ appears in this way, whether or not it is contained in $\gamma$. The sectors of $\gen\gamma$ that are not contained in $\gamma$, which correspond to the invisible sectors of $R'$ (Proposition \ref{propcomm}), cannot appear for $\mu=\id$, since then $\hat\mu=\gamma$. They do appear for other charges $\mu$, and this is how they are found. This algebra can be computed inside ${\cal A}$, and so can all the intertwiners between induced endomorphisms. For maps $X,Y$ from ${\cal A}$ to ${\cal A}$ we write $\Hom(\iota X,\iota Y)$ for the space of $t\in\hat{\cal A}$ with $t\,X(a)=Y(a)\,t$ for $a\in{\cal A}$ and, for $\beta$ an endomorphism of $\hat{\cal A}$, $\Hom(\iota X,\beta\iota)$ for the space of $t\in\hat{\cal A}$ with $t\,X(a)=\beta(a)\,t$. The two isomorphisms of the following lemma are Frobenius reciprocities for the pair $\iota$, $\ib$ (\cite{bischoff2015tensor}, section 2.2), written with the isometries of the Q-system.

The precise formulas follow. They are needed to carry out the computation in a given model; for the logic, it is enough to retain that the intertwiners between induced endomorphisms are operators of ${\cal A}$, computed from the intertwiners of $\gen\rho$ and the Q-system.

\begin{lemma}\label{lemfrob2}
Let $\mu,X,Y$ be endomorphisms of ${\cal A}$ and $\beta$ an endomorphism of $\hat{\cal A}$. (a) The map $s\mapsto s\,\mu(w)$ is a linear isomorphism between $\Hom(\hat\mu,\beta)$ and $\Hom(\iota\mu,\beta\iota)$, with inverse $t\mapsto\sqrt\lambda\,\beta(v\dg)\,t$. (b) The map $t\mapsto\gamma(t)\,w$ is a linear isomorphism between $\Hom(\iota X,\iota Y)$ and $\Hom(X,\rho Y)$, with inverse $f\mapsto\sqrt\lambda\,v\dg f$.
\end{lemma}
\begin{proof}
(a) For $s\in\Hom(\hat\mu,\beta)$ and $a\in{\cal A}$, $s\,\mu(w)\,\mu(a)=s\,\mu(\rho(a))\,\mu(w)=s\,\hat\mu(a)\,\mu(w)=\beta(a)\,s\,\mu(w)$. For $t\in\Hom(\iota\mu,\beta\iota)$ and $\hat a\in\hat{\cal A}$, $\beta(v\dg)\,t\,\hat\mu(\hat a)=\beta(v\dg)\,\beta(\gamma(\hat a))\,t=\beta(\hat a)\,\beta(v\dg)\,t$. The maps are inverse to each other, because $\beta(v\dg)\,s=s\,\hat\mu(v\dg)=s\,\mu(x\dg)$ and $t\,\mu(w)=\beta(w)\,t$, while $x\dg w=v\dg w=\lambda^{-1/2}$. (b) For $t\in\Hom(\iota X,\iota Y)$, $\gamma(t)\,w\,X(a)=\gamma(t\,X(a))\,w=\rho(Y(a))\,\gamma(t)\,w$. For $f\in\Hom(X,\rho Y)$, $v\dg f\,X(a)=v\dg\rho(Y(a))\,f=Y(a)\,v\dg f$. The maps are inverse to each other because $\sqrt\lambda\,v\dg\gamma(t)\,w=\sqrt\lambda\,t\,v\dg w=t$ and $\sqrt\lambda\,\gamma(v\dg f)\,w=\sqrt\lambda\,\gamma(v\dg)\,w\,f=f$, where we used $\rho(f)\,w=w\,f$ and \req{Qsystem}.
\end{proof}

\begin{theorem}\label{thmmorita}
An intertwiner between induced endomorphisms of $\hat{\cal A}$ is the same thing as an intertwiner in ${\cal A}$ with two extra legs $\rho$, and intertwiners are composed with the Q-system. For $\mu,\nu,\vartheta$ in $\gen\rho$, the map $T\mapsto f_T\equiv\gamma(T)\,\rho(\mu(w))\,w$ is a linear isomorphism between $\Hom(\hat\mu,\hat\nu)\subset\hat{\cal A}$ and $\Hom(\mu,\rho\nu\rho)\subset{\cal A}$, with inverse $f\mapsto\lambda\,\nu(x\dg)\,v\dg f$. The composition of $T_1\in\Hom(\hat\mu,\hat\nu)$ and $T_2\in\Hom(\hat\nu,\hat\vartheta)$ becomes
\be\label{star}
f_{T_2T_1}=f_{T_2}\star f_{T_1}\equiv\lambda\;\rho(\vartheta(x\dg))\;x\dg\;\rho(f_{T_2})\;f_{T_1}\,,
\ee
and the identity of $\hat\mu$ corresponds to $\rho(\mu(w))\,w$.
\end{theorem}
\begin{proof}
The map is the composition of the two isomorphisms of Lemma \ref{lemfrob2}. First, $T\mapsto t=T\,\mu(w)$ is an isomorphism between $\Hom(\hat\mu,\hat\nu)$ and the space of the $t\in\hat{\cal A}$ with $t\,\mu(a)=\nu(\rho(a))\,t$ for $a\in{\cal A}$, with inverse $t\mapsto\sqrt\lambda\,\hat\nu(v\dg)\,t$. In fact $w\,a=\rho(a)\,w$ and $\hat\mu(a)=\mu(\rho(a))$ give $T\,\mu(w)\,\mu(a)=T\,\hat\mu(a)\,\mu(w)=\hat\nu(a)\,T\,\mu(w)$. Second, $t\mapsto f=\gamma(t)\,w$ is an isomorphism between this space and $\Hom(\mu,\rho\nu\rho)\subset{\cal A}$, with inverse $f\mapsto\sqrt\lambda\,v\dg f$: the endomorphism $\gamma$ brings $t$ into ${\cal A}$, and $\gamma(t)\,w\,\mu(a)=\gamma\big(t\,\mu(a)\big)\,w=\rho\nu\rho(a)\,\gamma(t)\,w$. Composing the two maps and their inverses,
\be
f_T=\gamma\big(T\,\mu(w)\big)\,w=\gamma(T)\;\rho(\mu(w))\;w\,,\qquad\qquad T=\lambda\;\hat\nu(v\dg)\;v\dg f_T=\lambda\;\nu(x\dg)\;v\dg f_T\,,
\ee
where we used $\hat\nu(v\dg)=\nu(\gamma(v\dg))=\nu(x\dg)$. For the composition law, since $\gamma$ is an endomorphism,
\be
f_{T_2T_1}=\gamma(T_2)\,\gamma(T_1)\;\rho(\mu(w))\;w=\gamma(T_2)\,f_{T_1}\,.
\ee
Now we write $T_2$ in terms of $f_{T_2}$ with the inverse map, $T_2=\lambda\,\vartheta(x\dg)\,v\dg f_{T_2}$, and apply $\gamma$. Since $\gamma(v\dg)=x\dg$, and $\gamma$ coincides with $\rho$ on ${\cal A}$, which contains $\vartheta(x\dg)$ and $f_{T_2}$,
\be
\gamma(T_2)=\lambda\;\rho\big(\vartheta(x\dg)\big)\;x\dg\;\rho(f_{T_2})\,,
\ee
and this gives \req{star}. For $T=\one$ we get $f_\one=\rho(\mu(w))\,w$.
\end{proof}

For $\mu=\nu=\vartheta$ the theorem says that $A_\mu\equiv\Hom(\mu,\rho\mu\rho)$, with the product \req{star}, is an algebra isomorphic to $\Hom(\hat\mu,\hat\mu)\subset\hat{\cal A}$, the self-intertwiners of the induced endomorphism; the adjoint is transported as well, see below. A particular case that will be central in the next section is $\mu=\id$: the algebra $\Hom(\gamma,\gamma)$ of self-intertwiners of the canonical endomorphism is isomorphic to $\Hom(\id,\rho^2)$ with the product \req{star}; compare with the convolution product that the Fourier transform induces on the self-intertwiners of the dual canonical endomorphism in \cite{Bischoff:2020iac} (Definition 4.1 and eq.~(4.6)).

\noindent (3) \emph{The rest of the data.} The adjoint and the product of intertwiners are written in the same way as the composition \req{star}. If $f=f_T\in\Hom(\mu,\rho\nu\rho)$ then $f_{T\dg}=\lambda\,\rho(f\dg)\,x\,\rho(\nu(x))\,\rho(\nu(w))\,w$. The reason is that $f\dg$ is not itself an element of the right space, since it intertwines $\rho\nu\rho$ with $\mu$; the Q-system turns it back into one. Explicitly, the inverse map of Theorem \ref{thmmorita} gives $T=\lambda\,\nu(x\dg)\,v\dg f$, hence $T\dg=\lambda\,f\dg v\,\nu(x)$. Applying $\gamma$, and using $\gamma(v)=x$ and that $\gamma$ coincides with $\rho$ on ${\cal A}$, we get $\gamma(T\dg)=\lambda\,\rho(f\dg)\,x\,\rho(\nu(x))$, and $f_{T\dg}=\gamma(T\dg)\,\rho(\nu(w))\,w$ is the formula above. For $T_i\in\Hom(\hat\mu_i,\hat\nu_i)$ the product $T_1\times T_2\in\Hom(\widehat{\mu_1\rho\mu_2},\widehat{\nu_1\rho\nu_2})$ corresponds to 
\be\label{prodf}
f_{T_1\times T_2}=G(f_{T_1})\;\rho\mu_1\big(G(f_{T_2})\big)\;\rho\mu_1\rho\mu_2(w)\;w\,,\qquad G(f_T)\equiv\gamma(T)=\lambda\,\rho(\nu(x\dg))\,x\dg\,\rho(f_T)\,.
\ee
To derive it, recall that $T_1\times T_2=T_1\,\hat\mu_1(T_2)$, with $\hat\mu_1(T_2)=\mu_1(\gamma(T_2))$, and that the map $T\mapsto f_T$ for $\mu=\mu_1\rho\mu_2$ is $f_T=\gamma(T)\,\rho(\mu_1\rho\mu_2(w))\,w$. Since $\mu_1(\gamma(T_2))\in{\cal A}$, $\gamma(T_1\times T_2)=\gamma(T_1)\,\rho\big(\mu_1(\gamma(T_2))\big)$, and each $\gamma(T_i)$ is written in terms of $f_{T_i}$ as in the proof of Theorem \ref{thmmorita}, $\gamma(T_i)=G(f_{T_i})$.
Therefore all the operations of the category $\gen\gamma$ are expressed by operators in ${\cal A}$, built from intertwiners of $\gen\rho$ and the Q-system. This leads to the following procedure to compute $\gen\gamma$, and then $\gen{\rho'}\simeq\gen\gamma^{\,\opp}$ by the commutant correspondence (Proposition \ref{propcomm}), from the category $\gen\rho$, given for example by its fusion rules and $F$ matrices, and the OPE coefficients of the order parameters, which give $x$ by \req{xfromT}.

\noindent (i) \emph{Sectors.} For each irreducible sector $\mu$ of $\gen\rho$ form the finite dimensional algebra $A_\mu=\Hom(\mu,\rho\mu\rho)$ with the product \req{star}, the above adjoint, and unit $\rho(\mu(w))\,w$. As explained in step (2), it is a sum of matrix algebras $M_m(\mathbb{C})$, one block for each irreducible sector $\alpha$ of $\gen\gamma$ contained in $\hat\mu$, of size the multiplicity $m=m_\alpha(\mu)$ of $\alpha$ in $\hat\mu$. The sizes of the spaces follow from the fusion rules: $\dim\Hom(\hat\mu,\hat\nu)=\sum_{r,s}N_rN_s\dim\Hom(\mu,\rho_r\nu\rho_s)$. This follows from Theorem \ref{thmmorita} and the decomposition $\rho\simeq\oplus_rN_r\rho_r$. For $\mu=\nu=\id$ it gives
\be
\dim\Hom(\gamma,\gamma)=\sum_{r,s}N_rN_s\,\dim\Hom(\id,\rho_r\rho_s)=\sum_rN_rN_{\bar r}=\sum_rN_r^2\,,
\ee
since $\rho_r\rho_s$ contains the identity only for $s=\bar r$, and then once, and $\rho$, which is self-conjugate, contains $\rho_{\bar r}$ as many times as $\rho_r$. Hence $\sum_\alpha n_\alpha^2=\sum_rN_r^2$. In example (A) both sides are $|G|$: the left one counts the group elements, each with multiplicity one, and the right one is $\sum_rd_r^2$. In example (B) both $\rho$ and $\gamma$ are multiplicity free, the sectors of $\gamma$ are labelled by the conjugacy classes, and the equality says that $G$ has as many conjugacy classes as irreducible representations. The sectors contained in $\gamma=\hat{\id}$ are obtained from $A_{\id}=\Hom(\id,\rho^2)$.

\noindent (ii) \emph{Identifications.} Two blocks, with central projections $z\in A_\mu$ and $z'\in A_\nu$, correspond to the same sector of $\gen\gamma$ if and only if $z'\star\Hom(\mu,\rho\nu\rho)\star z\neq 0$. The reason is again Schur's lemma. The space $\Hom(\hat\mu,\hat\nu)$ contains the intertwiners between all the parts of $\hat\mu$ and all the parts of $\hat\nu$. Multiplying it by $z$ on the right and by $z'$ on the left keeps only the intertwiners from the block $z$ of $\hat\mu$ to the block $z'$ of $\hat\nu$, and these are non-zero exactly when the two blocks carry the same irreducible sector. The criterion is the transcription of this in ${\cal A}$, through Theorem \ref{thmmorita}. Example (A) illustrates it. For a representation $r$, the $d_r$ charged fields $\psi_r^i$ of the multiplet are isometries in $\hat{\cal A}$ with $\psi_r^{i\dagger}\psi_r^j=\delta_{ij}$, and they form a complete set, $\sum_i\psi_r^i\psi_r^{i\dagger}=\one$ (\cite{Casini:2025lfn}, eq.~(3.43)). They therefore implement the sector $\rho_r$ inside the larger algebra:
\be
\rho_r(a)=\sum_{i=1}^{d_r}\psi_r^i\,a\,\psi_r^{i\dagger}\,,\qquad a\in{\cal A}\,,
\ee
which follows from $\psi_r^i\,a=\rho_r(a)\,\psi_r^i$ and the completeness relation. In the language of section \ref{SecIIQ}, this says that $\iota\rho_r$, the sector $\rho_r$ seen as a map from ${\cal A}$ to $\hat{\cal A}$, is the direct sum of $d_r$ copies of the inclusion map $\iota$, with the $\psi_r^i$ as the isometries of the direct sum (for maps from ${\cal A}$ to $\hat{\cal A}$ the direct sum is defined as in section \ref{SecIIQ}, with isometries in $\hat{\cal A}$): $\iota\rho_r\simeq d_r\,\iota$. Physically, in the broken phase the charge $\rho_r$ of the neutral algebra is implemented by the charged fields themselves, so that, seen from the larger algebra, it is just $d_r$ copies of the identity. Composing with $\gamma$, the same isometries give
\be
\hat\rho_r(\hat a)=\rho_r(\gamma(\hat a))=\sum_{i=1}^{d_r}\psi_r^i\,\gamma(\hat a)\,\psi_r^{i\dagger}\,,\qquad \hat a\in\hat{\cal A}\,,
\ee
since $\gamma(\hat a)\in{\cal A}$, that is, $\hat\rho_r\simeq d_r\,\gamma$, with $\psi_r^i\in\Hom(\gamma,\hat\rho_r)$. The algebra $A_{\rho_r}$ then has $|G|$ blocks $M_{d_r}(\mathbb{C})$, and each of them is identified with the block of the same group element in $A_{\id}$. In example (A) no sector appears beyond those contained in $\gamma$.

\noindent (iii) \emph{Dimensions.} By Lemma \ref{lemfrob2}(a) the restriction of $\alpha$ to ${\cal A}$ is $\ib\,\alpha\,\iota\simeq\oplus_\mu m_\alpha(\mu)\,\mu$, hence $d_\alpha=\lambda^{-1}\sum_\mu m_\alpha(\mu)\,d_\mu$. A consistency check is $\lambda\,d_\mu=\sum_\alpha m_\alpha(\mu)\,d_\alpha$. The formula is Frobenius reciprocity read in the two directions: a sector $\alpha$ appears in $\hat\mu$ as many times as $\mu$ appears in the restriction $\ib\,\alpha\,\iota$ of $\alpha$ to ${\cal A}$, and the two formulas count the same multiplicities from the two sides, with $d_\iota=d_{\ib}=\lambda^{1/2}$, as for induced and restricted representations of a group. In example (A), $m_{\alpha_g}(\rho_r)=d_r$ by (ii), so $d_{\alpha_g}=|G|^{-1}\sum_rd_r^2=1$, as it should for an automorphism, and $\lambda\,d_{\rho_r}=|G|\,d_r=\sum_gd_r$.

\noindent (iv) \emph{Fusion rules and $F$ matrices.} If $e_\alpha\in A_\mu$, $e_\beta\in A_\nu$ and $e_\delta\in A_\vartheta$ are minimal projections for the sectors $\alpha$, $\beta$, $\delta$, the projection $p_{\alpha\beta}=f_{e_\alpha\times e_\beta}\in A_{\mu\rho\nu}$ corresponds to the product $\alpha\beta$, contained in $\hat\mu\,\hat\nu=\widehat{\mu\rho\nu}$, and 
\be
N_{\alpha\beta}^\delta=\dim\big(e_\delta\star\Hom(\mu\rho\nu,\rho\vartheta\rho)\star p_{\alpha\beta}\big)\,.
\ee
Bases of these spaces are bases of the spaces of intertwiners between $\alpha\beta$ and $\delta$, and the $F$ matrices of $\gen\gamma$ follow by comparing the two bases of the triple products as in \req{Fdef}, with all products computed with \req{star}.

In words: to fuse two sectors $\alpha$ and $\beta$ of $\gen\gamma$ we choose charges $\mu$ and $\nu$ such that $\alpha$ appears in $\hat\mu$ and $\beta$ in $\hat\nu$, selected by the minimal projections $e_\alpha$ and $e_\beta$. Since $\hat\mu\,\hat\nu=\widehat{\mu\rho\nu}$, the product $\alpha\beta$ appears in $\widehat{\mu\rho\nu}$, selected by the projection $e_\alpha\times e_\beta$, whose image in $A_{\mu\rho\nu}$ is $p_{\alpha\beta}$; it is computed with \req{star} and \req{prodf}. The multiplicity of $\delta$ in $\alpha\beta$ is then the dimension of the space of intertwiners from this part of $\widehat{\mu\rho\nu}$ to the part $e_\delta$ of $\hat\vartheta$, which is the formula above. Bases of these spaces are the fusion vertices of $\gen\gamma$, and comparing the two ways of fusing three sectors gives the $F$ matrices, exactly as in \req{Fdef}. In example (A) everything is immediate: all the sectors are in $\gamma$, $e_g\times e_h$ selects $\alpha_g\alpha_h=\alpha_{gh}$, the fusion rules are those of the group, and the $F$ matrices are trivial.

\noindent In this way the sectors of $\gen\gamma$, including those that are not contained in $\gamma$, their dimensions, fusion rules and $F$ matrices follow by finite linear algebra from the category $\gen\rho$ and the OPE coefficients of the order parameters of $R$. In example (B) the procedure gives, for a group without center, the twists labelled by conjugacy classes and the twists carrying charge (the Drinfeld center of the group, see the aside below).

Mathematicians call this construction the Morita dual; we use the name only as a label. In mathematical terms $\gen\gamma$ is the category of bimodules of the Q-system in $\gen\rho$ \cite{bischoff2015tensor,Muger:2003}.

\begin{aside}
Under this identification $\hat\mu$ is the free bimodule $\rho\mu\rho$. The dual is taken with respect to the Q-system: a category has in general several Morita duals, one for each Morita class of its Q-systems. The two categories have in general different sectors and fusion rules. For two balls and a group $G$ without center, $\gen\rho={\rm Rep}(G\times G)$ while $\gen\gamma$ is the Drinfeld center $Z({\rm Vec}_G)$, whose sectors are the twists and the twists carrying charge; for the two-interval inclusion of a modular category ${\cal C}$ both are subcategories of ${\cal C}\boxtimes\bar{\cal C}$, equal to it when ${\cal C}$ has no non-trivial grading; this will be worked out elsewhere. When the categories have finitely many sectors they share the same global dimension, $\sum_\alpha d_\alpha^2=\sum_r d_r^2$, where the sums run over all irreducible sectors of $\gen\gamma$ and $\gen\rho$ respectively \cite{Bischoff:2016jmy,Muger:2003}.
\end{aside}

Summarizing, starting from the order parameters of $R$ and their OPE we have obtained the disorder parameters of $R'$ and their OPE, the generalized DHR category of $R$ with its fusion rules and $F$ matrices, and the generalized DHR category of $R'$.

\section{Generalized symmetry categories from Haag duality violations}\label{SecIV}

In the previous sections the non-local operators of a region appeared as charged operators, which create the sectors of that region. The question that is left is under which symmetry they are charged. We now turn to the remaining face, the symmetry category. In the symmetry category approach a symmetry is a topological operator, namely an operator that can be freely deformed unless it crosses a charged operator. We want an intrinsic version of this idea in the net of algebras. In a region $R$ with a HDV the charged operators are the order parameters $\psi_r^i$, and the operators that are ``not charged'' are the additive ones. A generalized symmetry of $R$ should then be an operation on $\hat{\cal A}(R)$ that leaves ${\cal A}(R)$ untouched. If we insist that the operation is an automorphism we only get groups. The natural generalization, which allows for non-invertible symmetries, is to consider quantum channels, as in \cite{Bischoff:2020iac,Bischoff:2022fxf} and, on the lattice, in \cite{seifnashri2026noninvertiblequantumcellularautomata}. In this section we determine all such maps for a HDV inclusion, we show that each of them is implemented by a non-local operator of the complementary region $R'$, we find the canonical category associated with them, and we explain the difference between this category, the OPE of the maps, and the OPE of the operators that generate the maps. The proofs are short, and they rest on two ideas. The first is that a topological map leaves the additive operators of $R$ untouched, and this property is inherited by the larger representation in which the map is written as a compression: there, too, the additive operators of $R$ pass through unchanged (step 2 of the proof of Theorem \ref{thmtwo}). The second is that the two regions are tied by taking commutants: an object attached to the maximal algebra of $R$ is at the same time an object attached to the additive algebra of $R'$, and each statement can be read on either side. The whole section is symmetric under the exchange of $R$ and $R'$. We write the statements for the maps of $R$, which are generated by the disorder parameters and under which the order parameters are charged; with the roles exchanged they hold for the maps of $R'$, which are generated by the order parameters. That these maps deserve the name ``topological'' is shown in section \ref{SecV}.

\subsection{Topological maps}\label{SecIVmaps}

\begin{defi}\label{deftop}
A \emph{topological map} of the region $R$ is a normal, unital and completely positive (ucp) map $\Phi:\hat{\cal A}(R)\to\hat{\cal A}(R)$ which is a bimodule map for the additive algebra,
\be\label{bimod}
\Phi(a_1\,\hat a\,a_2)=a_1\,\Phi(\hat a)\,a_2\,,\qquad a_1,a_2\in{\cal A}(R)\,,\quad \hat a\in\hat{\cal A}(R)\,.
\ee
\end{defi}

For the physicist, a normal ucp map is a quantum channel in the Heisenberg picture: unital means that it maps the identity to itself, completely positive that it remains positive when the system is coupled to an arbitrary ancilla, and normal is a continuity condition: the map is continuous for the limits of bounded increasing families of operators. It is the continuity that is natural for von Neumann algebras, and all the maps and representations that we use have it. The bimodule property says that the channel does not touch the additive operators of $R$, not even when they multiply other operators.

The bimodule property, in particular, implies $\Phi(a)=a$: the map is invisible for the additive operators of $R$, and it is determined by its action on the order parameters. With this definition, topological maps form a convex set, closed under composition. The identity and the conditional expectation $\varepsilon$ are topological maps, and so are the automorphisms of $\hat{\cal A}(R)$ that fix ${\cal A}(R)$, when they exist. Bimodule ucp maps of a subfactor are the objects studied in \cite{Bischoff:2016jmy} (section 3.1, Proposition 3.4 and Proposition 4.10, for finite index and $\gamma$ without multiplicities) and in \cite{Bischoff:2020iac} (Definitions 2.28 and 4.21, for discrete local subfactors), where they are in addition required to preserve a state that is invariant under the conditional expectation. Here this is automatic, by the following simple property, which is the analogue of the invariance of the vacuum under a symmetry. For the extremal maps of an inclusion without multiplicities it is Lemma 4.7 of \cite{Bischoff:2016jmy}, and for discrete inclusions it is part of Lemma 4.23 of \cite{Bischoff:2020iac}.

\begin{lemma}\label{lempres}
Every topological map satisfies $\varepsilon\circ\Phi=\varepsilon$. Hence it preserves every $\varepsilon$-invariant state, $\varphi\circ\Phi=\varphi$.
\end{lemma}
\begin{proof}
The map $\varepsilon\circ\Phi$ is a bimodule map from $\hat{\cal A}$ to ${\cal A}$. Then $\varepsilon(\Phi(\psi_r^i))\in{\cal A}$ intertwines the identity with $\rho_r$, and it vanishes for $r\neq 0$, since $\rho_r$ is irreducible and inequivalent to the identity. Writing $\hat a$ as in \req{expa} we get $\varepsilon(\Phi(\hat a))=a_0=\varepsilon(\hat a)$, where $a_0$ is the coefficient of $\psi_0=\one$.
\end{proof}
As explained in section \ref{SecIIQ}, for a HDV inclusion the $\varepsilon$-invariant states do not include the vacuum. Therefore topological maps need not preserve the vacuum: the identity does, but $\varepsilon$ never does for a genuine HDV. This is physically sensible: non-local operators of $R$ may have non-zero vacuum expectation values, while the conditional expectation, which is the ``average over the symmetry'', kills all the order parameters. In example (A) this is familiar: the conditional expectation is the average over the group, and in a phase with spontaneous symmetry breaking the vacuum is not invariant under it.

\subsection{Two equivalent forms: topological maps are generated by HDV}\label{SecIVtwo}

Our first main result gives the general form of a topological map.

\begin{theorem}[Intrinsic and spatial forms]\label{thmtwo}
Every topological map of $R$ is a compression by a charged isometry, in two equivalent ways: inside $\hat{\cal A}(R)$, and by an operator of the complementary region. Precisely, if $\Phi$ is a topological map of $R$:

\noindent (i) There are an endomorphism $\beta$ of $\hat{\cal A}(R)$ and an isometry $T\in\hat{\cal A}(R)$, with $T\,a=\beta(a)\,T$ for $a\in{\cal A}(R)$, such that $\Phi(\hat a)=T\dg\,\beta(\hat a)\,T$.

\noindent (ii) There are an isometry $\tau\in\hat{\cal A}(R')$ and an endomorphism $\sigma$ of ${\cal A}(R')$, with $\tau\,a'=\sigma(a')\,\tau$ for $a'\in{\cal A}(R')$, such that
\be\label{spatial}
\Phi(\hat a)=\tau\dg\,\hat a\,\tau\,.
\ee
(iii) The two forms can be chosen related by the commutant correspondence \req{sigmabeta}: $\tau=U_\beta\dg\,T$ and $\sigma=\sigma_\beta$.
\end{theorem}

We call a pair $(\beta,T)$ as in (i) a \emph{dilation} of $\Phi$, and $\tau$ a \emph{Kraus operator}. In the intrinsic form (i) the map is written inside $\hat{\cal A}(R)$, with an endomorphism and an isometry charged under it. In the spatial form (ii) it is implemented by an operator of the complementary region. This is the result that ties the symmetries of a region to the non-local operators of the other one. The intrinsic form is the Connes-Stinespring representation of a ucp map of a type III factor, in which the dilation is an endomorphism and the isometry belongs to the algebra (\cite{Bischoff:2016jmy}, appendix A.2 and Lemma 4.5); that the isometry of a bimodule map is a charged intertwiner, $T\in\Hom(\iota,\beta\iota)$, is Lemma 9.9 of \cite{Bischoff:2020iac}.

The idea of the proof is the following. Every quantum channel can be written as the compression of a representation of the algebra in a larger Hilbert space. This is Stinespring's theorem, and the larger representation is called a dilation of the map. A topological map is a channel with one more property, the bimodule property, which says that the additive operators of $R$ pass through the map untouched. We show that this property survives in the dilation, and that the operators of $R'$, which commute with all the operators of $\hat{\cal A}(R)$, can be carried to the larger space as well. The larger space then contains a copy of $\hat{\cal A}(R)$ and a copy of its commutant ${\cal A}(R')$, as the original Hilbert space does, and since the algebras are of type III each of the two copies can be identified with the original. Identifying the copy of $\hat{\cal A}(R)$, the map becomes the compression by an operator of $R'$. Identifying the copy of ${\cal A}(R')$, it becomes the compression of an endomorphism of $\hat{\cal A}(R)$. The seven steps below make this precise; they can be skipped on a first reading.

\begin{proof}
We start with the converse statements, which are simple. If $\tau\in\hat{\cal A}(R')$ and $\sigma$ are as in (ii), then $\tau\dg\hat a\,\tau$ commutes with ${\cal A}(R')$, so it belongs to $\hat{\cal A}(R)$, and $\tau\dg(\cdot)\,\tau$ is a bimodule map since $\tau$ commutes with ${\cal A}(R)$: it is a topological map. If $(\beta,T)$ is as in (i), then $T\dg\beta(\cdot)\,T$ is normal, completely positive and unital, and $T\dg\beta(a_1\hat a\, a_2)\,T=a_1\,T\dg\beta(\hat a)\,T\,a_2$ because $\beta(a)\,T=T\,a$. Moreover $\tau\equiv U_\beta\dg T$ satisfies (ii) with $\sigma=\sigma_\beta$: it commutes with ${\cal A}$ since $\tau\,a=U_\beta\dg\beta(a)\,T=a\,\tau$, so $\tau\in\hat{\cal A}(R')$; for $a'\in{\cal A}(R')$ we have $\tau\,a'=U_\beta\dg a'\,T=\sigma_\beta(a')\,\tau$, since $T\in\hat{\cal A}$ commutes with $a'$; and $\tau\dg\hat a\,\tau=T\dg\beta(\hat a)\,T$. In words, the unitary that implements $\beta$ translates the intrinsic form into the spatial one.

Let now $\Phi$ be a topological map of $R$. We construct the two forms in seven steps.

\noindent\emph{Step 1: the map is the compression of a dilation.} By Stinespring's theorem \cite{Stinespring:1955} there is a Hilbert space ${\cal K}$, a normal representation $\pi$ of $\hat{\cal A}$ in ${\cal K}$ and an isometry $V:{\cal H}\to{\cal K}$ such that $\Phi(\hat a)=V\dg\pi(\hat a)\,V$, and $\pi(\hat{\cal A})V{\cal H}$ is dense in ${\cal K}$. The density says that the dilation is minimal: the larger space contains nothing more than what is needed to write the map. The space ${\cal K}$ is separable, and $\pi$ is faithful, that is, only the zero operator is represented by zero, because $\hat{\cal A}$ is a factor.

\noindent\emph{Step 2: the bimodule property lifts to the dilation.} The additive operators of $R$ pass through the isometry $V$ as they pass through the map: for $a\in{\cal A}$ we have $\pi(a)\,V=V\,a$. In fact, for vectors $|\xi\ra,|\eta\ra\in{\cal H}$ and $\hat a\in\hat{\cal A}$,
\be
\la\pi(\hat a)V\eta|\pi(a)V\xi\ra=\la\eta|\Phi(\hat a\dg a)\xi\ra=\la\eta|\Phi(\hat a\dg)\,a\,\xi\ra=\la\pi(\hat a)V\eta|V a\,\xi\ra\,,
\ee
and the vectors $\pi(\hat a)V|\eta\ra$ are a total set, that is, their linear combinations are dense.

\noindent\emph{Step 3: the operators of $R'$ can be lifted as well.} For $a'\in{\cal A}(R')=\hat{\cal A}'$ define, on the dense set of vectors of the form $\sum_i\pi(\hat a_i)V|\xi_i\ra$,
\be
\pi'(a')\sum_i\pi(\hat a_i)V|\xi_i\ra\equiv\sum_i\pi(\hat a_i)\,V\,a'|\xi_i\ra\,.
\ee
This is the only possible definition if the lifted operators are to commute with $\pi(\hat{\cal A})$ and to pass through $V$. It is well defined and bounded by $\Vert a'\Vert$, because $\Vert\sum_i\pi(\hat a_i)Va'\xi_i\Vert^2=\sum_{ij}\la\xi_i|\Phi(\hat a_i\dg\hat a_j)\,a'^{\dagger}a'\,\xi_j\ra$, and the positive matrix with entries $\Phi(\hat a_i\dg\hat a_j)\in\hat{\cal A}$ commutes with $a'^\dagger a'$. One checks directly that $\pi'$ is a normal representation of ${\cal A}(R')$ in ${\cal K}$ that commutes with $\pi(\hat{\cal A})$, and $\pi'(a')\,V=V\,a'$. This is the commutant lifting of \cite{Arveson:1969}.

\noindent\emph{Step 4: two identifications.} In ${\cal K}$ we now have the same structure as in ${\cal H}$, two commuting faithful representations, $\pi$ of $\hat{\cal A}$ and $\pi'$ of its commutant. The commutant of each of them contains the other, which is of type III. By the result on unitary equivalence quoted in section \ref{SecIIcomp}, there are unitaries $Y,Z:{\cal K}\to{\cal H}$ such that
\be
Y\,\pi(\hat a)\,Y\dg=\hat a\,,\quad \hat a\in\hat{\cal A}\,,\qquad\qquad Z\,\pi'(a')\,Z\dg=a'\,,\quad a'\in{\cal A}(R')\,.
\ee
The first unitary identifies the copy of $\hat{\cal A}(R)$ with the original, and the second one does the same for the copy of ${\cal A}(R')$. In general the two unitaries are different, and their mismatch is the unitary $U_\beta$ of step 7.

\noindent\emph{Step 5: the spatial form.} We use $Y$ to bring everything back to ${\cal H}$. Put $\tau\equiv Y\,V$ and $\sigma(a')\equiv Y\pi'(a')Y\dg$. Since $\sigma(a')$ commutes with $Y\pi(\hat{\cal A})Y\dg=\hat{\cal A}$, $\sigma$ is an endomorphism of ${\cal A}(R')$. By step 2, $\tau\, a=Y\pi(a)V=a\,\tau$, so that $\tau\in{\cal A}'=\hat{\cal A}(R')$; by step 3, $\tau\, a'=\sigma(a')\,\tau$; and $\tau\dg\hat a\,\tau=V\dg\pi(\hat a)V=\Phi(\hat a)$. So the map is the compression by an operator of the maximal algebra of $R'$, which carries the charge $\sigma$ of the additive algebra of $R'$.

\noindent\emph{Step 6: the intrinsic form.} We now use $Z$ instead. Put $T\equiv Z\,V$ and $\beta(\hat a)\equiv Z\pi(\hat a)Z\dg$. Now $\beta(\hat a)$ commutes with $Z\pi'({\cal A}(R'))Z\dg={\cal A}(R')$, so $\beta$ is an endomorphism of $\hat{\cal A}$. By step 3, $T\,a'=Z\pi'(a')V=a'\,T$, and then $T\in\hat{\cal A}$; by step 2, $T\,a=\beta(a)\,T$; and $T\dg\beta(\hat a)\,T=\Phi(\hat a)$. This time the map is written inside $\hat{\cal A}(R)$, with no reference to the complementary region: $\beta$ is a sector of the maximal algebra, and $T$ is an operator charged under it.

\noindent\emph{Step 7: relation between the two.} The unitary $U_\beta\equiv Z\,Y\dg$ in ${\cal H}$ implements $\beta$, since $U_\beta\,\hat a\,U_\beta\dg=Z\pi(\hat a)Z\dg$. Then $U_\beta\dg T=Y\,V=\tau$ and $U_\beta\dg a'\,U_\beta=Y\pi'(a')Y\dg=\sigma(a')$. This is (iii): the two forms are related by the commutant correspondence.
\end{proof}

The dilation obtained in this way is minimal, that is, $\beta(\hat{\cal A})\,T\,{\cal H}$ is dense in ${\cal H}$, and the Kraus operator is minimal in the same sense: $\hat{\cal A}(R)\,\tau\,{\cal H}$ is dense in ${\cal H}$. Both statements follow from the minimality of the Stinespring dilation in step 1, $\pi(\hat{\cal A})V{\cal H}$ dense in ${\cal K}$, because the unitaries $Z$ and $Y$ map ${\cal K}$ onto ${\cal H}$: $\beta(\hat{\cal A})\,T\,{\cal H}=Z\,\pi(\hat{\cal A})\,V{\cal H}$ and $\hat{\cal A}\,\tau\,{\cal H}=Y\,\pi(\hat{\cal A})\,V{\cal H}$. The proof does not use that $\Phi$ is unital, except for $V$ being an isometry: every normal completely positive bimodule map has the forms (i) and (ii) with $T\dg T=\tau\dg\tau=\Phi(\one)$, which is a number.

The physical reading of (ii) is the central statement of this paper. The isometry $\tau$ belongs to the maximal algebra of $R'$ and it creates the charge $\sigma$ of ${\cal A}(R')$; by \req{expa} applied to $R'$ it is a combination of the disorder parameters with additive coefficients. Thus \emph{every topological map of $R$ is the compression by a non-local operator of $R'$}. The theorem applies in the same way to $R'$, whose complement is $R$: every topological map of $R'$ is the compression by a non-local operator of $R$. So a non-local operator of a region, which creates a generalized DHR sector of that region, generates a topological map of the complementary one. This is the precise form of the observation of \cite{Casini:2020rgj,Casini:2021zgr} that generalized symmetries arise from the action of the HDV operators of one region on the HDV operators of the complementary region. Notice that the formula $\tau\,\hat a\,\tau\dg$, familiar for invertible symmetries, is not available in general: for an isometry it does not even define an element of $\hat{\cal A}(R)$. When $\tau$ is unitary, $\Phi$ is an automorphism and the two expressions coincide up to $\tau\leftrightarrow\tau\dg$.

\subsection{Frobenius reciprocity and the Fourier parametrization}\label{SecIVfourier}

The intrinsic form allows a complete description of the convex set of topological maps in terms of the Q-system. It writes a map with a pair $(\beta,T)$, and there are many such pairs. The point of this subsection is that all of them can be referred to a single one, the pair $(\gamma,w)$ of the conditional expectation, and that what is left to choose is a positive element $h$ of the algebra $\Hom(\gamma,\gamma)=\gamma(\hat{\cal A})'\cap\hat{\cal A}$. This is a finite dimensional algebra, isomorphic to $\oplus_\alpha M_{n_\alpha}(\mathbb{C})$ according to the decomposition \req{decomp} of $\gamma$. For $h\in\Hom(\gamma,\gamma)$ we write $\Phi_h(\hat a)\equiv w\dg\,\gamma(\hat a)\,h\,w$. The algebra $\Hom(\gamma,\gamma)$ plays this role in \cite{Bischoff:2016jmy} for $\gamma$ without multiplicities (section 4.1 and the proof of Theorem 4.11, where the extremal maps correspond to its minimal projections), and in \cite{Bischoff:2020iac,Bischoff:2021snn} for discrete local subfactors, where it is the algebra of bounded densities of the bimodule maps with respect to the conditional expectation (\cite{Bischoff:2020iac}, Proposition 4.44; \cite{Bischoff:2021snn}, eq.~(2.4)).

The tool is Frobenius reciprocity. An operator $T\in\hat{\cal A}$ with $T\,a=\beta(a)\,T$ for $a\in{\cal A}$, where $\beta$ is any endomorphism of $\hat{\cal A}$, which need not fix ${\cal A}$, is charged with respect to the additive algebra. In the notation of section \ref{SecIIorder} it is an intertwiner between the inclusion map $\iota$ and $\beta\iota$. The lemma says that these operators are in one to one correspondence with the intertwiners between $\gamma$ and $\beta$, which relate two endomorphisms of the maximal algebra itself (see section \ref{SecIIQ}). For $\beta$ irreducible the first map is, up to normalization and adjoints, the one of Lemma 4.3 of \cite{Bischoff:2016jmy}, and it is dual to the correspondence between the isometries $\omega_r^i$ and the order parameters (section \ref{SecIIorder}).

\begin{lemma}[Frobenius reciprocity]\label{lemfrob}
For any endomorphism $\beta$ of $\hat{\cal A}$ the maps
\be
\Hom(\gamma,\beta)\ni s\mapsto s\,w\in\Hom(\iota,\beta\iota)\,,\qquad\qquad \Hom(\iota,\beta\iota)\ni T\mapsto\sqrt{\lambda}\,\beta(v\dg)\,T\in\Hom(\gamma,\beta)\,,
\ee
are inverse to each other.
\end{lemma}
\begin{proof}
This is Lemma \ref{lemfrob2}(a) for $\mu=\id$, for which $\hat\mu=\gamma$.
\end{proof}

We also need a density property of the isometry $w$. A simple consequence of \req{Qsystem} is that
\be\label{density}
\gamma(\hat{\cal A})\,w\,{\cal H}\;\;\textrm{is dense in}\;\;{\cal H}\,,
\ee
because $\gamma(v\dg)\,w=\lambda^{-1/2}$. In other words, $(\gamma,w)$ is the minimal Stinespring representation of the conditional expectation.

As a first consequence, every dilation of a topological map comes from the dilation $(\gamma,w)$ of the conditional expectation, and the minimal ones are pieces of $\gamma$. Recall that a dilation $(\beta,T)$ is minimal when $\beta(\hat{\cal A})\,T\,{\cal H}$ is dense in ${\cal H}$, that is, when $\beta$ contains nothing more than what the map needs.

\begin{corollary}\label{corsummand}
If $(\beta,T)$ is a dilation of $\Phi$ then $T=s\,w$ with $s\in\Hom(\gamma,\beta)$, and $\Phi=\Phi_{s\dg s}$. If the dilation is minimal, $\beta$ is equivalent to a subsector of $\gamma$.
\end{corollary}
\begin{proof}
The first statement is the lemma, and $T\dg\beta(\hat a)\,T=w\dg s\dg\beta(\hat a)\,s\,w=w\dg\gamma(\hat a)\,s\dg s\,w$. If the dilation is minimal, $\beta(\hat{\cal A})\,T\,{\cal H}=s\,\gamma(\hat{\cal A})\,w\,{\cal H}$ is dense, so $s$ has dense range by \req{density}. The operator $s\in\Hom(\gamma,\beta)$ goes in the opposite direction, and in general it is not an isometry. To present $\beta$ as a part of $\gamma$ we need instead an isometry $W\in\Hom(\beta,\gamma)$, so that $\beta=W\dg\gamma(\cdot)\,W$. It is obtained from the polar decomposition $s=u\,|s|$, which separates an operator into a positive factor and a partial isometry. Both factors are intertwiners, $|s|\in\Hom(\gamma,\gamma)$ and $u\in\Hom(\gamma,\beta)$, and since $s$ has dense range, $u\,u\dg=\one$. Then $W\equiv u\dg$ is an isometry in $\Hom(\beta,\gamma)$, and $W\dg\gamma(\hat a)\,W=u\,\gamma(\hat a)\,u\dg=\beta(\hat a)\,u\,u\dg=\beta(\hat a)$.
\end{proof}

The corollary is the reason why the topological maps are labelled by the algebra $\Hom(\gamma,\gamma)$. A completely positive bimodule map has a dilation, the dilation is of the form $(\beta,s\,w)$, and the map only depends on the positive operator $h=s\dg s$. The properties of the map are then read from those of $h$: the map is positive when $h$ is positive, and it is unital when $h$ is normalized. This is the content of the following theorem. In its proof we have to check that different operators $h$ give different maps, which follows from \req{density}, and that all the bimodule maps are obtained, which is a counting of dimensions. For the maps dominated by a multiple of the conditional expectation the correspondence is the Radon-Nikodym theorem for completely positive maps \cite{Arveson:1969}, applied to the representation $(\gamma,w)$ of $\varepsilon$; it is used in this form in \cite{Bischoff:2020iac} (proof of Theorem 4.34) and \cite{Bischoff:2021snn} (section 6.1).

\begin{theorem}[Fourier parametrization]\label{thmfourier}
The topological maps of $R$ are in one to one affine correspondence with the positive elements $h$ of $\Hom(\gamma,\gamma)$ normalized by $\phi(h)\equiv w\dg h\,w=1$. Precisely, $\Phi_h(\hat a)\equiv w\dg\,\gamma(\hat a)\,h\,w$ defines a linear bijection $h\mapsto\Phi_h$ between $\Hom(\gamma,\gamma)$ and the bimodule maps of $\hat{\cal A}(R)$; the map $\Phi_h$ is completely positive if and only if $h\geq0$, and unital if and only if $\phi(h)=1$. The conditional expectation is $\varepsilon=\Phi_{\one}$.
\end{theorem}

\begin{proof}
The map $\Phi_h=w\dg\gamma(\cdot)\,h\,w$ takes values in $\hat{\cal A}$, and it is a bimodule map because $\gamma(a)$ commutes with $h$ and $\gamma(a)\,w=w\,a$. The correspondence is injective, that is, the map determines $h$: if $\Phi_h=0$ then $\la\gamma(\hat a)w\,\xi|h\,w\,\eta\ra=\la\xi|\Phi_h(\hat a\dg)\eta\ra=0$, so $h\,w=0$ by \req{density}; then $h\,\gamma(\hat a)\,w=\gamma(\hat a)\,h\,w=0$ and $h=0$, again by \req{density}. Next we look at positivity. If $h\geq0$ then $\Phi_h=(h^{1/2}w)\dg\gamma(\cdot)(h^{1/2}w)$ is completely positive. Conversely, a completely positive bimodule map has a dilation, by Theorem \ref{thmtwo} and the remark after its proof, and it is of the form $\Phi_{s\dg s}$ by Corollary \ref{corsummand}; by injectivity, $\Phi_h$ completely positive implies $h\geq0$. The normalization is simple. Since $\Phi_h(\one)=w\dg h\,w$ commutes with ${\cal A}$, it is a number (the subfactor is irreducible), and $\Phi_h$ is unital if and only if $\phi(h)=1$. Finally $\Phi_\one=\varepsilon$ by \req{condexp}. It remains to show that every bimodule map, not necessarily positive, is of the form $\Phi_h$. This is a counting of dimensions, for which we label the bimodule maps in a second way.

In this second parametrization the roles of $\gamma$ and $\rho$ are exchanged. It looks at what a map does to the order parameters, and not at how it is dilated. A bimodule map is determined by its action on the non-local operators, and all of them are contained in the master charge $v$. The image of $v$ has to carry the same charge $\rho$ as $v$, and this only leaves the freedom of a matrix $b$ that mixes the copies of each sector inside $\rho$. Let $\Phi$ be a normal bimodule map (normality is automatic for finite index) and $y\equiv\Phi(v)$. Then $y\,a=\Phi(v\,a)=\rho(a)\,y$, and $b\equiv\lambda\,\varepsilon(y\,v\dg)\in{\cal A}$ commutes with $\rho({\cal A})$, because $v\dg\rho(a)=a\,v\dg$. From the expansion $\hat a=\lambda\,\varepsilon(\hat a\,v\dg)\,v$, which is \req{expa} in terms of the master charge, we get $b\,v=y$ and
\be\label{bapp}
\Phi(\hat a)=\lambda\,\varepsilon(\hat a\,v\dg)\,\Phi(v)=\lambda\,\varepsilon(\hat a\,v\dg)\,b\,v\equiv\Phi^b(\hat a)\,.
\ee
The element $b\in\Hom(\rho,\rho)$ is unique, since $b\,v=0$ implies $0=\varepsilon(b\,v\,v\dg)=\lambda^{-1}b$. Conversely each $\Phi^b$ is a normal bimodule map. Then $b\mapsto\Phi^b$ is a linear bijection between $\Hom(\rho,\rho)\simeq\oplus_r M_{N_r}(\mathbb{C})$ and the normal bimodule maps. The composition is $\Phi^{b_1}(\Phi^{b_2}(v))=\Phi^{b_1}(b_2\,v)=b_2\,b_1\,v$, that is $\Phi^{b_1}\circ\Phi^{b_2}=\Phi^{b_2b_1}$, with the order reversed because the additive operator $b_2$ passes through the first map. The identity map is $\Phi^\one$, and $\varepsilon(v)=\lambda^{-1/2}w$ gives $\varepsilon=\Phi^{ww\dg}$ since $w^{\dagger}v=\lambda^{-1/2}$. The space of bimodule maps has then dimension $\sum_r N_r^2$. This is also the dimension of $\Hom(\gamma,\gamma)\simeq\Hom(\id,\rho^2)$ (Theorem \ref{thmmorita}), since $\rho^2$ contains the identity $\sum_r N_r^2$ times. Hence the injective linear map $h\mapsto\Phi_h$ is onto.
\end{proof}

\noindent\textbf{The two parametrizations.} The proof shows that the topological maps span the bimodule maps, and that these are labelled in two ways, by $h\in\Hom(\gamma,\gamma)$ and by $b\in\Hom(\rho,\rho)$. Inserting $\Phi_h(v)=w\dg x\,h\,w$ in the definition of $b$ gives the relation $b(h)=\lambda\,\varepsilon(w\dg x\,h\,w\,v\dg)$ between the two parametrizations. It is a linear bijection from $\Hom(\gamma,\gamma)$ to $\Hom(\rho,\rho)$, and it corresponds, up to conventions, to the subfactor theoretical Fourier transform (\cite{Bischoff:2020iac}, section 4.3; \cite{Bischoff:2021snn}, Definition 6.2 and Proposition 6.9). Using $\psi_r^i=\sqrt{\lambda/d_r}\,\omega_r^{i\,\dagger}v$ and $\Phi^b(\psi_r^i)=\sqrt{\lambda/d_r}\,\omega_r^{i\,\dagger}\,b\,v$ we get the action on the order parameters,
\be
\Phi^b(\psi_r^i)=\sum_j b^{\,r}_{ij}\;\psi_r^j\,,\qquad\qquad b=\sum_{r,i,j}b^{\,r}_{ij}\;\omega_r^i\,\omega_r^{j\,\dagger}\,.
\ee
So a topological map acts on the order parameters of the sector $r$ through the block of $b$ in that sector; if $\rho$ is multiplicity free, $\Phi^b(\psi_r)=b_r\,\psi_r$ with numbers $b_r$. This is the precise sense in which the order parameters are ``charged'' under the topological maps of $R$, and in the same sense the disorder parameters are charged under those of $R'$.

In example (A) everything is explicit. As in section \ref{SecIIQ}, write $h=\sum_g h(g)\,P_g$, with $P_g$ the minimal projection of the sector $\alpha_g$. A positive normalized $h$ is a probability distribution $p(g)=h(g)/|G|$ on $G$, and $\Phi_h=\sum_g p(g)\,\alpha_g$ is a mixture of group elements. The map acts on the multiplet $\psi_r^i$ through the matrix $b^r=\sum_g p(g)\,D^r(g)^T$, where $D^r(g)$ is the unitary matrix by which $\alpha_g$ acts on the multiplet, $\alpha_g(\psi_r^i)=\sum_j D^r_{ji}(g)\,\psi_r^j$. The relation between $h$ and $b$ is the Fourier transform on the group, which is the origin of the name.

\subsection{Extremal maps and Kraus operators}\label{SecIVext}

We now find the extremal points of the convex set of topological maps, their weights in the conditional expectation, and the operators of the complementary region that implement them.

\noindent\textbf{The weight of a sector in the vacuum channel.} The functional $\phi(h)\equiv w\dg h\,w$ on $\Hom(\gamma,\gamma)$ is a number by irreducibility (since $w\dg h\,w\in\hat{\cal A}$ but also $w\dg h\,w\in{\cal A}'$), and it is $\lambda^{-1}$ times the trace of the category: for any isometry $W\in\Hom(\beta,\gamma)$,
\be\label{trace}
\phi(WW\dg)=\Vert W\dg w\Vert^2=\frac{d_\beta}{\lambda}\,.
\ee
This is Lemma 4.3 of \cite{Bischoff:2016jmy}. All the weights $d_\alpha/\lambda$ of this section come from this formula, so we give its proof in some detail, in five steps. The reader willing to take \req{trace} for granted can go directly to Corollary \ref{corext}.

\noindent\emph{1. Conjugates and dimensions.} A sector has a conjugate, in the same way as a charge has an anticharge, when the pair can be created from the vacuum and annihilated into it. For an endomorphism $\mu$ with conjugate $\bar\mu$ this means that there are intertwiners $R_\mu\in\Hom(\id,\bar\mu\mu)$ and $\bar R_\mu\in\Hom(\id,\mu\bar\mu)$ (not to be confused with the region $R$), the vertices that create the pair from the vacuum in the two possible orders, which solve the conjugate equations
\be\label{Aconj}
\bar R_\mu\dg\,\mu(R_\mu)=\one\,,\qquad\qquad R_\mu\dg\,\bar\mu(\bar R_\mu)=\one\,.
\ee
The first one says that creating a pair next to a charge $\mu$, and then annihilating the old charge with the new anticharge, leaves a charge $\mu$ as it was; the second one says the same for $\bar\mu$. Among the solutions there is a preferred class, the standard solutions. For an irreducible sector they are the solutions with $R_\mu\dg R_\mu=\bar R_\mu\dg\bar R_\mu$, and in general they are the sums of those of the irreducible parts. The dimension is read from a standard solution, $R_\mu\dg R_\mu=\bar R_\mu\dg\bar R_\mu=d_\mu$: it is the amplitude for creating a pair and annihilating it. Moreover, for a standard solution
\be\label{Atr}
{\rm Tr}_\mu(h)\equiv\bar R_\mu\dg\,(h\times\one)\,\bar R_\mu=\bar R_\mu\dg\,h\,\bar R_\mu\,,\qquad h\in\Hom(\mu,\mu)\,,
\ee
is a trace on the algebra $\Hom(\mu,\mu)$, and its value on a projection $WW\dg$, with $W\in\Hom(\beta,\mu)$ an isometry, is the dimension $d_\beta$ of the subsector that the projection selects (section 2.2 of \cite{bischoff2015tensor}; see also \cite{Longo:1989tt}). The same definitions apply to maps between different algebras.

\noindent\emph{2. The solution for $\iota$.} The conjugate of the inclusion map $\iota:{\cal A}\to\hat{\cal A}$ is $\ib\equiv\iota^{-1}\circ\gamma:\hat{\cal A}\to{\cal A}$, with $\gamma=\iota\ib$ and $\rho=\ib\iota$ (section \ref{SecIIQ}). The two isometries of the Q-system give a solution of the conjugate equations for $\iota$, namely $R_\iota\equiv\lambda^{1/4}\,w\in\Hom(\id,\ib\iota)$ and $\bar R_\iota\equiv\lambda^{1/4}\,v\in\Hom(\id,\iota\ib)$. In fact $\iota(R_\iota)$ is $R_\iota$ seen as an element of $\hat{\cal A}$, and $\ib(\bar R_\iota)=\lambda^{1/4}\gamma(v)$, so that \req{Aconj} reads
\be\label{Aiotaeq}
\bar R_\iota\dg\,\iota(R_\iota)=\lambda^{1/2}\,v\dg w=\one\,,\qquad\qquad R_\iota\dg\,\ib(\bar R_\iota)=\lambda^{1/2}\,w\dg\gamma(v)=\one\,,
\ee
and both hold by \req{Qsystem}. The solution is standard because $\iota$ is irreducible and $R_\iota\dg R_\iota=\bar R_\iota\dg\bar R_\iota=\lambda^{1/2}$. This number is the dimension of $\iota$, $d_\iota=[\hat{\cal A}:{\cal A}]^{1/2}$, because the index of an irreducible inclusion is the minimal one \cite{Longo:1989tt}.

\noindent\emph{3. The solution for $\gamma$.} The canonical endomorphism $\gamma=\iota\ib$ is its own conjugate. A standard solution for a product is obtained by nesting those of the factors, creating the pair of the inner factor inside the pair of the outer one. Here the outer factor is $\iota$ and the inner one is $\ib$, whose conjugate is $\iota$, with $\bar R_{\ib}=R_\iota$. Hence
\be\label{Agamma}
\bar R_\gamma=\iota(R_\iota)\,\bar R_\iota=\lambda^{1/2}\,w\,v\in\Hom(\id,\gamma^2)\,.
\ee
As an operator, $v$ creates $\gamma$ from the vacuum and then $w$ opens it into two copies.

\noindent\emph{4. The trace.} Using \req{Agamma} in \req{Atr} for $\mu=\gamma$ we get, for $h\in\Hom(\gamma,\gamma)$,
\be\label{Atrgamma}
{\rm Tr}_\gamma(h)=\bar R_\gamma\dg\,h\,\bar R_\gamma=\lambda\;v\dg\,\big(w\dg h\,w\big)\,v=\lambda\,w\dg h\,w=\lambda\,\phi(h)\,,
\ee
since $w\dg h\,w$ is a number, as we said above, and $v$ is an isometry.

\noindent\emph{5. The value.} For an isometry $W\in\Hom(\beta,\gamma)$ the trace of the projection $WW\dg$ is the dimension $d_\beta$ of the subsector it selects, by step 1. Then \req{Atrgamma} gives $\phi(WW\dg)=d_\beta/\lambda$, and $\phi(WW\dg)=(W\dg w)\dg\,W\dg w$ is the other expression in \req{trace}. The argument holds with or without multiplicities in $\gamma$, and $\beta$ does not need to be irreducible.

In words, \req{trace} says that the vacuum channel $w$ weighs each sector of $\gamma$ by its dimension. This is why the dimensions appear as the Haar weights $d_\alpha/\lambda$ in the decomposition of the conditional expectation into extremal maps (Corollary \ref{corext} below).

\noindent\textbf{Extremal maps.} The extremal maps are the ones that cannot be written as a mixture of other maps, that is, as a convex combination $t\,\Phi_1+(1-t)\,\Phi_2$, with $0<t<1$, of two different topological maps. Only such combinations are meaningful here: with arbitrary coefficients one leaves the set of topological maps, since positivity or unitality fails, and indeed every bimodule map is a linear combination, with arbitrary coefficients, of extremal ones (section \ref{SecIVfourier}). In the parametrization of the theorem the topological maps form the convex set of the positive and normalized elements of $\Hom(\gamma,\gamma)$, and its extremal points are the minimal projections, suitably normalized. A minimal projection of $\Hom(\gamma,\gamma)$ selects an irreducible part of $\gamma$. So the extremal maps are the ones whose dilation cannot be split, and the weight of each of them in the conditional expectation is given by \req{trace}.

\begin{corollary}[Extremal maps and Haar decomposition]\label{corext}
The extremal topological maps are labelled by the irreducible sectors of $\gamma$, and $\varepsilon$ is their average weighted by the dimensions. Precisely:

\noindent (a) The extremal maps are $\Phi_{P/\phi(P)}$ with $P$ a minimal projection of $\Hom(\gamma,\gamma)$. Writing $P=W W\dg$ with $W\in\Hom(\gamma_\alpha,\gamma)$ an isometry and $\gamma_\alpha$ irreducible,
\be\label{extremal}
\Phi_{\alpha,W}(\hat a)=T_W\dg\,\gamma_\alpha(\hat a)\,T_W\,,\qquad\qquad T_W\equiv\sqrt{\frac{\lambda}{d_\alpha}}\;W\dg\,w\,.
\ee
(b) If $\gamma$ is multiplicity free the topological maps form a simplex with vertices $\Phi_\alpha$, and
\be\label{haar}
\varepsilon=\sum_\alpha\frac{d_\alpha}{\lambda}\;\Phi_\alpha\,.
\ee
(c) If $n_\alpha>1$ the extremal maps with label $\alpha$ form a continuum, given by $W_\xi=\sum_j\xi_j W_\alpha^j$ with $\xi$ a unit vector of $\mathbb{C}^{n_\alpha}$. In general $\varepsilon=\sum_{\alpha,j}(d_\alpha/\lambda)\,\Phi_{\alpha,W_\alpha^j}$.
\end{corollary}

\begin{proof}
By the theorem, we have to find the extremal points of the set of $h\geq0$ with $\phi(h)=1$ in the finite dimensional algebra $\Hom(\gamma,\gamma)$. The functional $\phi$ is positive and faithful: if $h\geq 0$ and $\phi(h)=\Vert h^{1/2}w\Vert^2=0$ then $h=0$ by the argument above. If $h$ has two different non-zero spectral projections it is a non-trivial convex combination, and the same holds for a multiple of a projection which is not minimal. Conversely, if $P$ is a minimal projection and $P/\phi(P)=t\,h_1+(1-t)\,h_2$, then $h_i=P\,h_i\,P$ is a multiple of $P$. Hence the extremal points are $P/\phi(P)$ with $P$ minimal. Writing $P=WW\dg$, $W\in\Hom(\gamma_\alpha,\gamma)$, we have $\phi(P)=d_\alpha/\lambda$ by \req{trace}, and
\be
\Phi_{P/\phi(P)}(\hat a)=\frac{\lambda}{d_\alpha}\,w\dg\gamma(\hat a)\,WW\dg w=\frac{\lambda}{d_\alpha}\,w\dg W\,\gamma_\alpha(\hat a)\,W\dg w=T_W\dg\,\gamma_\alpha(\hat a)\,T_W\,.
\ee
This is \req{extremal}, the compression of the sector $\gamma_\alpha$ by the operator $T_W$ charged under it. $T_W$ is an isometry by \req{trace}, it belongs to $\Hom(\iota,\gamma_\alpha\iota)$ by Lemma \ref{lemfrob}, and the dilation is minimal because $\gamma_\alpha(\hat{\cal A})\,W\dg w\,{\cal H}=W\dg\gamma(\hat{\cal A})\,w\,{\cal H}$ is dense. The projection $P$ is minimal if and only if $\gamma_\alpha$ is irreducible. This gives (a) and, together with Corollary \ref{corsummand}, the statements on minimal dilations made after the corollary. If $\Hom(\gamma,\gamma)$ is commutative it has finitely many minimal projections $P_\alpha$, with $\sum_\alpha P_\alpha=\one$, and the set is a simplex; by linearity $\varepsilon=\Phi_\one=\sum_\alpha\phi(P_\alpha)\,\Phi_{P_\alpha/\phi(P_\alpha)}$, which is (b). In general the minimal projections of the block $M_{n_\alpha}(\mathbb{C})$ are $W_\xi W_\xi\dg$, and $\one=\sum_{\alpha,j}W_\alpha^jW_\alpha^{j\,\dagger}$ gives (c).
\end{proof}

\begin{figure}[ht]
\centering
\begin{tikzpicture}[>=stealth,every node/.style={font=\small}]
\begin{scope}
\coordinate (A) at (0,2.6); \coordinate (B) at (-1.5,0); \coordinate (C) at (1.5,0);
\node at (0,3.55) {maps of $R$: conjugacy classes};
\filldraw[fill=figdisfill,draw=figdis,thick] (A) -- (B) -- (C) -- cycle;
\fill (A) circle (1.8pt) (B) circle (1.8pt) (C) circle (1.8pt);
\node[above] at (A) {$\Phi_{[e]}=\id$\ \ $(\tfrac16)$};
\node[below] at (B) {$\Phi_{[(12)]}$\ \ $(\tfrac12)$};
\node[below] at (C) {$\Phi_{[(123)]}$\ \ $(\tfrac13)$};
\coordinate (E) at (barycentric cs:A=1,B=3,C=2);
\fill[figdis] (E) +(0,0.11) -- +(0.11,0) -- +(0,-0.11) -- +(-0.11,0) -- cycle;
\node[right] at (E) {$\varepsilon$};
\coordinate (P) at (barycentric cs:A=1,C=2);
\draw[thick,fill=white] (P) circle (2.2pt);
\node[right] at (P) {\ $\Phi_{[(12)]}\circ\Phi_{[(12)]}$};
\end{scope}
\begin{scope}[xshift=7.6cm]
\coordinate (A) at (0,2.6); \coordinate (B) at (-1.5,0); \coordinate (C) at (1.5,0);
\node at (0,3.55) {maps of $R'$: representations};
\filldraw[fill=red!7,draw=figord,thick] (A) -- (B) -- (C) -- cycle;
\fill (A) circle (1.8pt) (B) circle (1.8pt) (C) circle (1.8pt);
\node[above] at (A) {$\Phi'_{\mathbf 1}=\id$\ \ $(\tfrac16)$};
\node[below] at (B) {$\Phi'_{\rm sgn}$\ \ $(\tfrac16)$};
\node[below] at (C) {$\Phi'_{\mathbf 2}$\ \ $(\tfrac23)$};
\coordinate (E) at (barycentric cs:A=1,B=1,C=4);
\fill[figord] (E) +(0,0.11) -- +(0.11,0) -- +(0,-0.11) -- +(-0.11,0) -- cycle;
\node[left] at (E) {$\varepsilon'$};
\end{scope}
\end{tikzpicture}
\caption{The topological maps for two balls with the symmetry $S_3$. Left: the maps of $R$, labelled by the conjugacy classes. Right: the maps of $R'$, labelled by the irreducible representations. Diamonds: the conditional expectations. The number in parentheses next to each vertex is its weight in the conditional expectation, $d_\alpha/\lambda$. Open dot: a composition.}
\label{fig:simplex}
\end{figure}
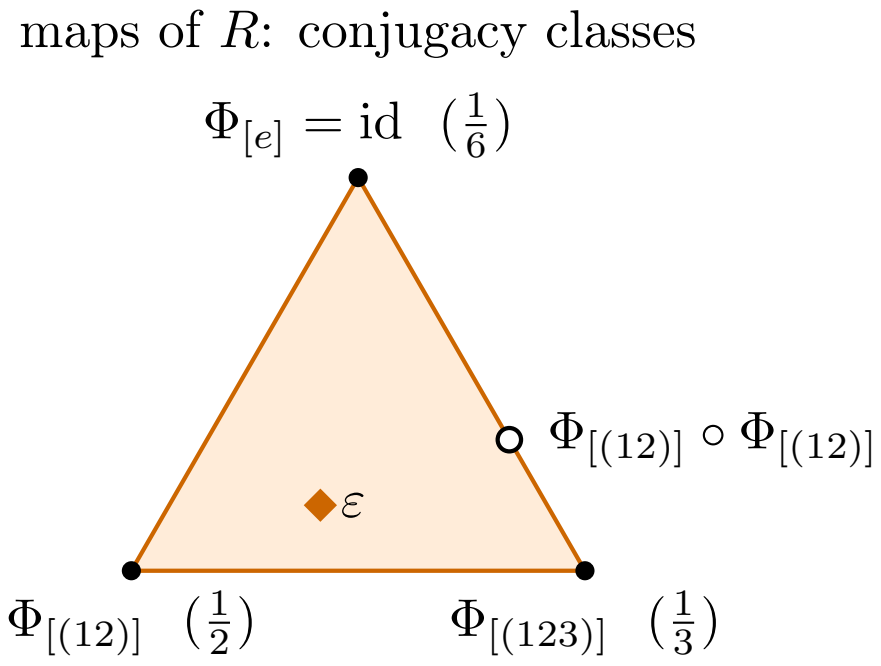

For a group, \req{haar} is the familiar average $\varepsilon=|G|^{-1}\sum_g\alpha_g$. In example (B) with $G=S_3$ the two convex sets of topological maps, those of $R$ and those of $R'$, are drawn in figure \ref{fig:simplex}. The maps of $R$ form a triangle whose vertices are the extremal maps, labelled by the three conjugacy classes: the identity, the class of the transpositions and the class of the 3-cycles. Their Kraus operators are the disorder parameters of $R'$. The conditional expectation $\varepsilon$ is the point with weights $d_\alpha/\lambda$, the sizes of the classes divided by $|S_3|=6$: these are the numbers in parentheses next to the vertices. The composition of two extremal maps is again in the triangle, for example $\Phi_{[(12)]}\circ\Phi_{[(12)]}=\frac13\,\id+\frac23\,\Phi_{[(123)]}$. The maps of $R'$, whose Kraus operators are the order parameters of $R$, form a second triangle, with vertices labelled by the irreducible representations ${\mathbf 1}$, ${\rm sgn}$ and ${\mathbf 2}$, and the conditional expectation $\varepsilon'$ at the weights $d_r^2/6$. These are the hypergroups of the conjugacy classes and of the characters of $S_3$, case (a) of the road map of section \ref{SecVI}.

A topological map is extremal if and only if its minimal dilation is irreducible, and the endomorphisms that appear in minimal dilations are exactly the subsectors of $\gamma$. The irreducible ones, which label the extremal maps, are obtained from the algebra $A_{\id}=\Hom(\id,\rho^2)$ of section \ref{SecIIIdual}. When the Q-system $\lbrace\rho,w,x\rbrace$ is commutative with respect to a braiding, in particular for finite index subnets of a conformal net, $\gamma$ is multiplicity free, and these statements reduce to those of \cite{Bischoff:2016jmy} (section 4 and appendix A) and, for discrete local subfactors, of \cite{Bischoff:2020iac} (Proposition 4.44 and Lemma 9.9); the map $h\mapsto\Phi_h$ is the one that assigns a bimodule map to a density in \cite{Bischoff:2021snn} (section 6.1). What we add, as far as we can see, is that no locality, braiding or multiplicity assumption is needed. This is important for HDV inclusions, where multiplicities do appear.

\noindent\textbf{Kraus operators.} We now pass to the complementary region. By Theorem \ref{thmtwo}(iii) the Kraus operator of a dilation $(\beta,T)$ is $U_\beta\dg\,T$. Comparing \req{extremal} with the disorder parameters \req{tau}, we find that for the irreducible dilations found above, with $\beta=\gamma_\alpha$, the Kraus operators are precisely the disorder parameters.

\begin{prop}\label{propkraus}
(a) The extremal topological maps of $R$ are the compressions by the disorder parameters, $\Phi_{\alpha,W_\alpha^j}(\hat a)=\tau_\alpha^{j\,\dagger}\,\hat a\;\tau_\alpha^j$. The conditional expectation is the compression by the master charge of $R'$, $\varepsilon(\hat a)=v'^{\dagger}\,\hat a\,v'$, and \req{haar} is the expansion of the master charge in disorder parameters.

\noindent (b) Two isometries $\tau_1,\tau_2\in\hat{\cal A}(R')$ define the same map \eqref{spatial} if and only if $\tau_2=u\,\tau_1$ with $u$ a partial isometry in ${\cal A}(R')$. If both are minimal, in the sense that $\hat{\cal A}(R)\,\tau_i\,{\cal H}$ is dense, then $u$ is unitary and $\sigma_2=\Ad u\circ\sigma_1$.

\noindent (c) Let $e\in\hat{\cal A}(R')$ be the Jones projection onto the closure of ${\cal A}(R)|\Omega_\varepsilon\ra$. Then $e=V V\dg$ with $V=u\,v'$ for some unitary $u\in{\cal A}(R')$.
\end{prop}

Part (b) is the ambiguity in the choice of Kraus operator: one can always multiply a disorder parameter by an additive partial isometry of $R'$. Two operators of $R'$ implement the same map exactly when they differ by an additive operator of $R'$, and the argument is the one that gives the uniqueness of the dilation: the map fixes all the scalar products between the vectors $\hat a\,\tau|\xi\ra$. The invariant attached to a topological map is the generalized DHR sector of $R'$ created by its Kraus operator, and not the operator itself. Part (c) is a technical remark. It says that the Jones projection, whose role in the context of entropic order parameters was discussed in \cite{Casini:2020rgj,Magan:2020ake}, is the range projection of the master charge of $R'$, up to an additive operator.

\begin{proof}
(a) By Theorem \ref{thmtwo}(iii) applied to the dilation $(\gamma_\alpha,T_{W_\alpha^j})$, the Kraus operator is $U_{\gamma_\alpha}\dg\,T_{W_\alpha^j}$, which is $\tau_\alpha^j$ by \req{tau}. For the dilation $(\gamma,w)$ of $\varepsilon$ the Kraus operator is $U_\gamma\dg\,w=\hat J J\,w=v'$. (b) If $\tau_2=u\,\tau_1$ with $u\in{\cal A}(R')$ and $u\dg u\,\tau_1=\tau_1$, clearly the two maps coincide. Conversely, if they coincide, $u\,(\hat a\,\tau_1|\xi\ra)\equiv\hat a\,\tau_2|\xi\ra$ is well defined and isometric, because the scalar products on both sides are $\la\xi|\Phi(\hat a_1\dg\hat a_2)\eta\ra$. It extends to a partial isometry, an operator that is isometric on a subspace and vanishes on its orthogonal complement, that commutes with $\hat{\cal A}$, so $u\in{\cal A}(R')$, and $u\,\tau_1=\tau_2$. In the minimal case $u$ is unitary and $\tau_2\,a'=u\,\sigma_1(a')\,\tau_1=u\,\sigma_1(a')\,u\dg\,\tau_2$. (c) The Jones projection $e$ belongs to ${\cal A}'=\hat{\cal A}(R')$, and it satisfies $e\,\hat a\,e=\varepsilon(\hat a)\,e$ \cite{Jones1983,Longo:1994xe}. Since $\hat{\cal A}(R')$ is a type III factor there is an isometry $V\in\hat{\cal A}(R')$ with $VV\dg=e$, and $V\dg\hat a\,V=V\dg e\,\hat a\,e\,V=\varepsilon(\hat a)$. Both $V$ and $v'$ are minimal Kraus operators of $\varepsilon$: $\hat{\cal A}\,V{\cal H}$ contains $\hat{\cal A}|\Omega_\varepsilon\ra$, and $\hat{\cal A}\,v'{\cal H}=U_\gamma\dg\gamma(\hat{\cal A})\,w\,{\cal H}$ is dense by \req{density}. Then (b) applies.
\end{proof}

Symmetrically, the extremal topological maps of $R'$ are the compressions by the order parameters of $R$, $\psi_r^{i\,\dagger}(\cdot)\,\psi_r^i$, and by their superpositions within a sector, and the conditional expectation of $R'$ is the compression by the master charge $v$.

\noindent\textbf{Simplex and commutativity.} The two parametrizations give the two statements of the following corollary. The shape of the convex set is read from $\Hom(\gamma,\gamma)$, where positivity is simple, and the composition from $\Hom(\rho,\rho)$, where it is the product of matrices.

\begin{corollary}\label{corcomm}
The set of topological maps of $R$ is a simplex if and only if $\gamma$ is multiplicity free, that is, if and only if the generalized DHR sectors of $R'$ appear in $\rho'$ with multiplicity one. The composition of topological maps of $R$ is commutative if and only if $\rho$ is multiplicity free.
\end{corollary}

\begin{proof}
The first statement is Corollary \ref{corext}, with the multiplicities of $\rho'$ given by \req{decomprime}. For the second, the composition of bimodule maps is the opposite of the product of $\Hom(\rho,\rho)\simeq\oplus_r M_{N_r}(\mathbb{C})$, and topological maps span the bimodule maps.
\end{proof}

For $\gamma$ multiplicity free the simplex is Proposition 4.10 of \cite{Bischoff:2016jmy}, and the identification of the algebra spanned by the maps with the self-intertwiners of the dual canonical endomorphism is Remark 4.23 there.

Applied to $R'$ the corollary gives the exchanged conditions, because $\gamma'$ has the multiplicities of $\rho$ and $\rho'$ those of $\gamma$: the topological maps of $R'$ form a simplex if and only if $\rho$ is multiplicity free, and their composition is commutative if and only if $\gamma$ is.

\subsection{The canonical symmetry category}\label{SecIVcat}

Topological maps can be composed, and the composition has a simple expression in both forms. If $\Phi_i=T_i\dg\,\beta_i(\cdot)\,T_i=\tau_i\dg(\cdot)\,\tau_i$, $i=1,2$, then
\be\label{compo}
\Phi_1\circ\Phi_2=T_{12}\dg\;\beta_1\beta_2(\cdot)\;T_{12}=(\tau_2\tau_1)\dg\,(\cdot)\,(\tau_2\tau_1)\,,\qquad\qquad T_{12}\equiv\beta_1(T_2)\,T_1\,.
\ee
In fact $\Phi_1(\Phi_2(\hat a))=T_1\dg\,\beta_1\big(T_2\dg\,\beta_2(\hat a)\,T_2\big)\,T_1$, and $T_{12}\,a=\beta_1(T_2\,a)\,T_1=\beta_1\beta_2(a)\,T_{12}$ for $a\in{\cal A}$. For the spatial form, $\Phi_1(\Phi_2(\hat a))=\tau_1\dg\tau_2\dg\,\hat a\,\tau_2\tau_1$, and $\tau_2\tau_1\,a'=\sigma_2\sigma_1(a')\,\tau_2\tau_1$ for $a'\in{\cal A}(R')$. In words, the endomorphisms are composed and the charged isometries are multiplied, the second one being transported by the first endomorphism, while in the complementary region the Kraus operators are simply multiplied in the opposite order. In terms of the Fourier parameters one finds, with similar manipulations (compare the convolution of \cite{Bischoff:2021snn}, Definition 6.31, for discrete local subfactors),
\be
\Phi_{h_1}\circ\Phi_{h_2}=\Phi_{h_1\ast h_2}\,,\qquad\qquad h_1\ast h_2=\sqrt\lambda\;\gamma(v\dg)\,w\dg\,\gamma(h_2)\,\gamma(w)\,h_1\,w\,.
\ee
This convolution is not the product $\star$ of \req{star}: for $\mu=\id$ the latter is the ordinary product of $\Hom(\gamma,\gamma)$. For a group they are the convolution and pointwise product of functions on $G$.

Before giving the definition, let us explain which objects should form the symmetry category. For a group the answer seems obvious, and this is precisely what can mislead. In example (A) the extremal topological maps are the automorphisms $\alpha_g$, and their minimal dilations are the same automorphisms, with $T=\one$: the map and its dilation coincide, and the maps compose as the group. One could then think that, in general, the topological maps themselves are the objects of the symmetry category. This cannot work for non-invertible symmetries. The composition of two maps is a convex combination of maps, with probabilities as coefficients (section \ref{SecIVthree}), and the maps do not come with a natural notion of intertwiner between them, nor of decomposition into irreducible parts. Their dilations, which are endomorphisms of $\hat{\cal A}(R)$, do: they can be composed as in \req{compo}, added and decomposed, and they are connected by intertwiners. For a group the two notions coincide, which is why the distinction is invisible there. The dilations also keep a topological character. They are not topological maps, since in general they do not leave the additive operators of $R$ untouched. But they can be chosen to act trivially on the additive operators of any part $D$ of $R$ whose removal does not change the topology of $R$ (Theorem \ref{thmtransp}(d)), much as a DHR endomorphism can be chosen to act trivially outside any ball that contains its localization region. Finally, they are the only canonical choice. This motivates the following definition, which is justified by Theorem \ref{thmcentral} below.

\begin{defi}\label{defsym}
The \emph{canonical symmetry category} $\Sym_R$ of the region $R$ is the category of dilations of its topological maps: its objects are the endomorphisms of $\hat{\cal A}(R)$ appearing in minimal dilations of topological maps, together with their compositions, direct sums and sub-endomorphisms; its arrows are the intertwiners in $\hat{\cal A}(R)$; and the product is the composition of endomorphisms.
\end{defi}

No choice enters this definition. The notion of irreducible object is the intrinsic one, and it corresponds to extremality of the map. Notice that the morphisms in this category are not necessarily topological operators in the region. In general they are not. The following theorem identifies this category.

\begin{theorem}[Symmetry category of $R$ $=$ generalized DHR category of $R'$]\label{thmcentral}
The symmetry category of $R$ is the generalized DHR category of $R'$ with the opposite product. Precisely:

\noindent (a) $\Sym_R=\gen\gamma$, the category generated by the canonical endomorphism of ${\cal A}(R)\subset\hat{\cal A}(R)$.

\noindent (b) The commutant correspondence $\beta\mapsto\sigma_\beta$, $t\mapsto\sigma(t)$ of \req{sigmabeta} is an equivalence of tensor categories
\be\label{central}
\Sym_R=\gen\gamma\;\simeq\;\gen{\rho'}^{\,\opp}\,,
\ee
where opp denotes the opposite category (section \ref{SecIIIdual}). It preserves dimensions and maps $\gamma$ to $\rho'$.

\noindent (c) The extremal topological maps of $R$ correspond to the visible sectors $\rho'_\alpha$ of $R'$. The invisible sectors of $R'$ are never the dilation of a single topological map; they only appear in the dilations of composite maps.

\noindent (d) $\Sym_R$ is the Morita dual of the generalized DHR category $\gen\rho$ of $R$ with respect to its Q-system (Theorem \ref{thmmorita}).
\end{theorem}

The proof only has to put together what we know. Part (a) identifies the sectors that appear in the dilations, by Frobenius reciprocity: minimal dilations are the subsectors of $\gamma$, which include $\gamma$ itself as the minimal dilation of $\varepsilon$. Part (b) is the commutant correspondence applied to the category generated by $\gamma$. It is the statement that conjugating by the implementing unitaries, roughly speaking by the modular conjugations of the region, is compatible with all the structures of the categories; the reversal of the order is the same that takes $T_{12}=\beta_1(T_2)T_1$ into $\tau_2\tau_1$ in \req{compo}. Part (c) is again Frobenius reciprocity: a sector that is not contained in $\gamma$ has no charged operator in $\hat{\cal A}(R)$, so it cannot be the dilation of a map by itself. Part (d) is the induction of section \ref{SecIIIdual}.

\begin{proof}
(a) By Corollary \ref{corsummand} the endomorphisms in minimal dilations are subsectors of $\gamma$, and by the proof of Corollary \ref{corext} every subsector $\beta$ of $\gamma$, with isometry $W\in\Hom(\beta,\gamma)$, gives the minimal dilation $(\beta,W\dg w/\Vert W\dg w\Vert)$ of a topological map; here $W\dg w\neq 0$ because $\phi$ is faithful. In particular $\gamma$ itself appears, as the minimal dilation of $\varepsilon$. The category generated by the subsectors of $\gamma$ is $\gen\gamma$.

\noindent (b) By Proposition \ref{propcomm} and Lemma \ref{lemJ} the correspondence is a tensor functor from $\gen\gamma$ to the endomorphisms of ${\cal A}(R')$ with the opposite product, bijective on the spaces of intertwiners and compatible with adjoints. We choose $U_{\gamma^n}=U_\gamma^n$, so that $\sigma_{\gamma^n}=\rho'^{\,n}$. A subsector $\beta$ of a direct sum of powers of $\gamma$, with isometry $W$, is mapped to the subsector $\sigma_\beta$ of the corresponding direct sum of powers of $\rho'$, with isometry $\sigma(W)$, so the image lies in $\gen{\rho'}$. Conversely, a subsector of a direct sum of powers of $\rho'$ is determined up to equivalence by a projection $Q$ in the algebra of self-intertwiners, which by Proposition \ref{propcomm}(b) is of the form $Q=\sigma(P)$, with $P$ a projection in the corresponding algebra for $\gamma$. The subsector determined by $P$ is mapped to the one determined by $Q$. Hence every sector of $\gen{\rho'}$ is in the image. Dimensions are preserved by Proposition \ref{propcomm}(d).

\noindent (c) Extremal maps correspond to irreducible subsectors $\gamma_\alpha$ of $\gamma$ by Corollary \ref{corext}, which are mapped to the $\rho'_\alpha$, the visible sectors of $R'$ (Proposition \ref{propvisible} for $R'$). If $\delta$ is an irreducible sector of $\gen\gamma$ which is not in $\gamma$, then $\Hom(\iota,\delta\iota)\simeq\Hom(\gamma,\delta)=0$ by Lemma \ref{lemfrob}: there is no isometry $T$ to form a dilation with $\delta$.

\noindent (d) This is Theorem \ref{thmmorita}, together with the identification of the category of induced endomorphisms with the bimodules of the Q-system \cite{bischoff2015tensor}. Nothing in this proof, nor in the properties of the commutant correspondence, uses the finiteness of the number of sectors.
\end{proof}

\begin{aside}
Two remarks are in order. First, for multiplicative choices of the implementing unitaries the equivalence in (b) is strict; in general it holds up to the canonical unitaries $U_{\beta_2}\dg U_{\beta_1}\dg U_{\beta_1\beta_2}\in{\cal A}(R')$, and different choices give naturally isomorphic equivalences. Second, the theorem, like the commutant correspondence, the description of $\Sym_R$ through the finite dimensional algebras $\Hom(\mu,\rho\mu\rho)$ of Theorem \ref{thmmorita}, and all the statements on topological maps, does not require the categories to have finitely many sectors. When they do, (d) implies in addition that $\Sym_R$, $\gen{\rho'}$ and $\gen\rho$ have the same global dimension, and that their Drinfeld centers are equivalent, up to the reversal of the braiding in the case of $\gen{\rho'}$ \cite{Muger:2003}. For categories with finitely many sectors, the invariance of the global dimension and of the Drinfeld center under Morita equivalence is shown in \cite{Muger:2003,bischoff2015tensor}, and the center of the opposite category is the center with the reversed braiding.
\end{aside}

\begin{figure}[ht]
\centering
\begin{tikzpicture}[>=stealth,every node/.style={font=\small}]
\node[figface,fill=figdisfill,minimum width=3.3cm] (TL) at (0,4.6) {$\hat{\cal A}(R)\ni\textcolor{figord}{\psi_r^i}$\\[3pt] $\Sym_R=\gen\gamma$};
\node[figface,fill=figbigfill,minimum width=3.3cm] (TR) at (9.6,4.6) {${\cal A}(R)$\\[3pt] $\gen\rho$};
\node[figface,fill=figbigfill,minimum width=3.3cm] (BL) at (0,0) {${\cal A}(R')$\\[3pt] $\gen{\rho'}$};
\node[figface,fill=figdisfill,minimum width=3.3cm] (BR) at (9.6,0) {$\hat{\cal A}(R')\ni\textcolor{figdis}{\tau_\alpha^j}$\\[3pt] $\Sym_{R'}=\gen{\gamma'}$};
\draw[->,thick] (TL.east) -- node[above] {$\varepsilon_R$} node[below] {Morita duality} (TR.west);
\draw[->,thick] (BR.west) -- node[below] {$\varepsilon_{R'}$} node[above] {Morita duality} (BL.east);
\draw[<->,thick,densely dashed] (TL.south) -- node[left,align=right] {$'$\\[2pt] $\Sym_R\simeq\gen{\rho'}^{\,\opp}$} (BL.north);
\draw[<->,thick,densely dashed] (TR.south) -- node[right,align=left] {$'$\\[2pt] $\Sym_{R'}\simeq\gen{\rho}^{\,\opp}$} (BR.north);
\draw[->,thick,figord] ([xshift=-6mm]TL.south east) to[bend left=6] ([xshift=-6mm]BR.north east);
\draw[->,thick,figdis] ([xshift=6mm]BR.north west) to[bend left=6] ([xshift=6mm]TL.south west);
\node[text=figord,anchor=south west] at (5.7,2.55) {$\psi_r^{i\,\dagger}\,(\cdot)\,\psi_r^i$: maps of $R'$};
\node[text=figdis,anchor=north east] at (3.7,2.05) {$\tau_\alpha^{j\,\dagger}\,(\cdot)\,\tau_\alpha^j$: maps of $R$};
\end{tikzpicture}
\caption{The four algebras of a region $R$ and of its complement $R'$, with the categories attached to them. Horizontal arrows: the inclusions, with their conditional expectations. Dashed arrows: commutants. Coloured arrows: the maps implemented by the non-local operators of each side.}
\label{fig:square}
\end{figure}
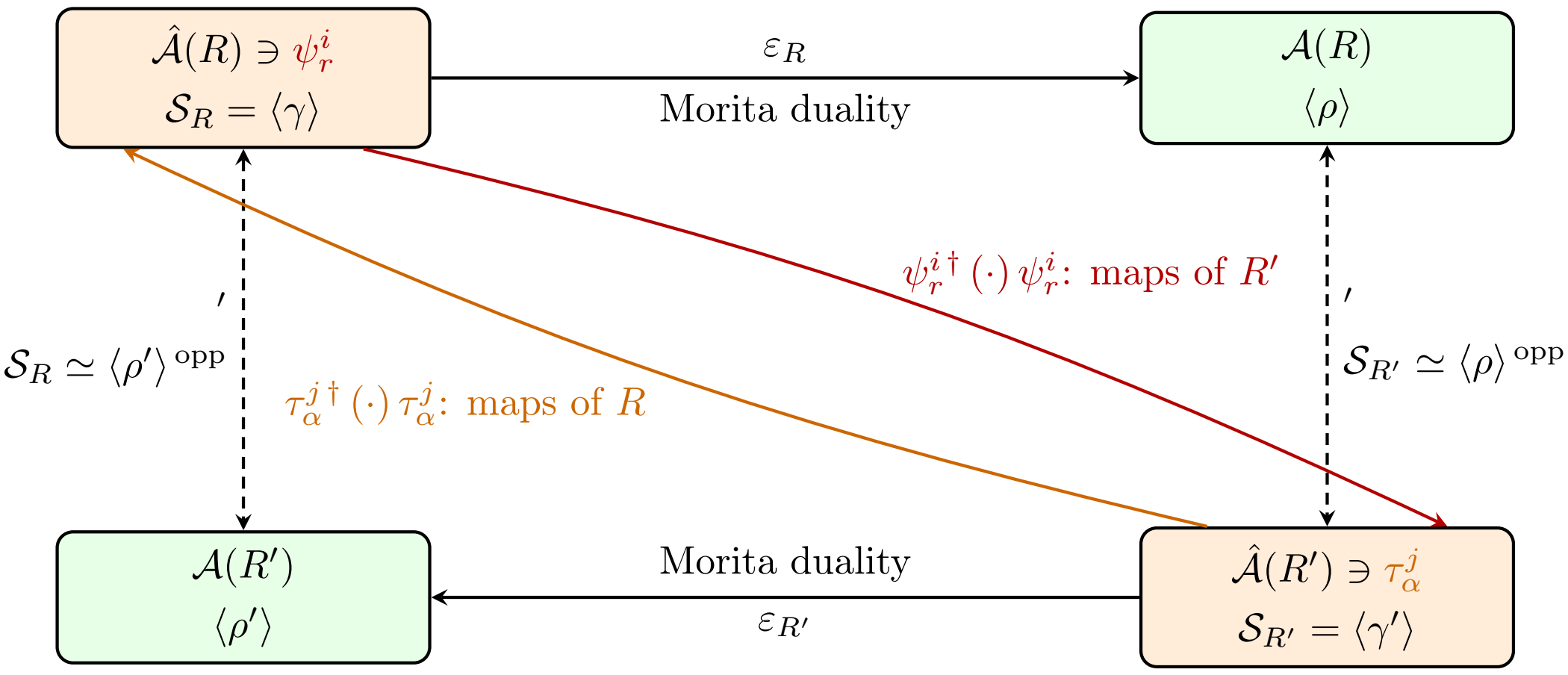

Applied to $R'$, whose complement is $R$, the theorem gives $\Sym_{R'}=\gen{\gamma'}\simeq\gen\rho^{\,\opp}$, the Morita dual of $\gen{\rho'}$. Then each HDV comes with two symmetry categories and two generalized DHR categories. They are equivalent in pairs, up to the order of the products, and the two pairs are Morita dual to each other:
\be
\Sym_R\simeq\gen{\rho'}^{\,\opp}\quad\overset{\textrm{Morita}}{\longleftrightarrow}\quad \gen\rho\simeq\Sym_{R'}^{\,\opp}\,.
\ee
The four algebras, with the categories attached to them, are shown in figure \ref{fig:square}. Each row is one inclusion, with its conditional expectation, and along it the two categories are Morita dual with respect to the Q-system. Each column relates an algebra to its commutant, and along it the symmetry category of one region is the generalized DHR category of the other with the opposite product. This is the diagram \eqref{diagram} of section \ref{SecIIcomp}, completed with the categories. The order parameters of $R$ create the generalized DHR sectors of $R$ and generate the topological maps of $R'$, under which the disorder parameters are charged. The disorder parameters create the generalized DHR sectors of $R'$ and generate the topological maps of $R$, under which the order parameters are charged. This proves the statement quoted in the introduction.

\subsection{Three different objects: the category, the OPE of the maps, and the OPE of their generators}\label{SecIVthree}

\begin{figure}[ht]
\centering
\begin{tikzpicture}[>=stealth,every node/.style={font=\small}]
\node[figface,fill=figbigfill,text width=5.2cm] (C) at (0,4.3) {\textbf{symmetry category} $\Sym_R$\\ fusion rules $N_{\alpha\beta}^\delta$, $F$ matrices\\ \emph{category data}};
\node[figface,fill=figdisfill,text width=4.9cm] (O) at (-4.5,0) {\textbf{OPE of the generators}\\ $\tau_\beta\,\tau_\alpha=\sum_\delta T'^{\,\beta\alpha}_\delta\,\tau_\delta$\\ coefficients: operators\\ (amplitudes), \emph{Q-system data}};
\node[figface,fill=figregfill,text width=4.9cm] (M) at (4.5,0) {\textbf{composition of the maps}\\ $\Phi_\alpha\circ\Phi_\beta=\sum_\delta p_{\alpha\beta}^\delta\,\Phi_\delta$\\ coefficients: probabilities};
\draw[->,very thick] (O.east) -- node[above,align=center] {$p_{\alpha\beta}^\delta=\big\Vert T'^{\,\beta\alpha}_\delta\big\Vert^2$} node[below,align=center] {Born rule\\ (Theorem \ref{thmborn})} (M.west);
\draw[->,thick] ([xshift=-1.2cm]C.south) -- ([xshift=1.0cm]O.north);
\node[anchor=east,align=right] at (-2.85,2.25) {coefficients in $\Hom(\gamma_\delta,\gamma_\alpha\gamma_\beta)$;\\ bootstrap equation with\\ the $F$ matrices of $\Sym_R$};
\draw[->,thick] ([xshift=1.0cm]C.south) -- ([xshift=-1.0cm]M.north);
\node[anchor=east,align=right] at (1.45,2.0) {support only:\\ $p_{\alpha\beta}^\delta\neq0\Rightarrow N_{\alpha\beta}^\delta\neq0$};
\draw[->,thick,densely dashed] ([xshift=1.4cm]M.north) -- node[pos=0.5] (X) {} (C.east);
\draw[very thick,figord] ([shift={(-0.13,-0.13)}]X.center) -- ([shift={(0.13,0.13)}]X.center) ([shift={(-0.13,0.13)}]X.center) -- ([shift={(0.13,-0.13)}]X.center);
\node[right,align=left] at ([xshift=0.25cm]X.center) {does not\\ determine};
\end{tikzpicture}
\caption{The three objects attached to the topological maps of a region, and their relations (section \ref{SecIVthree}, for $\gamma$ multiplicity free).}
\label{fig:three}
\end{figure}
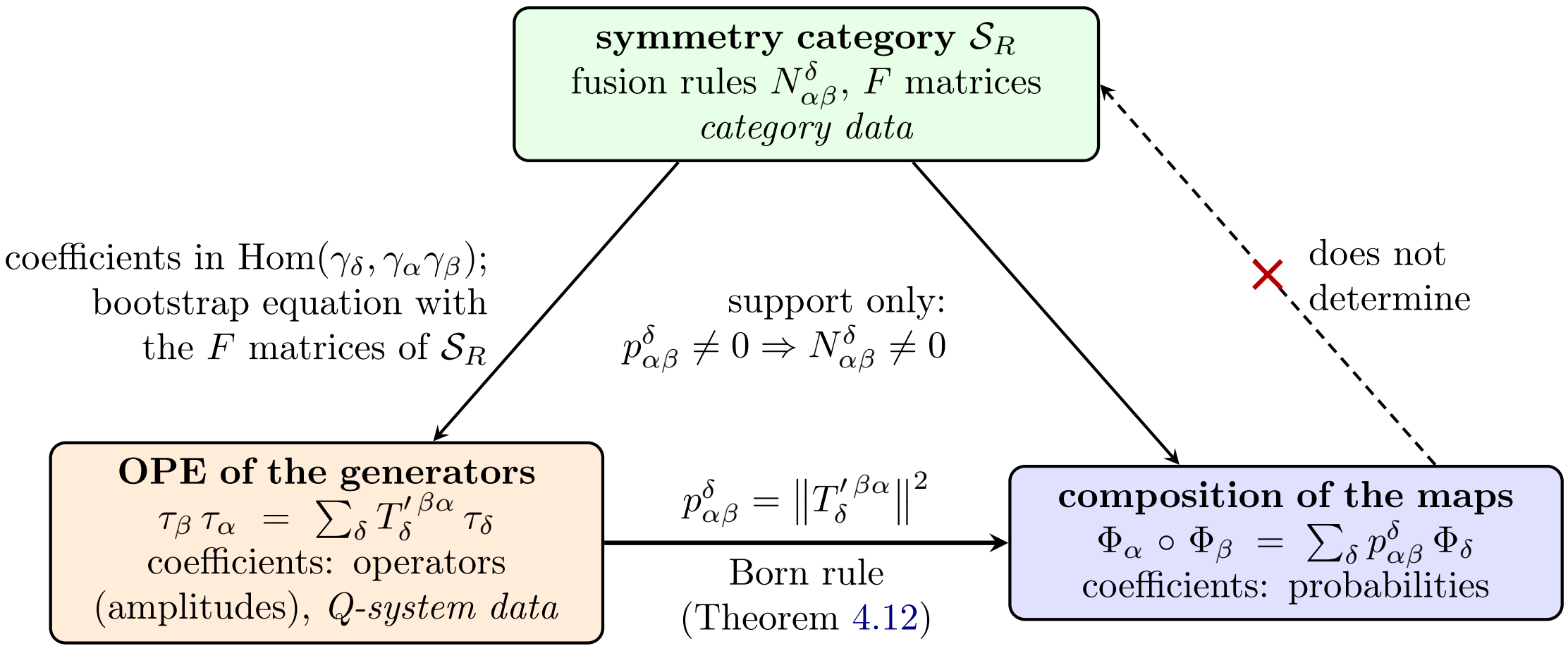

In the literature the terms symmetry category, fusion of topological operators and algebra of symmetry generators are often used interchangeably. The reasons are twofold. First, for group-like symmetries they do coincide. Second, in a Euclidean formulation the commutants, and with them the algebras of complementary regions, are difficult to see, and much of the physics of the real-time quantum problem is concealed. In the present setting it is clear that they correspond to three mathematically different objects. To describe them we assume in this subsection that $\gamma$ is multiplicity free, with extremal maps $\Phi_\alpha=T_\alpha\dg\gamma_\alpha(\cdot)T_\alpha=\tau_\alpha\dg(\cdot)\tau_\alpha$. The logic that ties them is the following. To compose two maps is to compose their dilations, or to multiply their Kraus operators. The dilation of the composed map is in general reducible, and it is decomposed into irreducible ones with an OPE, whose coefficients are intertwiners. The map only keeps the squared norms of these coefficients, which are probabilities. The three objects and their relations are summarized in figure \ref{fig:three}. The arrows of the figure are the results of this subsection: the Born rule (Theorem \ref{thmborn}), which gives the composition law from the OPE; the bootstrap equation \req{dilboot}, which ties the OPE to the $F$ matrices of the category; and the fact that the fusion rules control the support of the composition law, but not its values.

\noindent\textbf{The symmetry category.} This is $\Sym_R$, a rigid C$^*$-tensor category (a unitary fusion category when it has finitely many sectors), with fusion rules $N_{\alpha\beta}^\delta$ and $F$ matrices computed, for example, with Theorem \ref{thmmorita}. Its sectors are the irreducible dilations and the sectors appearing in their products. It is \emph{category data}.

\noindent\textbf{The OPE of the generators.} The topological maps are generated by the disorder parameters, which obey the OPE \req{OPE} of the region $R'$, $\tau_\beta\,\tau_\alpha=\sum_\delta T'^{\,\beta\alpha}_\delta\,\tau_\delta$, with coefficients in ${\cal A}(R')$. Here $T_\alpha$ are the charged isometries of the dilations, and $\cT^{\alpha\beta}_\delta$ their OPE coefficients, the analogues of $\psi_r$ and $T^{rs}_t$. Its intrinsic version in $\hat{\cal A}(R)$ is an OPE for the dilations,
\be\label{dilOPE}
\gamma_\alpha(T_\beta)\,T_\alpha=\sum_{\delta}\cT^{\alpha\beta}_\delta\;T_\delta\,,\qquad\qquad
\cT^{\alpha\beta}_\delta\equiv\sqrt{\frac{\lambda\,d_\delta}{d_\alpha\, d_\beta}}\;\gamma_\alpha(W_\beta\dg)\,W_\alpha\dg\;w\;W_\delta\,,
\ee
where the sum runs over the sectors in $\gamma$, the coefficients $\cT^{\alpha\beta}_\delta$ are intertwiners between $\gamma_\delta$ and $\gamma_\alpha\gamma_\beta$, and $\sigma(\cT^{\alpha\beta}_\delta)=T'^{\,\beta\alpha}_\delta$. The computation is the one that gave the OPE of the order parameters in section \ref{SecIIOPE}, with the roles of $v$ and $w$ exchanged: we decompose the product of two irreducible dilations. Recall that $T_\alpha=\sqrt{\lambda/d_\alpha}\,W_\alpha\dg w$. Using $\gamma_\alpha(w)\,W_\alpha\dg=W_\alpha\dg\gamma(w)$ and $\gamma(w)\,w=w\,w$,
\be
\gamma_\alpha(T_\beta)\,T_\alpha=\frac{\lambda}{\sqrt{d_\alpha d_\beta}}\;\gamma_\alpha(W_\beta\dg)\,\gamma_\alpha(w)\,W_\alpha\dg\, w=\frac{\lambda}{\sqrt{d_\alpha d_\beta}}\;\gamma_\alpha(W_\beta\dg)\,W_\alpha\dg\;w\,w\,.
\ee
Inserting $\one=\sum_\delta W_\delta W_\delta\dg$ to the left of the last $w$, and $W_\delta\dg w=\sqrt{d_\delta/\lambda}\,T_\delta$, we get \req{dilOPE}. Notice that $\gamma_\alpha(W_\beta\dg)\,W_\alpha\dg=W_\alpha\dg\times W_\beta\dg$ in the notation of \req{tensor}, so that $\cT^{\alpha\beta}_\delta=\sqrt{\lambda d_\delta/(d_\alpha d_\beta)}\;(W_\alpha\dg\times W_\beta\dg)\,w\,W_\delta$ is a matrix element of the ``coproduct'' $w\in\Hom(\gamma,\gamma^2)$, in complete analogy with \req{OPE}. The intertwining property $\cT^{\alpha\beta}_\delta\in\Hom(\gamma_\delta,\gamma_\alpha\gamma_\beta)$ is clear from its factors. For the spatial form, with $\tau_\alpha=U_{\gamma_\alpha}\dg T_\alpha$ and $U_{\gamma_\alpha\gamma_\beta}=U_{\gamma_\alpha}U_{\gamma_\beta}$, \req{dilOPE} gives $\tau_\beta\,\tau_\alpha=U_{\gamma_\beta}\dg U_{\gamma_\alpha}\dg\,\gamma_\alpha(T_\beta)\,T_\alpha=\sum_\delta\big(U_{\gamma_\alpha\gamma_\beta}\dg\,\cT^{\alpha\beta}_\delta\,U_{\gamma_\delta}\big)\,U_{\gamma_\delta}\dg T_\delta=\sum_\delta\sigma(\cT^{\alpha\beta}_\delta)\,\tau_\delta$. By the uniqueness of the coefficients this is the OPE of the disorder parameters, $\sigma(\cT^{\alpha\beta}_\delta)=T'^{\,\beta\alpha}_\delta$.

Physically, \req{dilOPE} says that the generators of the symmetry, the disorder parameters, obey an OPE of the same kind as the order parameters. When two of them are multiplied, the product decomposes into single generators, with coefficients that are operators and carry the fusion vertices of the symmetry category. It is the structure of section \ref{SecIIOPE}, now seen from the complementary region, or equivalently in terms of the dilations of the maps of $R$.

There is a suggestive way to see where this structure comes from. The conditional expectation is the average over the symmetry, and averaging twice is the same as averaging once, $\varepsilon\circ\varepsilon=\varepsilon$. At the level of the maps this is all there is. But the two sides of this equation are written with different dilations: $\varepsilon$ uses $\gamma$, while $\varepsilon\circ\varepsilon$ uses $\gamma^2$, by \req{compo}. Since both describe the same map, some operator must relate the two descriptions, and it is the vertex $w$ that opens $\gamma$ into two copies. It is essentially unique, because a dilation that contains nothing superfluous is unique up to such an operator, by the same argument as in Proposition \ref{propkraus}(b). Together with $v$, which creates $\gamma$ from the vacuum, this is the Q-system $\lbrace\gamma,v,w\rbrace$. So the structure that governs the OPE of the generators is the statement that averaging over the symmetry twice is the same as averaging once, seen at the level of the operators that implement the averaging.

\noindent\textbf{The OPE of the topological maps.} This is the composition law of the maps themselves.

\begin{theorem}[Composition is the squared OPE of the generators]\label{thmborn}
The composition of two extremal topological maps is a convex combination of extremal maps, whose weights are the squared norms of the OPE coefficients of the disorder parameters: for sectors $\alpha,\beta$ in $\gamma$,
\be\label{born}
\Phi_\alpha\circ\Phi_\beta=\sum_{\delta}p_{\alpha\beta}^\delta\;\Phi_\delta\,,\qquad\qquad p_{\alpha\beta}^\delta=\cT^{\alpha\beta\,\dagger}_\delta\,\cT^{\alpha\beta}_\delta=\big\Vert T'^{\,\beta\alpha}_\delta\big\Vert^2\,,
\ee
where the sum runs over the sectors $\delta$ in $\gamma$, $p_{\alpha\beta}^\delta\geq 0$ and $\sum_\delta p_{\alpha\beta}^\delta=1$.
\end{theorem}
\begin{proof}
In the spatial form, $\Phi_\alpha\Phi_\beta(\hat a)=\tau_\alpha\dg\tau_\beta\dg\,\hat a\,\tau_\beta\tau_\alpha$. Inserting the OPE of the disorder parameters, whose coefficients commute with $\hat a$, gives $\sum_{\delta,\delta'}\tau_\delta\dg\,\hat a\;T'^{\,\dagger}_\delta T'_{\delta'}\,\tau_{\delta'}$, and $T'^{\,\dagger}_\delta T'_{\delta'}$ intertwines $\rho'_{\delta'}$ with $\rho'_\delta$, so it vanishes for $\delta\neq\delta'$ and is a positive number for $\delta=\delta'$. The normalization is \req{pw} for $R'$.
\end{proof}

For $\gamma$ multiplicity free the composition law of the extremal maps was computed in \cite{Bischoff:2016jmy} (eq.~(1) of section 4.1, and Proposition 4.4): in the notation used there, $C_{ij}^k=(d_\gamma d_k/(d_id_j))\,\Vert(v_i^*\otimes v_j^*)\,x\,v_k\Vert^2$, which is the expression of $p_{\alpha\beta}^\delta$ that follows from \req{born} and \req{dilOPE}. Theorem \ref{thmborn} identifies these numbers with the squared norms of the OPE coefficients of the disorder parameters of $R'$.

The composition law \req{born} follows also directly in the intrinsic form: by \req{compo},
\be
\Phi_\alpha\circ\Phi_\beta=\sum_{\delta,\delta'}T_\delta\dg\;\cT^{\alpha\beta\,\dagger}_\delta\;\gamma_\alpha\gamma_\beta(\cdot)\;\cT^{\alpha\beta}_{\delta'}\;T_{\delta'}=\sum_{\delta,\delta'}T_\delta\dg\;\big(\cT^{\alpha\beta\,\dagger}_\delta\cT^{\alpha\beta}_{\delta'}\big)\;\gamma_{\delta'}(\cdot)\;T_{\delta'}\,,
\ee
and $\cT^{\alpha\beta\,\dagger}_\delta\cT^{\alpha\beta}_{\delta'}\in\Hom(\gamma_{\delta'},\gamma_\delta)$ vanishes for $\delta\neq\delta'$ and is a number for $\delta=\delta'$. The crossed terms disappear because there are no intertwiners between two different irreducible sectors, and what is left of each coefficient is its squared norm. Since $\sigma(t)\dg\sigma(t)=\sigma(t\dg t)$, the two expressions of the weights in \req{born} coincide.

This is a ``Born rule'': the OPE of the generators gives amplitudes, which are operators carrying the information of the category, and the composition of the maps only retains their squared norms, the probabilities $p_{\alpha\beta}^\delta$. The same happens for associativity. Three maps can be composed in two orders, and so can their dilations. For the dilations this gives an identity between products of OPE coefficients, which is the bootstrap equation of the symmetry category, and for the maps it gives its squared form, the associativity of the weights. The two ways of computing the dilation of $\Phi_\alpha\circ\Phi_\beta\circ\Phi_\kappa$ give the same isometry $\gamma_\alpha\gamma_\beta(T_\kappa)\,\gamma_\alpha(T_\beta)\,T_\alpha$. Expanding it with \req{dilOPE} in the two possible orders, and using $\gamma_\alpha\gamma_\beta(\hat a)\,\cT^{\alpha\beta}_\delta=\cT^{\alpha\beta}_\delta\,\gamma_\delta(\hat a)$, we obtain
\be
\sum_{\delta,\zeta}\cT^{\alpha\beta}_\delta\,\cT^{\delta\kappa}_\zeta\;T_\zeta=\sum_{\eta,\zeta}\gamma_\alpha\big(\cT^{\beta\kappa}_\eta\big)\,\cT^{\alpha\eta}_\zeta\;T_\zeta\,.
\ee
The coefficients of the $T_\zeta$ are unique: if $\sum_\zeta X_\zeta\,T_\zeta=0$ with $X_\zeta\in\Hom(\gamma_\zeta,\theta)$, with $\theta$ an endomorphism of $\hat{\cal A}$, the map of Lemma \ref{lemfrob} gives $\sum_\zeta d_\zeta^{-1/2}\,X_\zeta\,W_\zeta\dg=0$, and multiplying by $W_{\zeta'}$ we get $X_{\zeta'}=0$. Therefore
\be\label{dilboot}
\sum_{\delta}\cT^{\alpha\beta}_\delta\;\cT^{\delta\kappa}_\zeta=\sum_{\eta}\gamma_\alpha\big(\cT^{\beta\kappa}_\eta\big)\;\cT^{\alpha\eta}_\zeta\,.
\ee
This is the bootstrap equation of Theorem \ref{thmboot} for the OPE \req{dilOPE}: in bases of the spaces $\Hom(\gamma_\delta,\gamma_\alpha\gamma_\beta)$ it takes the form \req{scboot}, now with the $F$ matrices of $\Sym_R$. For fixed $\zeta$ the terms on the left hand side of \req{dilboot} with different $\delta$ are orthogonal to each other, since $\cT^{\alpha\beta\,\dagger}_\delta\cT^{\alpha\beta}_{\delta'}$ vanishes for $\delta\neq\delta'$ and equals $p_{\alpha\beta}^\delta$ for $\delta=\delta'$, and the squared norm of the sum is $\sum_\delta p_{\alpha\beta}^\delta\,p_{\delta\kappa}^\zeta$. On the right hand side, $\gamma_\alpha(\cT^{\beta\kappa\,\dagger}_\eta\cT^{\beta\kappa}_{\eta'})=\delta_{\eta\eta'}\,p_{\beta\kappa}^\eta$ gives $\sum_\eta p_{\beta\kappa}^\eta\,p_{\alpha\eta}^\zeta$. Hence, taking squared norms of both sides, one gets exactly the associativity of the composition law, $\sum_\delta p_{\alpha\beta}^\delta\, p_{\delta\kappa}^\zeta=\sum_\eta p_{\beta\kappa}^\eta\, p_{\alpha\eta}^\zeta$. The phases carried by $F$ are lost in this step. The three objects exist in the same way for $R'$: the category $\Sym_{R'}\simeq\gen\rho^{\,\opp}$, the OPE \req{OPE} of the order parameters, which are now the generators, and, when $\rho$ is multiplicity free, the composition law $\Phi'_r\circ\Phi'_s=\sum_t\Vert T^{sr}_t\Vert^2\,\Phi'_t$ of the maps $\Phi'_r=\psi_r\dg(\cdot)\,\psi_r$.

The relation between the three objects is then as follows. Since $\cT^{\alpha\beta}_\delta\in\Hom(\gamma_\delta,\gamma_\alpha\gamma_\beta)$, a non-zero weight $p_{\alpha\beta}^\delta$ requires $N_{\alpha\beta}^\delta\neq0$: \emph{the fusion rules of the symmetry category control the support of the composition law, but not its values}. The product $\gamma_\alpha\gamma_\beta$ in general contains invisible sectors, which are not in $\gamma$; they receive no weight, and their weight is redistributed among the visible ones through the OPE coefficients. One could expect that at least in the \emph{complete} case, in which every sector of $\Sym_R$ is visible, the composition law reduces to the normalized fusion rules $p_{\alpha\beta}^\delta=N_{\alpha\beta}^\delta\,d_\delta/(d_\alpha d_\beta)$, as happens for groups. This is not necessarily true. The phenomenon is a property of Q-systems, because the composition law depends only on the Q-system, and it is most easily seen in the simplest inclusion that can be built from a single charge.

\noindent\textbf{Example: the inclusion of a single charge.} Let $\mu$ be an irreducible self-conjugate endomorphism of a type III factor ${\cal N}$, generating a category without multiplicities; for instance, a DHR sector localized in a ball, as an endomorphism of the algebra of the ball, and, for simplicity, real, as are all the representations of $S_3$\footnote{A self-conjugate charge can also be pseudo-real, as the spin $1/2$ representation of $SU(2)$. Then $R_\mu=-\bar R_\mu$ in \req{Aconj}, the isometry $w$ below becomes $-\mu(\bar r)$, and nothing else changes, since the maps and the probabilities contain $w$ twice.}. Take ${\cal N}$ as the larger algebra and its image $\mu({\cal N})$ as the smaller one. This inclusion is not attached to a region, but it has all the structure of sections \ref{SecII} to \ref{SecIV}, with a vector cyclic and separating for both algebras in the role of the vacuum, and everything in it can be written in terms of the fusion of the charge $\mu$ with itself. The index is $\lambda=d_\mu^2$, and the canonical endomorphism is $\gamma=\mu^2$: the larger algebra is pushed into the smaller one by applying the charge twice, and the dual canonical endomorphism is again $\mu^2$, now seen inside $\mu({\cal N})$, $\rho(\mu(n))=\mu(\mu^2(n))$. Let $\bar r\in\Hom(\id,\mu^2)$ be the isometry that creates a pair of charges $\mu$ from the vacuum, $\bar r=d_\mu^{-1/2}\bar R_\mu$ in the notation of section \ref{SecIVext}; since $\mu$ is real we can take $R_\mu=\bar R_\mu$ in \req{Aconj}. The two isometries of the Q-system are then $v=\bar r$, which creates the pair, and $w=\mu(\bar r)$, which creates a second pair next to a charge $\mu$ \cite{bischoff2015tensor}. The relation $w\dg v=\lambda^{-1/2}$ of \req{Qsystem} is the conjugate equation \req{Aconj}, $\bar R_\mu\dg\,\mu(\bar R_\mu)=\one$, divided by $d_\mu$. The inclusion map is here $\mu$ itself, so the defining relation $\psi\in\Hom(\iota,\iota\rho_r)$ of the order parameters reads $\psi\,\mu(n)=\mu(\rho_r(n))\,\psi$, that is, $\psi\in\Hom(\mu,\mu\rho_r)$: the order parameters are the fusion vertices in which the charge $\mu$ emits a charge $\rho_r$, one for each sector $\rho_r$ contained in $\mu^2$. Here $\rho_r$ is an endomorphism of ${\cal N}$; as a sector of the smaller algebra it acts as $\mu(n)\mapsto\mu(\rho_r(n))$, which in general differs from $\rho_r(\mu(n))$, an operator that need not lie in $\mu({\cal N})$. Thus $\gamma$ and $\rho$, both equal to $\mu^2$, have the same sectors, seen on ${\cal N}$ and on $\mu({\cal N})$ respectively. Explicitly, \req{chargephi} gives $\psi_r=(d_\mu/\sqrt{d_r})\,\mu(W_r)\dg\,\bar r$, where $W_r\in\Hom(\rho_r,\mu^2)$ is the isometry that selects $\rho_r$ in $\mu^2$, so that $\omega_r=\mu(W_r)$ selects it in $\rho$: a pair of charges is created next to the charge $\mu$, and the member of the pair adjacent to $\mu$ fuses with it into $\rho_r$.

The sectors $\gamma_\alpha$ of $\gamma=\mu^2$ are the fusion channels $\alpha$ of two charges $\mu$, selected by the isometries $W_\alpha=e^{\mu\mu}_\alpha$ of section \ref{SecIIIF}, with $W_0=\bar r$ for the identity channel. By Corollary \ref{corext} each channel gives an extremal topological map, which in this case reads
\be\label{Phisingle}
\Phi_\alpha(n)=\frac{d_\mu^2}{d_\alpha}\;\mu(\bar r)\dg\,P_\alpha\,\mu^2(n)\,\mu(\bar r)\,,\qquad\qquad P_\alpha=W_\alpha W_\alpha\dg\,.
\ee
Read from right to left: a pair of charges is created, the operator is acted on by the two charges $\mu^2$, these are projected onto their fusion channel $\alpha$, and the pair is annihilated. For the identity channel, $P_0=\bar r\,\bar r\dg$, the map is the identity, and the average of the $\Phi_\alpha$ with the weights $d_\alpha/\lambda$ is the conditional expectation $\varepsilon(n)=\mu\big(\bar r\dg\mu(n)\,\bar r\big)$ onto $\mu({\cal N})$. The Kraus operators of these maps, the disorder parameters, are the operators \req{tau} of the commutant $\mu({\cal N})'$, which plays here the role of $\hat{\cal A}(R')$. Composing two such maps, $\Phi_\alpha\circ\Phi_\beta$, means creating two pairs, projected onto the channels $\alpha$ and $\beta$, and the natural question is with which probability the result ends in the channel $\delta$. Since $\mu^2$ is multiplicity free, $\Hom(\gamma,\gamma)$ is commutative, and by the Born rule of Theorem \ref{thmborn} this probability is the squared norm of the OPE coefficient \req{dilOPE}, that is, of the component of the fusion vertex $w=\mu(\bar r)$ between the channels. To compute it we have to change the order in which the charges are fused, which is what the $F$ matrices do. We use the bases and the $F$ matrices of section \ref{SecIIIF} for the category generated by $\mu$, with labels $\alpha,\beta,\delta$ for the sectors in $\mu^2$ and $0$ for the identity, so that $W_\alpha=e^{\mu\mu}_\alpha$ and $\bar r=e^{\mu\mu}_0$ up to a phase. A first $F$ matrix rewrites the pair created by $\bar r$ in the other order of fusion: for $r=s=t=u=\mu$ and $p=0$, \req{Fdef} gives $e^{\mu\mu}_0=\sum_\beta[F^{\mu\mu\mu}_\mu]_{0\beta}\,\mu(e^{\mu\mu}_\beta)\,e^{\mu \beta}_\mu$. Applying $\mu$, multiplying by $e^{\mu\mu}_\delta$ and recoupling with a second $F$ matrix, we find
\be
\mu(\bar r)\,W_\delta=\sum_\beta\big[F^{\mu\mu\mu}_\mu\big]_{0\beta}\;\mu^2(e^{\mu\mu}_\beta)\;\mu(e^{\mu \beta}_\mu)\,e^{\mu\mu}_\delta=\sum_{\alpha,\beta}\big[F^{\mu\mu\mu}_\mu\big]_{0\beta}\;\overline{\big[F^{\mu\mu \beta}_\delta\big]_{\alpha\mu}}\;\mu^2(e^{\mu\mu}_\beta)\,e^{\mu\mu}_\alpha\;e^{\alpha\beta}_\delta\,,
\ee
where in the second step we used \req{Fdef} for $(r,s,t,u)=(\mu,\mu,\beta,\delta)$ and the unitarity of $F$. Since $\mu^2(e^{\mu\mu}_\beta)\,e^{\mu\mu}_\alpha=W_\alpha\times W_\beta$, the amplitude is
\be
(W_\alpha\dg\times W_\beta\dg)\,\mu(\bar r)\,W_\delta=\big[F^{\mu\mu\mu}_\mu\big]_{0\beta}\;\overline{\big[F^{\mu\mu \beta}_\delta\big]_{\alpha\mu}}\;e^{\alpha\beta}_\delta\,.
\ee
The modulus of the first factor is fixed by the dimensions. Projecting the expansion of $\bar r$ above onto the channel $\beta$ gives $\mu(e^{\mu\mu}_\beta e^{\mu\mu\,\dagger}_\beta)\,\bar r=[F^{\mu\mu\mu}_\mu]_{0\beta}\,\mu(e^{\mu\mu}_\beta)\,e^{\mu\beta}_\mu$, and since $\mu(e^{\mu\mu}_\beta)$ and $e^{\mu\beta}_\mu$, the only vertex in the one dimensional space $\Hom(\mu,\mu\beta)$, are isometries,
\be
\big|[F^{\mu\mu\mu}_\mu]_{0\beta}\big|^2=\bar r\dg\,\mu\big(e^{\mu\mu}_\beta e^{\mu\mu\,\dagger}_\beta\big)\,\bar r\,.
\ee
The right hand side has a direct meaning: a pair of charges is created next to a charge $\mu$, the charge and the adjacent member of the pair are projected onto the channel $\beta$, and the pair is annihilated. It is the probability of finding the charge and its new neighbour in the channel $\beta$. The map $\bar r\dg\mu(\cdot)\,\bar r$ is the standard left inverse of $\mu$, since $\bar r\dg\mu(\mu(n))\,\bar r=n$, and on $\Hom(\mu^2,\mu^2)$ it is the trace of the category divided by $d_\mu^2$ \cite{bischoff2015tensor}. The trace of the projection onto $\beta$ is $d_\beta$, so $|[F^{\mu\mu\mu}_\mu]_{0\beta}|^2=d_\beta/d_\mu^2$. The probability of each channel is its dimension divided by that of the two charges, and these probabilities add up to one because $\sum_\beta d_\beta=d_\mu^2$. For a group this is the statement that a state of a charge, together with one member of a singlet pair, lies in the representation $\beta$ with probability $\dim\beta/(\dim\mu)^2$. Inserting the amplitude in \req{dilOPE} and \req{born} we get $p_{\alpha\beta}^\delta=(\lambda\,d_\delta/(d_\alpha d_\beta))\,(d_\beta/d_\mu^2)\,|[F^{\mu\mu \beta}_\delta]_{\alpha\mu}|^2$, and with $\lambda=d_\mu^2$ we arrive at the composition law
\be\label{CF}
p_{\alpha\beta}^\delta=\frac{d_\delta}{d_\alpha}\;\Big|\big[F^{\mu\mu\beta}_\delta\big]_{\alpha\mu}\Big|^2\,,
\ee
for sectors $\alpha,\beta,\delta$ in $\mu^2$. The phases of the two $F$ matrices drop out, and only the modulus of the second one remains.

When all sectors of $\gen{\mu^2}$ appear in $\mu^2$ the inclusion is complete, and \req{CF} coincides with the normalized fusion rules only if $|[F^{\mu\mu\beta}_\delta]_{\alpha\mu}|^2=N_{\alpha\beta}^\delta/d_\beta$, which is not a general property of $F$ matrices. It fails in simple scenarios. For example, let $\mu=\mathbf{2}$ be the two dimensional irreducible representation of the permutation group $S_3$, realized as an endomorphism. Then $\mu^2=\mathbf{1}\oplus{\rm sgn}\oplus\mathbf{2}$ contains all the sectors, but $[F^{\mathbf{222}}_{\mathbf{2}}]_{\mathbf{22}}=0$, so that $\Phi_{\mathbf{2}}\circ\Phi_{\mathbf{2}}=\frac12\,\Phi_{\mathbf{1}}+\frac12\,\Phi_{\rm sgn}$ has no $\Phi_{\mathbf{2}}$ component, although $\mathbf{2}$ is contained in $\mathbf{2}\otimes\mathbf{2}$. Hence, even when every sector is visible, the composition law is not determined by the fusion rules but by the Q-system.

Coming back to the general discussion, it is natural to rescale the maps, as it is usually done for topological defect lines \cite{Chang:2018iay}, and to ask whether the composition law then becomes a fusion rule. With $L_\alpha\equiv d_\alpha\,\Phi_\alpha$ we get $L_\alpha L_\beta=\sum_\delta n_{\alpha\beta}^\delta\,L_\delta$ with $n_{\alpha\beta}^\delta=(d_\alpha d_\beta/d_\delta)\,p_{\alpha\beta}^\delta\geq 0$, dimensions are conserved, $\sum_\delta n_{\alpha\beta}^\delta\,d_\delta=d_\alpha d_\beta$, and $\varepsilon=\lambda^{-1}\sum_\alpha L_\alpha$; these properties follow from $\sum_\delta p_{\alpha\beta}^\delta=1$ and \req{haar}. Whether such coefficients are integers, and which fusion rules they are, depends on the inclusion and on the normalization, and is left for future work. For the Longo-Rehren (diagonal) inclusions of a modular category ${\cal C}$ the sectors of $\gamma$ are labelled by those of ${\cal C}$ and have dimension $d_\alpha=d_i^2$. The rescaling by $\sqrt{d_\alpha}=d_i$, which is the normalization of the Verlinde lines, gives exactly the integer fusion rules of ${\cal C}$ (\cite{Bischoff:2016jmy}, Example 4.12; \cite{Chang:2018iay}), while with the rescaling by $d_\alpha$ the coefficients are $N_{ij}^k\,d_id_j/d_k$, which are not integers in general. In example (B), on the contrary, the rescaling by $d_\alpha$ gives the integer structure constants of the class algebra of the group, which are not the fusion rules of $\Sym_R$. Neither normalization works in general. For local extensions of completely rational nets the general structure is the one found in \cite{Bischoff:2016jmy} (Theorem 5.16; the double cosets are Definition 2.15 and Proposition 2.16 there): the hypergroup is a double coset of the hypergroups of two fusion categories, a representation that, as remarked there after the theorem, is far from unique. Relatedly, the composition law does not determine the symmetry category. What determines the category are the dilations, namely the generators with their OPE, as explained above.

\noindent\textbf{Comment on symmetric sectors.} Because it keeps track of the algebras of the regions and of their commutants, the present framework is well suited to questions in which these play a role, and that can be delicate in other formulations. An interesting recent example is \cite{Shao:2025mfj}, which studies the symmetric sector of a theory with a non-invertible symmetry, as part of an effort to formulate non-invertible symmetries in relativistic quantum field theory and to relate them to violations of Haag duality. There it is argued that the charges of a non-invertible symmetry cannot add up to zero, so that the symmetric sector of a diagonal rational theory contains no symmetric pair of charged local operators unless the symmetry has invertible elements. The present framework leads to a different conclusion, which we describe briefly. Following the previous discussion and in the normalization just introduced, the projection onto the symmetric sector is a combination of the lines $P=\lambda^{-1}\sum_a d_a L_a$. With the lines normalized as the Verlinde lines, $L_a=d_a\Phi_a$, where $d_a^2$ is the dimension of the sector of $\gamma$ labelled by $a$, $P$ is the same combination of the lines as the conditional expectation $\varepsilon=\sum_a(d_a^2/\lambda)\,\Phi_a$ of \req{haar}. For every sector $a$, invertible or not, consider a pair formed by a field $\phi_a(x)$ of the sector $a$ in one interval and a field $\phi_{a^*}(y)$ of the conjugate sector $a^*$ in the other. Its compression $P\,\phi_a(x)\,\phi_{a^*}(y)\,P$ commutes with all the lines and is not zero, because $a\times a^*$ contains the identity: the pair is not neutral, but its neutral part is. In fact, using the bimodule property, one can easily check this operator intertwines the identity sector of the neutral part with the sector $a\times a^*$. Taking these operators into account, one reaches conclusions different from those of \cite{Shao:2025mfj}. Additivity fails for two intervals whenever there is a non-trivial sector, as for the Fibonacci symmetry. The operators found there to violate Haag duality do not commute with the projected pairs of the sectors with which they link non-trivially, which exist by modularity: for the Ising model, $P\sigma\sigma P$ plays the role that the pair of spins plays for the $\mathbb{Z}_2$-even sector. The symmetric sector is the vacuum representation of the net of chiral observables, and its two-interval inclusion has index $\lambda=\sum_a d_a^2$ \cite{Kawahigashi:1999jz}, whether the lines are invertible or not. So no difference between invertible and non-invertible arises from this angle.

\subsection{When is there a hypergroup?}\label{SecIVhyper}

By Corollary \ref{corcomm} the extremal topological maps of $R$ form a hypergroup in the sense of \cite{Bischoff:2016jmy} (Definition 2.3) and \cite{Bischoff:2020iac} (Definition 3.2) if and only if $\gamma$ is multiplicity free. HDV inclusions with multiplicities do occur. In example (A) with $G$ non-abelian, seen from the complement $B'$ of the ball, the algebra of self-intertwiners of the canonical endomorphism is the group algebra of $G$, and the sector associated with a representation of dimension $d_r$ has multiplicity $d_r$. With multiplicities, the argument of Theorem \ref{thmborn} gives $\Phi_\alpha\circ\Phi_\beta=\sum_{\delta,k,k'}(T'^{\,\dagger}_{\delta,k}T'_{\delta,k'})\,\tau_\delta^{k\,\dagger}(\cdot)\,\tau_\delta^{k'}$, which involves the non-positive maps with $k\neq k'$: there is no preferred discrete family of extremal maps. What a HDV always produces is the pair of dual categories of Theorem \ref{thmcentral}, with their Q-systems, from which the topological maps and their composition follow in all cases. The possible situations are organized in the road map of section \ref{SecVI}.

\section{The net origin of ``topological''}\label{SecV}

Up to this point everything referred to a single region $R$ and its complement. The defining feature of a symmetry in the modern approach is, however, a statement about many regions: the operator implementing the symmetry can be deformed without changing its action, as long as it does not cross charged operators \cite{Gaiotto:2014kfa}. In this section we show that the maps of section \ref{SecIV} have exactly this property, and that the property is equivalent to a simple and natural condition on the net, the transportability of the non-local operators introduced in \cite{Casini:2025lfn}. This justifies the name topological maps, and it shows where the topological character of symmetries is encoded in the net of algebras.

\subsection{Transportability and the restriction map}\label{SecVres}

Let $R_1\subset R_2$ be two regions and call $D$ the interior of $R_2- R_1$, which is also the interior of $R_1'-R_2'$. We assume that the HDV inclusions of $R_1$ and $R_2$ have finite index. Strong additivity gives ${\cal A}(R_2)={\cal A}(R_1)\vee{\cal A}(D)$ and ${\cal A}(R_1')={\cal A}(R_2')\vee{\cal A}(D)$, and taking commutants,
\be\label{relcomm}
\hat{\cal A}(R_1)=\hat{\cal A}(R_2)\cap({\cal A}(D))'\,,\qquad\qquad \hat{\cal A}(R_2')=\hat{\cal A}(R_1')\cap({\cal A}(D))'\,.
\ee
Therefore the non-local operators of the smaller region $R_1$ are also operators of the maximal algebra of $R_2$. They may be non-local operators of $R_2$, or they may become additive in the larger region, as it happens when $R_2$ fills a hole of $R_1$. The question is whether there are non-local operators of $R_2$ that cannot be obtained from the ones of $R_1$.

\begin{defi}[\cite{Casini:2025lfn}]\label{deftransp}
The regions $R_1\subset R_2$ are \emph{transportable} if
\be\label{transp}
\hat{\cal A}(R_2)=\hat{\cal A}(R_1)\vee{\cal A}(D)\,,\qquad\qquad \hat{\cal A}(R_1')=\hat{\cal A}(R_2')\vee{\cal A}(D)\,.
\ee
\end{defi}

In words, the non-local operators of $R_2$ can be chosen among the non-local operators of $R_1$, and the non-local operators of $R_1'$ among those of $R_2'$: the order and disorder parameters can be transported from one region to the other. The assumption of \emph{topological transportability} of \cite{Casini:2025lfn} is that this holds whenever $D$ is a topological ball and $R_1$, $R_2$ have the same topology. It was shown there (Proposition 1 of \cite{Casini:2025lfn}) that, with the assumptions of section \ref{SecII}, transportability is equivalent to the statement that the conditional expectation $\varepsilon_{R_2}$ extends $\varepsilon_{R_1}$ and $\varepsilon_{R_1'}$ extends $\varepsilon_{R_2'}$, and also to the statement that a canonical endomorphism $\gamma_{R_1}$ extends to a canonical endomorphism $\gamma_{R_2}$ which is the identity on the relative commutant $(\hat{\cal A}(R_1))'\cap{\cal A}(R_2)$, in particular on ${\cal A}(D)$. In that case the isometries $v$ and $w$ are the same for the two regions, namely the full Q-system is transported. This generalizes to arbitrary regions the standard nets of subfactors of \cite{Longo:1994xe}.

The connection with the topological maps is through a natural operation that only requires strong additivity.

\begin{lemma}[Restriction]\label{lemres}
Every topological map $\Phi$ of $R_2$ maps $\hat{\cal A}(R_1)$ into itself, and its restriction ${\rm res}(\Phi)\equiv\Phi|_{\hat{\cal A}(R_1)}$ is a topological map of $R_1$. The restriction is compatible with convex combinations and with composition, ${\rm res}(\Phi\circ\Phi')={\rm res}(\Phi)\circ{\rm res}(\Phi')$.
\end{lemma}
\begin{proof}
$\Phi$ fixes ${\cal A}(R_2)$ pointwise, and in particular ${\cal A}(D)\subset{\cal A}(R_2)$, so it is a bimodule map for ${\cal A}(D)\subset\hat{\cal A}(R_2)$. If $\hat a\in\hat{\cal A}(R_1)$ then $\hat a$ commutes with ${\cal A}(D)$ by \req{relcomm}, and $\Phi(\hat a)\,a=\Phi(\hat a\, a)=\Phi(a\,\hat a)=a\,\Phi(\hat a)$ for $a\in{\cal A}(D)$. Hence $\Phi(\hat a)\in\hat{\cal A}(R_2)\cap({\cal A}(D))'=\hat{\cal A}(R_1)$. The restriction is ucp, and it fixes ${\cal A}(R_1)\subset{\cal A}(R_2)$ pointwise, so it is a bimodule map for ${\cal A}(R_1)\subset\hat{\cal A}(R_1)$, that is, a topological map of $R_1$. Since all topological maps of $R_2$ map $\hat{\cal A}(R_1)$ into itself, restriction commutes with convex combinations and with composition.
\end{proof}

In the spatial form \req{spatial} the lemma is even more transparent: a Kraus operator $\tau\in\hat{\cal A}(R_2')$ of $\Phi$ belongs to $\hat{\cal A}(R_1')$, so the same operator implements the restricted map. \emph{The operators of $R_2'$ that implement the topological maps of $R_2$ also implement the restricted maps of $R_1$}. Since $R_2'\subset R_1'$, the lemma applies in the same way to the complements: there is a restriction map ${\rm res}'$ from the topological maps of $R_1'$ to the ones of $R_2'$, and the operators of $R_1$ that implement the maps of $R_1'$ also implement the restricted maps of $R_2'$.

\subsection{Topological maps are topological}\label{SecVtop}

\begin{theorem}\label{thmtransp}
For transportable regions the restriction identifies the topological maps of the two regions, with all their structures. Precisely, if $R_1\subset R_2$ are transportable:

\noindent (a) The restriction is an affine bijection between the topological maps of $R_2$ and those of $R_1$, compatible with composition. It maps $\varepsilon_{R_2}$ to $\varepsilon_{R_1}$ and extremal maps to extremal maps.

\noindent (b) $\Hom(\gamma_{R_1},\gamma_{R_1})=\Hom(\gamma_{R_2},\gamma_{R_2})$, and the map $\Phi_h$ of $R_2$ restricts to the map $\Phi_h$ of $R_1$: the Fourier parameter $h$ of a topological map is independent of the region.

\noindent (c) The Kraus operators of the topological maps of $R_1$ can be chosen in $\hat{\cal A}(R_2')$.

\noindent (d) Every dilation $(\beta_1,T)$ of a map of $R_1$ extends to a dilation $(\beta_2,T)$ of the corresponding map of $R_2$, with $\beta_2$ an extension of $\beta_1$ acting trivially on ${\cal A}(D)$, and $\beta_1\mapsto\beta_2$ is an equivalence $\Sym_{R_1}\simeq\Sym_{R_2}$ of the canonical symmetry categories.
\end{theorem}

The idea of the proof is simple. A topological map of $R_2$ is determined by its values on $\hat{\cal A}(R_1)$ because it acts trivially on ${\cal A}(D)$ and, by transportability, these two algebras generate $\hat{\cal A}(R_2)$; this gives injectivity. In the other direction, the extension of the canonical endomorphism allows us to use the same formula $w\dg\gamma(\cdot)\,h\,w$ in the two regions.

\begin{proof}
We write ${\cal A}_i={\cal A}(R_i)$, $\hat{\cal A}_i=\hat{\cal A}(R_i)$, $\gamma_i=\gamma_{R_i}$, and $\Phi^{(i)}_h$ for the maps of Theorem \ref{thmfourier} in the region $R_i$.

\noindent\emph{Injectivity.} If two topological maps $\Phi,\Phi'$ of $R_2$ have the same restriction, then $\Phi(\hat a\,a)=\Phi(\hat a)\,a=\Phi'(\hat a\,a)$ for $\hat a\in\hat{\cal A}_1$ and $a\in{\cal A}(D)$. The algebra generated by $\hat{\cal A}_1$ and ${\cal A}(D)$ is weakly dense in $\hat{\cal A}_2$ by transportability, and the maps are normal, so $\Phi=\Phi'$. The same argument applies to bimodule maps which are not positive.

\noindent\emph{Extension of the Q-system.} By \cite{Casini:2025lfn}, $\gamma_2$ can be chosen to extend $\gamma_1$ and to be the identity on $\hat{\cal A}_1'\cap{\cal A}_2$, which contains ${\cal A}(D)$ by \req{relcomm}, and the isometries $v$ and $w$ are the same for the two regions. Then $\gamma_2(\hat{\cal A}_2)=\gamma_1(\hat{\cal A}_1)\vee{\cal A}(D)$.

\noindent\emph{Intertwiners.} Let $t\in\Hom(\gamma_2^{\,n},\gamma_2^{\,m})$. Since $\gamma_2$ acts trivially on ${\cal A}(D)$, $t$ commutes with ${\cal A}(D)$, and then $t\in\hat{\cal A}_2\cap({\cal A}(D))'=\hat{\cal A}_1$ by \req{relcomm}. Restricting the intertwining relation to $\hat{\cal A}_1$ we get $t\in\Hom(\gamma_1^{\,n},\gamma_1^{\,m})$. Conversely, an element $t$ of $\Hom(\gamma_1^{\,n},\gamma_1^{\,m})\subset\hat{\cal A}_1$ commutes with ${\cal A}(D)$, so that $t\,\gamma_2^{\,n}(\hat a)=\gamma_2^{\,m}(\hat a)\,t$ holds for $\hat a\in\hat{\cal A}_1$ and for $\hat a\in{\cal A}(D)$, and then on $\hat{\cal A}_2$ by transportability and normality. Therefore $\Hom(\gamma_2^{\,n},\gamma_2^{\,m})=\Hom(\gamma_1^{\,n},\gamma_1^{\,m})$. For $n=m=1$ this is the first statement in (b), and for $\hat a\in\hat{\cal A}_1$ we have $\Phi^{(2)}_h(\hat a)=w\dg\gamma_2(\hat a)\,h\,w=w\dg\gamma_1(\hat a)\,h\,w=\Phi^{(1)}_h(\hat a)$, which is the second.

\noindent\emph{(a).} Every topological map of $R_1$ is of the form $\Phi^{(1)}_h$ with $h\geq 0$ and $\phi(h)=1$, and it is the restriction of $\Phi^{(2)}_h$, which is a topological map of $R_2$ by (b) and Theorem \ref{thmfourier}. Hence the restriction is onto. It is evidently affine and compatible with composition (Lemma \ref{lemres}), and an affine bijection maps extremal points into extremal points. Finally $\varepsilon_{R_i}=\Phi^{(i)}_\one$.

\noindent\emph{(c).} A Kraus operator in $\hat{\cal A}(R_2')$ of the map of $R_2$ that restricts to a given map of $R_1$ is a Kraus operator of the latter, by the remark after Lemma \ref{lemres}.

\noindent\emph{(d).} Every sector of $\gen{\gamma_1}$ is of the form $\beta_1=W\dg\gamma_1^{\,n}(\cdot)\,W$ (or a direct sum of such terms), with $W\in\hat{\cal A}_1$ an isometry and $WW\dg\in\Hom(\gamma_1^{\,n},\gamma_1^{\,n})=\Hom(\gamma_2^{\,n},\gamma_2^{\,n})$. Then $\beta_2\equiv W\dg\gamma_2^{\,n}(\cdot)\,W$ is an endomorphism of $\hat{\cal A}_2$ that extends $\beta_1$ and acts trivially on ${\cal A}(D)$, because $W$ commutes with ${\cal A}(D)$; every sector of $\gen{\gamma_2}$ arises in this way; and the intertwiners between two such endomorphisms are the same operators for the two regions, since $t\in\Hom(\beta_2,\beta_2')$ if and only if $W'\,t\,W\dg\in\Hom(\gamma_2^{\,n},\gamma_2^{\,n'})$. The product is preserved: $\beta_2\beta_2'$ extends $\beta_1\beta_1'$ and acts trivially on ${\cal A}(D)$, and $t\times t'=t\,\beta_2(t')=t\,\beta_1(t')$ for $t'\in\hat{\cal A}_1$. If $T\in\hat{\cal A}_1$ satisfies $T\,a=\beta_1(a)\,T$ for $a\in{\cal A}_1$, then also $T\,a=a\,T=\beta_2(a)\,T$ for $a\in{\cal A}(D)$, and by strong additivity $T\,a=\beta_2(a)\,T$ for all $a\in{\cal A}_2$. Hence $(\beta_2,T)$ is a dilation of a topological map of $R_2$, which restricts to $T\dg\beta_1(\cdot)\,T$.
\end{proof}

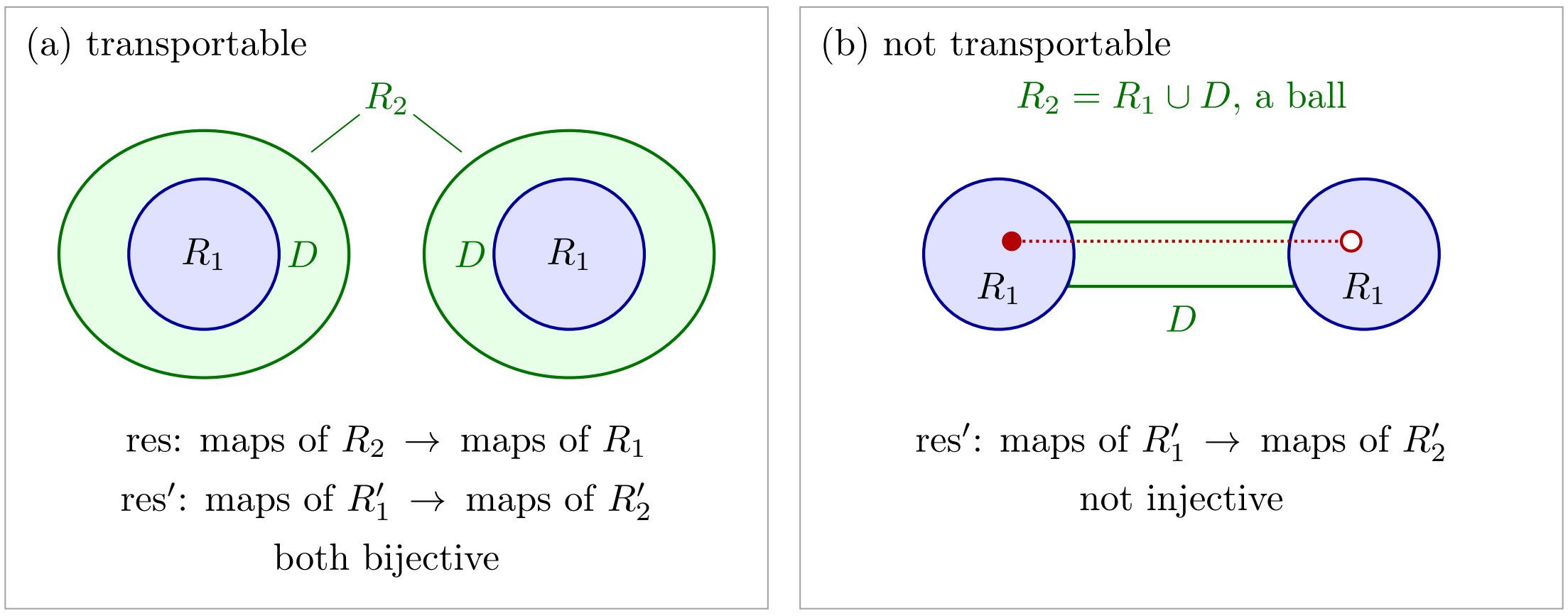
\begin{figure}[ht]
\centering
\begin{tikzpicture}[>=stealth,every node/.style={font=\small}]
\begin{scope}
\draw[figframe] (-0.35,-3.3) rectangle (6.75,2.3);
\node[anchor=north west] at (-0.3,2.25) {(a) transportable};
\draw[figbig] (1.5,0) ellipse (1.35 and 1.15);
\draw[figbig] (4.9,0) ellipse (1.35 and 1.15);
\draw[figball] (1.5,0) circle (0.7);
\draw[figball] (4.9,0) circle (0.7);
\node at (1.5,0) {$R_1$};
\node at (4.9,0) {$R_1$};
\node[text=figbig] at (2.42,0) {$D$};
\node[text=figbig] at (3.98,0) {$D$};
\node[text=figbig] at (3.2,1.45) {$R_2$};
\draw[figbig,thin] (2.95,1.3) -- (2.5,0.95);
\draw[figbig,thin] (3.45,1.3) -- (3.9,0.95);
\node at (3.2,-1.75) {${\rm res}$: maps of $R_2\,\to\,$ maps of $R_1$};
\node at (3.2,-2.3) {${\rm res}'$: maps of $R_1'\,\to\,$ maps of $R_2'$};
\node at (3.2,-2.85) {both bijective};
\end{scope}
\begin{scope}[xshift=7.4cm]
\draw[figframe] (-0.35,-3.3) rectangle (6.75,2.3);
\node[anchor=north west] at (-0.3,2.25) {(b) not transportable};
\draw[figbig] (2.15,-0.3) rectangle (4.25,0.3);
\draw[figball] (1.5,0) circle (0.7);
\draw[figball] (4.9,0) circle (0.7);
\node at (1.5,-0.32) {$R_1$};
\node at (4.9,-0.32) {$R_1$};
\node[text=figbig] at (3.2,-0.6) {$D$};
\draw[figord,thick,densely dotted] (1.72,0.12) -- (4.68,0.12);
\fill[figord] (1.62,0.12) circle (2.6pt);
\draw[figord,thick,fill=white] (4.78,0.12) circle (2.6pt);
\node[text=figbig] at (3.2,1.45) {$R_2=R_1\cup D$, a ball};
\node at (3.2,-1.75) {${\rm res}'$: maps of $R_1'\,\to\,$ maps of $R_2'$};
\node at (3.2,-2.3) {not injective};
\end{scope}
\end{tikzpicture}
\caption{Transportability and the restriction maps, for regions $R_1\subset R_2$ with $D$ the interior of $R_2-R_1$. (a) The same topology: transportable regions. (b) Two balls joined by a tube: the regions are not transportable.}
\label{fig:transp}
\end{figure}

The equivalence in (d) is the identity on the arrows and preserves the products strictly. Since the two conditions in \req{transp} are exchanged when $R_1\subset R_2$ is replaced by $R_2'\subset R_1'$, the theorem holds as well for the complements, with ${\rm res}'$: the topological maps of $R_1'$ and $R_2'$, generated by the order parameters, are identified in the same way. The theorem, and the failure of transportability discussed in section \ref{SecVconv}, are illustrated in figure \ref{fig:transp}. In panel (a) the larger region has the topology of the smaller one, two balls inside two larger balls, and both restriction maps are bijective. In panel (b) the two balls are joined by a tube, and the larger region is a single ball. If this ball has no HDV, the charge-anticharge pair of $R_1$ is an additive operator of $R_2$. All the maps of $R_1'$ that such pairs implement restrict to the identity map of $R_2'$, so the restriction ${\rm res}'$ is not injective, and by Theorem \ref{thmconv} below the regions are not transportable.

Under topological transportability, the theorem says that all the structures discussed in section \ref{SecIV} depend only on the topology of the region. Deforming the region identifies the topological maps, their composition law, their dilations with their OPE, and the symmetry category. Since the Q-system is shared, the same holds for the generalized DHR sectors and the order parameters \cite{Casini:2025lfn}. Furthermore, by (c) the non-local operators of the complement that implement a given map can be deformed freely inside the complement, as long as the topology does not change. For example, a map of $R_1$ is implemented by non-local operators localized in $R_2'$, which can be separated from $R_1$ by a finite distance, and it acts trivially on any additive operator in between. This is the counterpart in the net of algebras of the deformability of topological operators.

Example (B) makes this concrete. Take for $R_1$ two balls and for $R_2$ two larger balls that contain them (figure \ref{fig:transp}(a)). A charge-anticharge pair of the small balls is also an order parameter of the large ones, and a twist on a shell around the large ball acts on it exactly as a twist on a shell that hugs the small ball: the twist can be moved away from the charges it measures, as long as it does not cross them.

\subsection{The converse, and the failure of transportability}\label{SecVconv}

The previous theorem has a converse. This shows that transportability is not just a sufficient technical condition, but the precise condition for the maps to be topological.

\begin{theorem}\label{thmconv}
Transportability is equivalent to the injectivity of the restriction maps of the region and of its complement. Precisely, assuming strong additivity and finite index:

\noindent (a) The restriction ${\rm res}$ is injective if and only if $\hat{\cal A}(R_2)=\hat{\cal A}(R_1)\vee{\cal A}(D)$. 

\noindent (b) The restriction ${\rm res}'$ of the complementary regions is injective if and only if $\hat{\cal A}(R_1')=\hat{\cal A}(R_2')\vee{\cal A}(D)$.

\noindent (c) $R_1\subset R_2$ are transportable if and only if both restriction maps are injective, and in that case both are bijective.
\end{theorem}
\begin{proof}
For (a), one direction was explained above. For the other, the algebra $\tilde{\cal M}\equiv\hat{\cal A}(R_1)\vee{\cal A}(D)$ is intermediate, ${\cal A}(R_2)\subset\tilde{\cal M}\subset\hat{\cal A}(R_2)$. For an irreducible inclusion of finite index there is a conditional expectation $\varepsilon_{\tilde{\cal M}}$ from $\hat{\cal A}(R_2)$ onto any intermediate algebra (\cite{Izumi:1998}; \cite{bischoff2015tensor}, section 4.4). It is a topological map of $R_2$ that restricts to the identity in $\hat{\cal A}(R_1)$. If $\tilde{\cal M}\neq\hat{\cal A}(R_2)$ it is different from the identity map, which has the same restriction, and ${\rm res}$ is not injective. (b) is (a) for $R_2'\subset R_1'$, and (c) follows from (a), (b) and Theorem \ref{thmtransp}.
\end{proof}

We can also describe what happens when transportability fails. The topological maps of $R_2$ always map the intermediate algebra $\tilde{\cal M}=\hat{\cal A}(R_1)\vee{\cal A}(D)$ into itself (they leave it invariant as a subalgebra, although in general they do not act trivially on it), and two of them have the same restriction to $R_1$ if and only if they coincide on $\tilde{\cal M}$. Indeed, since $\hat{\cal A}(R_1)$ and ${\cal A}(D)$ commute, the products $\hat a\,a$ with $\hat a\in\hat{\cal A}(R_1)$ and $a\in{\cal A}(D)$ span a weakly dense subalgebra of $\tilde{\cal M}$, and $\Phi(\hat a\,a)=\Phi(\hat a)\,a\in\tilde{\cal M}$ by the bimodule property and Lemma \ref{lemres}. Since $\Phi$ is normal (it has the spatial form \req{spatial}), $\Phi(\tilde{\cal M})\subset\tilde{\cal M}$; and two maps with the same restriction coincide on the products $\hat a\,a$, hence on $\tilde{\cal M}$. The maps that act trivially on $\tilde{\cal M}$ form a convex set ${\cal L}$, closed under composition and containing $\varepsilon_{\tilde{\cal M}}$, and ${\rm res}(\Phi\circ\Psi)={\rm res}(\Phi)$ for $\Psi\in{\cal L}$.

This is analogous to the Galois correspondence between intermediate algebras and subhypergroups of \cite{Bischoff:2016jmy} (Proposition 4.13, for $\gamma$ without multiplicities) and \cite{Bischoff:2021snn} (Theorem 5.2, for discrete local subfactors), in which an intermediate algebra corresponds to the extremal maps that act trivially on it. Then \emph{the failure of transportability is itself measured by topological maps}: these are the symmetries of the larger region that are invisible from the smaller one, and the same holds for ${\rm res}'$, with $R_1'$ as the larger region. By section \ref{SecIVtwo} they are implemented by non-local operators of the complement.

An instance of this structure was found in \cite{Casini:2025lfn} (Proposition 22), for theories without HDV in regions formed by balls and with the further assumptions made there: when $R_2$ is obtained from $R_1$ by gluing two disks of its boundary with a tube $D$, one has $\hat{\cal A}(R_1)\vee{\cal A}(D)=\varepsilon_S(\hat{\cal A}(R_2))$, where $\varepsilon_S$ is the average over the abelian group of invertible non-local operators of a loop $S\subset R_2'$ surrounding the tube. In our language, $\varepsilon_S=\varepsilon_{\tilde{\cal M}}$ is a topological map of $R_2$ whose Kraus operators are the non-local operators of $S$. The loop $S$ is contractible in the complement of $R_1$, where these operators are additive \cite{Casini:2025lfn}, and the corresponding maps act trivially on $\hat{\cal A}(R_1)$. Changes of topology are then accompanied by the appearance or disappearance of topological maps, in a way controlled by the HDV of the regions involved.

There is a similar statement for the image of the restriction: every map in the image of ${\rm res}$ acts trivially on ${\cal A}(R_2)\cap({\cal A}(D))'$, so surjectivity of ${\rm res}$ implies ${\cal A}(R_2)\cap({\cal A}(D))'={\cal A}(R_1)$, which is the second condition in \req{transp} written in terms of commutants. Whether the converse holds is an open question.

\section{Discussion and the generalized Landau paradigm}\label{SecVI}

We have described the three faces of symmetry starting from the one that requires no input beyond the net of algebras itself, the violation of Haag duality. Let us summarize the picture that emerges. A region $R$ with a HDV has non-local operators, and so does its complement $R'$. With the assumptions of this paper the two inclusions are irreducible subfactors of finite index, and each of them is completely described by a Q-system, or equivalently by a finite set of charged isometries with their OPE: the order parameters $\psi_r^i$ of $R$ and the disorder parameters $\tau_\alpha^j$ of $R'$. Each of these two sets of operators plays two roles at the same time,
\bea
\psi_r^i\in\hat{\cal A}(R)&:&\quad \textrm{creates the sector}\;\rho_r\;\textrm{of}\;{\cal A}(R)\,,\quad\;\; \textrm{implements the map}\;\psi_r^{i\,\dagger}\,(\cdot)\,\psi_r^i\;\textrm{of}\;R'\,,\nonumber\\
\tau_\alpha^j\in\hat{\cal A}(R')&:&\quad \textrm{creates the sector}\;\rho'_\alpha\;\textrm{of}\;{\cal A}(R')\,,\quad \textrm{implements the map}\;\tau_\alpha^{j\,\dagger}\,(\cdot)\,\tau_\alpha^j\;\textrm{of}\;R\,.\nonumber
\eea
The sectors generate the generalized DHR categories $\gen\rho$ and $\gen{\rho'}$, whose fusion rules and $F$ matrices are determined by the order parameters, and are tied to their OPE by the bootstrap equation. The maps are the extremal topological maps, and all topological maps are of this form. Their dilations generate the canonical symmetry categories, which are the same categories read in the complementary region, $\Sym_R\simeq\gen{\rho'}^{\,\opp}$ and $\Sym_{R'}\simeq\gen\rho^{\,\opp}$, and the categories of the two regions are Morita dual to each other. Thus \emph{an order parameter of $R$, a generalized DHR sector of $R$, and a topological map of $R'$ are three manifestations of the same object}. With respect to the standard lore the structure gets doubled: the usual order parameter generates a symmetry under which the disorder parameter is charged, and the usual disorder parameter generates its own superselection sectors. The braiding is not contained in the HDV of a single region. It is carried by the HDV of the other regions, those with more components. Finally, the transportability of the non-local operators makes these structures depend only on the topology of the region, and it is equivalent to the maps being topological.

\medskip

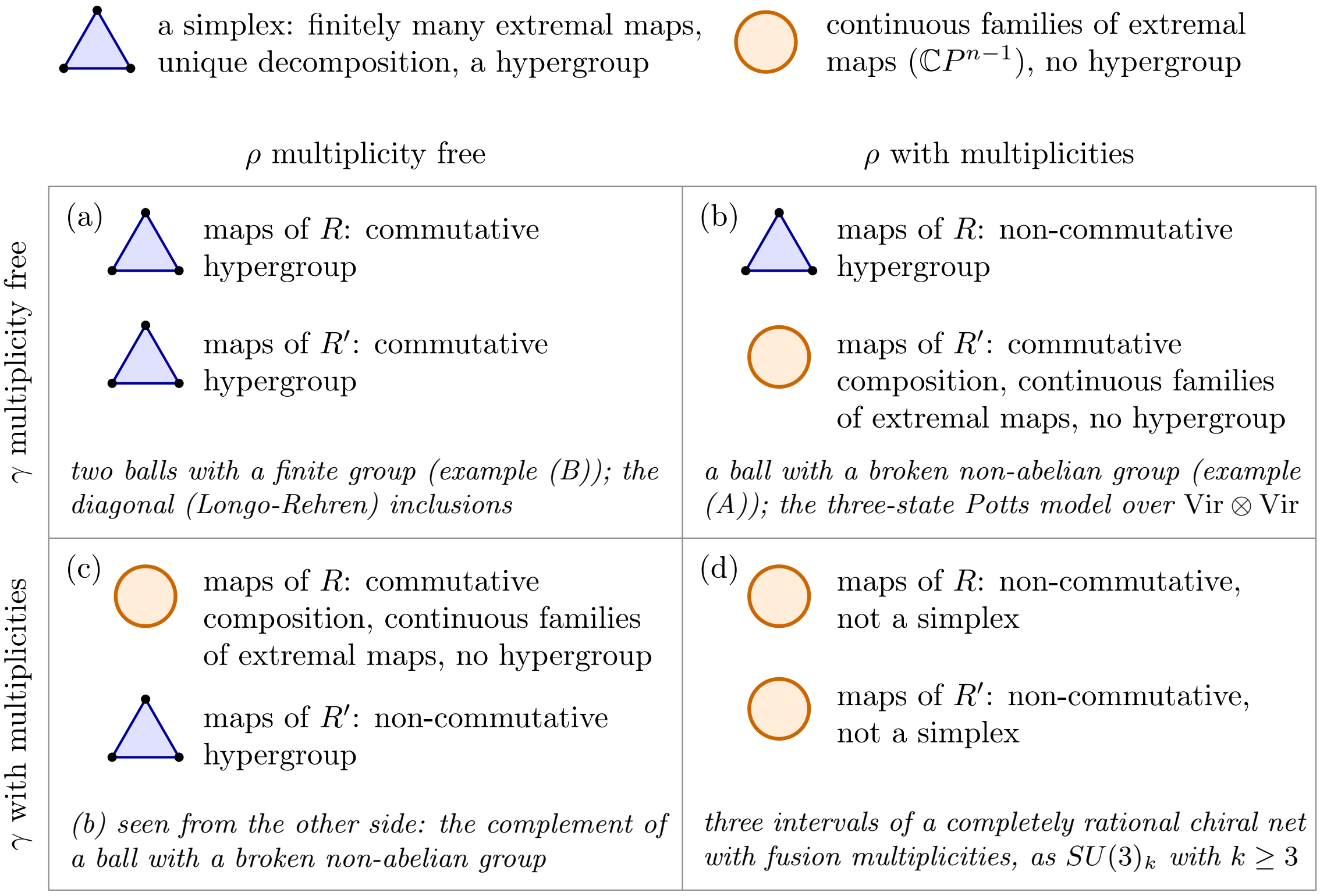
\begin{figure}[t]
\centering
\begin{tikzpicture}[>=stealth,every node/.style={font=\small}]
\pic at (0.55,1.6) {figsimplex};
\node[anchor=west,align=left] at (1.1,1.6) {a simplex: finitely many extremal maps,\\ unique decomposition, a hypergroup};
\pic at (8.15,1.6) {figdisk};
\node[anchor=west,align=left] at (8.7,1.6) {continuous families of extremal\\ maps ($\mathbb{C}P^{n-1}$), no hypergroup};
\node at (3.6,0.35) {$\rho$ multiplicity free};
\node at (10.8,0.35) {$\rho$ with multiplicities};
\node[rotate=90] at (-0.35,-2.0) {$\gamma$ multiplicity free};
\node[rotate=90] at (-0.35,-6.0) {$\gamma$ with multiplicities};
\draw[black!45] (0,0) rectangle (14.4,-8);
\draw[black!45] (7.2,0) -- (7.2,-8);
\draw[black!45] (0,-4) -- (14.4,-4);
\node[anchor=north west] at (0.05,-0.05) {(a)};
\pic at (1.1,-0.7) {figsimplex};
\node[anchor=north west,text width=5.25cm,align=flush left] at (1.62,-0.22) {maps of $R$: commutative hypergroup};
\pic at (1.1,-1.98) {figsimplex};
\node[anchor=north west,text width=5.25cm,align=flush left] at (1.62,-1.5) {maps of $R'$: commutative hypergroup};
\node[anchor=south west,text width=6.85cm,align=flush left,font=\footnotesize\itshape] at (0.1,-3.93) {two balls with a finite group (example (B)); the diagonal (Longo-Rehren) inclusions};
\node[anchor=north west] at (7.25,-0.05) {(b)};
\pic at (8.3,-0.7) {figsimplex};
\node[anchor=north west,text width=5.25cm,align=flush left] at (8.82,-0.22) {maps of $R$: non-commutative hypergroup};
\pic at (8.3,-1.98) {figdisk};
\node[anchor=north west,text width=5.25cm,align=flush left] at (8.82,-1.5) {maps of $R'$: commutative composition, continuous families of extremal maps, no hypergroup};
\node[anchor=south west,text width=6.85cm,align=flush left,font=\footnotesize\itshape] at (7.3,-3.93) {a ball with a broken non-abelian group (example (A)); the three-state Potts model over ${\rm Vir}\otimes{\rm Vir}$};
\node[anchor=north west] at (0.05,-4.05) {(c)};
\pic at (1.1,-4.7) {figdisk};
\node[anchor=north west,text width=5.25cm,align=flush left] at (1.62,-4.22) {maps of $R$: commutative composition, continuous families of extremal maps, no hypergroup};
\pic at (1.1,-6.23) {figsimplex};
\node[anchor=north west,text width=5.25cm,align=flush left] at (1.62,-5.75) {maps of $R'$: non-commutative hypergroup};
\node[anchor=south west,text width=6.85cm,align=flush left,font=\footnotesize\itshape] at (0.1,-7.93) {(b) seen from the other side: the complement of a ball with a broken non-abelian group};
\node[anchor=north west] at (7.25,-4.05) {(d)};
\pic at (8.3,-4.7) {figdisk};
\node[anchor=north west,text width=5.25cm,align=flush left] at (8.82,-4.22) {maps of $R$: non-commutative, not~a~simplex};
\pic at (8.3,-5.98) {figdisk};
\node[anchor=north west,text width=5.25cm,align=flush left] at (8.82,-5.5) {maps of $R'$: non-commutative, not~a~simplex};
\node[anchor=south west,text width=6.85cm,align=flush left,font=\footnotesize\itshape] at (7.3,-7.93) {three intervals of a completely rational chiral net with fusion multiplicities, as $SU(3)_k$ with $k\geq3$};
\end{tikzpicture}
\caption{The road map: the topological maps of the two sides of a Haag duality violation, according to the multiplicities of $\rho$ and $\gamma$. A triangle is a simplex, a hypergroup; a disk has continuous families of extremal maps. Examples in italics.}
\label{fig:roadmap}
\end{figure}

\noindent\textbf{The doubling of the structure of topological maps.} At the level of the maps the doubling has a precise content, which gives a road map of the possible situations. Every HDV carries two structures of topological maps, one on each side: the maps of $R$, in which the disorder parameters $\tau_\alpha^j$ (the twists, in the examples with a group) act on the order parameters, and the maps of $R'$, in which the order parameters $\psi_r^i$ act on the disorder parameters. The multiplicities of $\rho$ and $\gamma$ are exchanged between the two sides (section \ref{SecIVext}). Applying Corollary \ref{corcomm} to both inclusions we get the four cases of figure \ref{fig:roadmap}, where a hypergroup means that the extremal maps are the finitely many vertices of a simplex. In each case the figure gives the convex sets of the maps of $R$ and of $R'$, whether their composition is commutative, and the examples discussed below. Two hypergroups, one for $R$ and one for $R'$, are found only in case (a). In general one of the sides has continuous families of extremal maps: for each sector with multiplicity $n$, a projective space $\mathbb{C}P^{n-1}$ of compressions by the superpositions $\sum_i\xi_i\,\psi_r^i$ of its $n$ degenerate order parameters (Corollary \ref{corext} and Proposition \ref{propkraus} applied to $R'$, the Kraus operator being linear in $W\dg$). On that side the category of dilations is still the full symmetry category of Theorem \ref{thmcentral}, but its visible sectors are no longer in one to one correspondence with the extremal maps; the decomposition of $\varepsilon$ into extremal maps holds for any basis of the multiplicity spaces.

All four cases occur in relativistic QFT:

\emph{Case (a):} two balls with a finite group (example (B)), where the hypergroups are those of the conjugacy classes and of the characters, and the diagonal (Longo-Rehren) inclusions.

\emph{Case (b):} the prototype is a group. When ${\cal A}(R)$ is the fixed point algebra of a finite non-abelian group $G$, as for a ball in a phase with spontaneous symmetry breaking (example (A) with $G$ non-abelian), the twists act on the charged fields as $G$ itself, a non-commutative group of extremal maps. The charged fields of a representation of dimension $d_r$ come in $d_r$ copies, and they act on the twists through extremal maps labelled by $\mathbb{C}P^{d_r-1}$, with commutative composition; averaged, they compose with the normalized fusion rules $N_{rs}^t\,d_t/(d_rd_s)$ of the representations of $G$. The same is expected for compact Lie groups, outside the finite index setting of this paper.

An instance that is not a group, which will be worked out elsewhere, is the three-state Potts model as an extension of ${\rm Vir}\otimes{\rm Vir}$, with a non-diagonal modular invariant; here the inclusion is an extension of nets, as for the Verlinde lines. The maps generated by the disorder parameters form a non-commutative hypergroup with $16$ extremal maps, the $S_3$ symmetry, the lines of Kramers-Wannier type, a line of Fibonacci type and their products, which is non-commutative only through $S_3$; the order parameters act on the disorder parameters commutatively, with $8$ isolated extremal maps and two spheres $\mathbb{C}P^1$ coming from the two pairs of degenerate fields. Keeping fixed $W_3\otimes W_3$ instead, the structure is diagonal and falls in case (a): the symmetry depends on the subalgebra that is declared neutral.

\emph{Case (c):} the same pairs seen from the other side (example (A) for $B'$), as the complement of a ball with a spontaneously broken non-abelian symmetry.

\emph{Case (d):} multiplicities on both sides need a region whose complement has the same shape and sectors that fuse in more than one way. An example is three intervals of a completely rational chiral net. The products $\rho_i\otimes\rho_j\otimes\rho_k$ of sectors localized in the three intervals appear in $\rho$ with multiplicity $N_{ijk}=\dim\Hom(\id,\rho_i\rho_j\rho_k)$, because the intertwiners between the identity and $\rho_i\rho_j\rho_k$ commute with the algebra of the complement, and are then charged intertwiners in the maximal algebra (Proposition \ref{propvisible}); they exhaust $\rho$, since $\sum N_{ijk}\,d_id_jd_k=(\sum_id_i^2)^2$ is the index of the inclusion \cite{Kawahigashi:1999jz}. The complement of three intervals in the circle is again three intervals, so $\gamma$ has multiplicities too. This needs fusion multiplicities, $N_{ijk}=N_{ij}^{\bar k}>1$: for the Ising, Fibonacci, $SU(2)_k$ or Virasoro minimal model categories three intervals are in case (a), and for $SU(3)_k$ with $k\geq3$, where the product of the adjoint sector with itself contains it twice, in case (d).

Then, in general, the doubled object is a pair formed by a symmetry category, a Q-system and a convex set of maps, one for each side. It reduces to a pair of hypergroups only in the multiplicity free case, or after averaging, with loss of information.

\medskip

\noindent\textbf{The generalized Landau paradigm.} In Landau's theory \cite{Landau:1937obd} a phase is characterized by a symmetry and an order parameter, and the generalized Landau paradigm \cite{McGreevy:2022oyu} extends this idea to generalized symmetries \cite{Gaiotto:2014kfa}. In all known examples the two structures appear together, but they are not intrinsically paired: they are postulated together, and nothing in the framework forces one from the other. In principle one could envisage an order parameter without a symmetry. Our results show that, when order parameters appear as Haag duality violations, this is not possible. \emph{Order parameters imply symmetry}: the existence of an order parameter, namely of a non-local operator of a region $R$, implies a generalized symmetry, the topological maps that it generates in the complementary region $R'$ (Theorem \ref{thmtwo} applied to $R'$, section \ref{SecIVtwo}). And an order parameter is necessarily charged under a symmetry, the topological maps of $R$ generated by the disorder parameters of $R'$, which necessarily exist if the order does and whose average, the conditional expectation, annihilates it. Conversely, every topological map other than the identity is implemented by non-local operators (Theorem \ref{thmtwo}), so there is no symmetry of this kind without order parameters either. For this pairing to hold the structure has to be doubled: each HDV carries two symmetries, one on each side, each generated by the non-local operators of the other side and acting on the order parameters of its own. To our knowledge this doubling has not been described before, although it was already heuristically envisioned in \cite{Casini:2021zgr} from the structure of HDV,  and it is the structure organized by the road map above.

The usual logic is thus inverted, in line with \cite{Casini:2020rgj,Casini:2021zgr,Casini:2025lfn}: instead of a symmetry given first, as topological operators with an abstract category attached, and of order parameters defined as the operators charged under it, the primary notion is the order parameter, and the sectors, the symmetries and their charges all come from the algebra of the order parameters. Finally, the vacuum need not be invariant: for a genuine HDV it is never invariant under the conditional expectation. This is what the entropic order parameters of \cite{Casini:2020rgj} measure, through the relative entropy between the vacuum and its symmetrized version, and they satisfy a certainty relation between complementary regions \cite{Magan:2020ake,Casini:2020rgj}.

We also remark that three notions that are often identified have to be kept apart: the symmetry category; the composition of the symmetry operations, a convex structure whose coefficients are probabilities, not determined by the fusion rules; and the OPE of the disorder parameters that implement the symmetry, whose coefficients are operators. They are tied together by the Q-system, and only for groups do they collapse into a single object. Non-invertible symmetries appear here as quantum channels implemented by isometries, $\tau\dg(\cdot)\,\tau$, in agreement with the lattice analysis of \cite{seifnashri2026noninvertiblequantumcellularautomata}, with the addition of the maps generated by the charges $\psi\dg(\cdot)\,\psi$.

In the generalized symmetry literature, finite symmetries are assumed to form unitary fusion categories \cite{McGreevy:2022oyu,Schafer-Nameki:2023jdn,Brennan:2023mmt,Bhardwaj:2023kri,Shao:2023gho,Costa:2024wks}. Here the symmetry categories of a HDV are derived: they are rigid C$^*$-tensor categories, unitary fusion categories when they have finitely many sectors, in agreement with that assumption. In addition, each of them comes with a Q-system and is the Morita dual of a generalized DHR category, that of the same region, and the opposite of the generalized DHR category of the complementary region (Theorem \ref{thmcentral}). This is a constraint that is not part of the abstract definition.

\medskip

\noindent\textbf{Generalizations.} We have worked with irreducible inclusions of finite index. Without strong additivity the inclusion ${\cal A}(R)\subset\hat{\cal A}(R)$ can have a non-trivial relative commutant; the reducible case decomposes into irreducible inclusions, and, following \cite{giorlongo}, we expect the natural language to be that of 2-C$^*$-categories with finite dimensional centers. For infinite index, a large part of the theory of topological maps is available for discrete inclusions, such as those associated with compact groups \cite{Bischoff:2021snn,Bischoff:2022fxf}, and we expect the commutant correspondence and Theorem \ref{thmcentral} to hold with minor changes. Non-compact cases are different: in the free Maxwell field the non-local operators of a ring are the Wilson and 't Hooft loops with continuous charges \cite{Casini:2020rgj}, there is no conditional expectation, and the Q-system has to be replaced by a structure based on operator valued weights. Finally, the HDV, the topological maps and the spatial forms, $\tau\dg(\cdot)\,\tau$ and $\psi\dg(\cdot)\,\psi$, make sense for lattice systems, where related structures have recently been studied \cite{seifnashri2026noninvertiblequantumcellularautomata,Evans:2025msy,Shao:2025mfj}; there the description of sectors by endomorphisms must be replaced by bimodules.

\section*{Acknowledgements} 
I am indebted to Horacio Casini for many discussions and for his comments on the manuscript. I also specially thank Luca Giorgetti and Roberto Longo for insightful discussions on subfactor theory and bimodule maps. Finally, I wish to thank Philip C. Argyres, Valentin Benedetti, Sebastiano Carpi, Davide Gaiotto, Jaume Gomis, Stefan Hollands, Marina Huerta, Yasuyuki Kawahigashi, Leandro Martinek, Diego Pontello, and Feng Xu for discussions on these and related topics. This work is supported by a Ramón y Cajal fellowship from the Spanish Ministry of Science. In the first stages of this project, this work was supported by Conicet, Argentina. This work has made use of AI assistance (Claude, Anthropic) for checking calculations, literature search, drafting and typesetting.

\bibliographystyle{utphys}
\bibliography{EE}

@article{Muger:2003,
  author  = "M{\"u}ger, Michael",
  title   = "{From subfactors to categories and topology I: Frobenius algebras in and Morita equivalence of tensor categories}",
  journal = "J. Pure Appl. Algebra",
  volume  = "180",
  pages   = "81--157",
  year    = "2003",
  eprint  = "math/0111204",
  archivePrefix = "arXiv"
}

@book{TakesakiI,
  author    = "Takesaki, Masamichi",
  title     = "{Theory of Operator Algebras I}",
  publisher = "Springer",
  year      = "1979"
}

@article{Stinespring:1955,
  author  = "Stinespring, W. Forrest",
  title   = "{Positive functions on $C^*$-algebras}",
  journal = "Proc. Amer. Math. Soc.",
  volume  = "6",
  pages   = "211--216",
  year    = "1955"
}

@article{Arveson:1969,
  author  = "Arveson, William B.",
  title   = "{Subalgebras of $C^*$-algebras}",
  journal = "Acta Math.",
  volume  = "123",
  pages   = "141--224",
  year    = "1969"
}

@article{Longo:1990II,
  author  = "Longo, Roberto",
  title   = "{Index of subfactors and statistics of quantum fields. II. Correspondences, braid group statistics and Jones polynomial}",
  journal = "Commun. Math. Phys.",
  volume  = "130",
  pages   = "285--309",
  year    = "1990"
}

@article{araki1964neumann,
  title={Von Neumann algebras of local observables for free scalar field},
  author={Araki, Huzihiro},
  journal={Journal of Mathematical Physics},
  volume={5},
  number={1},
  pages={1--13},
  year={1964},
  publisher={American Institute of Physics}
}

@article{araki1963lattice,
  title={A lattice of von Neumann algebras associated with the quantum theory of a free Bose field},
  author={Araki, Huzihiro},
  journal={Journal of Mathematical Physics},
  volume={4},
  number={11},
  pages={1343--1362},
  year={1963},
  publisher={American Institute of Physics}
}

@article{doplicher1990there,
  title={Why there is a field algebra with a compact gauge group describing the superselection structure in particle physics},
  author={Doplicher, Sergio and Roberts, John E},
  journal={Communications in Mathematical Physics},
  volume={131},
  number={1},
  pages={51--107},
  year={1990},
  publisher={Springer}
}

@article{Casini:2021zgr,
    author = "Casini, Horacio and Magan, Javier M.",
    title = "{On completeness and generalized symmetries in quantum field theory}",
    eprint = "2110.11358",
    archivePrefix = "arXiv",
    primaryClass = "hep-th",
    doi = "10.1142/S0217732321300251",
    journal = "Mod. Phys. Lett. A",
    volume = "36",
    number = "36",
    pages = "2130025",
    year = "2021"
}

@article{Chang:2018iay,
    author = "Chang, Chi-Ming and Lin, Ying-Hsuan and Shao, Shu-Heng and Wang, Yifan and Yin, Xi",
    title = "{Topological Defect Lines and Renormalization Group Flows in Two Dimensions}",
    eprint = "1802.04445",
    archivePrefix = "arXiv",
    primaryClass = "hep-th",
    reportNumber = "CALT-TH-2017-067, CALT-TH 2017-067, PUPT-2546",
    doi = "10.1007/JHEP01(2019)026",
    journal = "JHEP",
    volume = "01",
    pages = "026",
    year = "2019"
}

@article{Magan:2020ake,
    author = "Magan, Javier M. and Pontello, Diego",
    title = "{Quantum Complementarity through Entropic Certainty Principles}",
    eprint = "2005.01760",
    archivePrefix = "arXiv",
    primaryClass = "hep-th",
    doi = "10.1103/PhysRevA.103.012211",
    journal = "Phys. Rev. A",
    volume = "103",
    number = "1",
    pages = "012211",
    year = "2021"
}

@article{Casini:2020rgj,
    author = "Casini, Horacio and Huerta, Marina and Magan, Javier M. and Pontello, Diego",
    title = "{Entropic order parameters for the phases of QFT}",
    eprint = "2008.11748",
    archivePrefix = "arXiv",
    primaryClass = "hep-th",
    doi = "10.1007/JHEP04(2021)277",
    journal = "JHEP",
    volume = "04",
    pages = "277",
    year = "2021"
}

@article{Evans:2025msy,
    author = "Evans, David E. and Jones, Corey",
    title = "{An operator algebraic approach to fusion category symmetry on the lattice}",
    eprint = "2507.05185",
    archivePrefix = "arXiv",
    primaryClass = "math-ph",
    month = "7",
    year = "2025"
}

@article{Gaiotto:2014kfa,
    author = "Gaiotto, Davide and Kapustin, Anton and Seiberg, Nathan and Willett, Brian",
    title = "{Generalized Global Symmetries}",
    eprint = "1412.5148",
    archivePrefix = "arXiv",
    primaryClass = "hep-th",
    doi = "10.1007/JHEP02(2015)172",
    journal = "JHEP",
    volume = "02",
    pages = "172",
    year = "2015"
}

@article{brunetti1993,
author = "Brunetti, R. and Guido, D. and Longo, R.",
fjournal = "Communications in Mathematical Physics",
journal = "Comm. Math. Phys.",
number = "1",
pages = "201--219",
publisher = "Springer",
title = "Modular structure and duality in conformal quantum field theory",
url = "https://projecteuclid.org:443/euclid.cmp/1104253522",
volume = "156",
year = "1993"
}

@article{Casini:2019kex,
    author = "Casini, Horacio and Huerta, Marina and Magán, Javier M. and Pontello, Diego",
    title = "{Entanglement entropy and superselection sectors. Part I. Global symmetries}",
    eprint = "1905.10487",
    archivePrefix = "arXiv",
    primaryClass = "hep-th",
    doi = "10.1007/JHEP02(2020)014",
    journal = "JHEP",
    volume = "02",
    pages = "014",
    year = "2020"
}

@book{bischoff2015tensor,
  title={Tensor categories and endomorphisms of von neumann algebras: with applications to quantum field theory},
  author={Bischoff, Marcel and Kawahigashi, Yasuyuki and Longo, Roberto and Rehren, Karl-Henning},
  isbn={9780691088662},
  lccn={2001027847},
  series={Springer Series in Mathematical Physics},
  url={https://www.springer.com/gp/book/9783540566236},
  year={2015},
  volume={3},
  publisher={Springer}
}

@article{Bischoff:2016jmy,
    author = "Bischoff, Marcel",
    title = "{Generalized Orbifold Construction for Conformal Nets}",
    eprint = "1608.00253",
    archivePrefix = "arXiv",
    primaryClass = "math-ph",
    doi = "10.1142/S0129055X17500027",
    journal = "Rev. Math. Phys.",
    volume = "29",
    number = "01",
    pages = "1750002",
    year = "2016"
}

@article{Bischoff:2020iac,
    author = "Bischoff, Marcel and Del Vecchio, Simone and Giorgetti, Luca",
    title = "{Compact hypergroups from discrete subfactors}",
    eprint = "2007.12384",
    archivePrefix = "arXiv",
    primaryClass = "math.OA",
    doi = "10.1016/j.jfa.2021.109004",
    journal = "J. Funct. Anal.",
    volume = "281",
    pages = "109004",
    year = "2021"
}

@article{Bischoff:2021snn,
    author = "Bischoff, Marcel and Del Vecchio, Simone and Giorgetti, Luca",
    title = "{Galois Correspondence and Fourier Analysis on Local Discrete Subfactors}",
    eprint = "2107.09345",
    archivePrefix = "arXiv",
    primaryClass = "math.OA",
    doi = "10.1007/s00023-022-01154-4",
    journal = "Annales Henri Poincare",
    volume = "23",
    number = "8",
    pages = "2979--3020",
    year = "2022"
}

@article{Bischoff:2022fxf,
    author = "Bischoff, Marcel and Del Vecchio, Simone and Giorgetti, Luca",
    title = "{Quantum operations on conformal nets}",
    eprint = "2204.14105",
    archivePrefix = "arXiv",
    primaryClass = "math.OA",
    doi = "10.1142/S0129055X23500071",
    journal = "Rev. Math. Phys.",
    volume = "35",
    number = "04",
    pages = "2350007",
    year = "2023"
}

@article{Witten:2018lha,
      author         = "Witten, Edward",
      title          = "{APS Medal for Exceptional Achievement in Research:
                        Invited article on entanglement properties of quantum
                        field theory}",
      journal        = "Rev. Mod. Phys.",
      volume         = "90",
      year           = "2018",
      number         = "4",
      pages          = "045003",
      doi            = "10.1103/RevModPhys.90.045003",
      eprint         = "1803.04993",
      archivePrefix  = "arXiv",
      primaryClass   = "hep-th",
      SLACcitation   = "%%CITATION = ARXIV:1803.04993;%%"
}

@article{CONNES1980153,
title = {On the spatial theory of von Neumann algebras},
journal = {Journal of Functional Analysis},
volume = {35},
number = {2},
pages = {153-164},
year = {1980},
issn = {0022-1236},
doi = {https://doi.org/10.1016/0022-1236(80)90002-6},
url = {https://www.sciencedirect.com/science/article/pii/0022123680900026},
author = {A. Connes},
}

@article{KOSAKI1986123,
  title={Extension of Jones' theory on index to arbitrary factors},
  author={Hideki Kosaki},
  journal={Journal of Functional Analysis},
  year={1986},
  volume={66},
  pages={123-140},
  url={https://api.semanticscholar.org/CorpusID:120140131}
}

@inproceedings{giorlongo,
      author         = "Giorgetti, Luca and Longo, Roberto",
      title          = "{Minimal Index and Dimension for 2-C*-Categories with Finite-Dimensional Centers}",
      journal = "{Communications in Mathematical Physics}",
      year           = "2019",
      volume = "370",
      number = "2",
      pages = "719-757",
}

@article{Longo:1979dw,
    author = "Longo, R.",
    title = "{Notes on algebraic invariants for noncommutative dynamical systems}",
    doi = "10.1007/BF01197443",
    journal = "Commun. Math. Phys.",
    volume = "69",
    pages = "195--207",
    year = "1979"
}

@article{Jones1983,
author = {Jones, V.F.R.},
journal = {Inventiones mathematicae},
pages = {1-26},
title = {Index for Subfactors.},
url = {http://eudml.org/doc/143011},
volume = {72},
year = {1983},
}

@article{Longo:1994xe,
      author         = "Longo, R. and Rehren, Karl-Henning",
      title          = "{Nets of subfactors}",
      journal        = "Rev. Math. Phys.",
      volume         = "7",
      year           = "1995",
      pages          = "567-598",
      doi            = "10.1142/S0129055X95000232",
      eprint         = "hep-th/9411077",
      archivePrefix  = "arXiv",
      primaryClass   = "hep-th",
      reportNumber   = "DESY-94-205",
      SLACcitation   = "%%CITATION = HEP-TH/9411077;%%"
}

@article{Longo:1989tt,
      author         = "Longo, R.",
      title          = "{Index of subfactors and statistics of quantum fields.
                        I}",
      journal        = "Commun. Math. Phys.",
      volume         = "126",
      year           = "1989",
      pages          = "217-247",
      doi            = "10.1007/BF02125124",
      SLACcitation   = "%%CITATION = CMPHA,126,217;%%"
}

@article{buchholz1987universal,
  title={The universal structure of local algebras},
  author={Buchholz, Detlev and D'Antoni, Claudio and Fredenhagen, Klaus},
  journal={Communications in Mathematical Physics},
  volume={111},
  number={1},
  pages={123--135},
  year={1987},
  publisher={Springer}
}

@article{McGreevy:2022oyu,
    author = "McGreevy, John",
    title = "{Generalized Symmetries in Condensed Matter}",
    eprint = "2204.03045",
    archivePrefix = "arXiv",
    primaryClass = "cond-mat.str-el",
    doi = "10.1146/annurev-conmatphys-040721-021029",
    journal = "Ann. Rev. Condensed Matter Phys.",
    volume = "14",
    pages = "57--82",
    year = "2023"
}

@article{Schafer-Nameki:2023jdn,
    author = "Schafer-Nameki, Sakura",
    title = "{ICTP lectures on (non-)invertible generalized symmetries}",
    eprint = "2305.18296",
    archivePrefix = "arXiv",
    primaryClass = "hep-th",
    doi = "10.1016/j.physrep.2024.01.007",
    journal = "Phys. Rept.",
    volume = "1063",
    pages = "1--55",
    year = "2024"
}

@article{Brennan:2023mmt,
    author = "Brennan, T. Daniel and Hong, Sungwoo",
    title = "{Introduction to Generalized Global Symmetries in QFT and Particle Physics}",
    eprint = "2306.00912",
    archivePrefix = "arXiv",
    primaryClass = "hep-ph",
    month = "6",
    year = "2023"
}

@article{Bhardwaj:2023kri,
    author = "Bhardwaj, Lakshya and Bottini, Lea E. and Fraser-Taliente, Ludovic and Gladden, Liam and Gould, Dewi S. W. and Platschorre, Arthur and Tillim, Hannah",
    title = "{Lectures on generalized symmetries}",
    eprint = "2307.07547",
    archivePrefix = "arXiv",
    primaryClass = "hep-th",
    doi = "10.1016/j.physrep.2023.11.002",
    journal = "Phys. Rept.",
    volume = "1051",
    pages = "1--87",
    year = "2024"
}

@inproceedings{Shao:2023gho,
    author = "Shao, Shu-Heng",
    title = "{What's Done Cannot Be Undone: TASI Lectures on Non-Invertible Symmetries}",
    booktitle = "{Theoretical Advanced Study Institute in Elementary Particle Physics 2023}: {Aspects of Symmetry}",
    eprint = "2308.00747",
    archivePrefix = "arXiv",
    primaryClass = "hep-th",
    reportNumber = "YITP-SB-2023-19",
    month = "8",
    year = "2023"
}

@misc{ahmad2026facesnoninvertiblesymmetries,
      title={The Many Faces of Non-invertible Symmetries}, 
      author={Shadi Ali Ahmad and Marc S. Klinger and Yifan Wang},
      year={2026},
      eprint={2509.18072},
      archivePrefix={arXiv},
      primaryClass={hep-th},
      url={https://arxiv.org/abs/2509.18072}, 
}

@article{tHooft:1977nqb,
    author = "'t Hooft, Gerard",
    title = "{On the Phase Transition Towards Permanent Quark Confinement}",
    reportNumber = "Print-78-0099 (UTRECHT)",
    doi = "10.1016/0550-3213(78)90153-0",
    journal = "Nucl. Phys. B",
    volume = "138",
    pages = "1--25",
    year = "1978"
}

@misc{seifnashri2026noninvertiblequantumcellularautomata,
      title={Non-Invertible Quantum Cellular Automata I: Microscopic Definition of Non-Invertible Symmetries}, 
      author={Sahand Seifnashri and Shu-Heng Shao},
      year={2026},
      eprint={2611.22928},
      archivePrefix={arXiv},
      primaryClass={cond-mat.str-el},
      url={https://arxiv.org/abs/2611.22928}, 
}

@article{Izumi:1998,
  author  = "Izumi, Masaki and Longo, Roberto and Popa, Sorin",
  title   = "{A Galois correspondence for compact groups of automorphisms of von Neumann algebras with a generalization to Kac algebras}",
  journal = "J. Funct. Anal.",
  volume  = "155",
  pages   = "25--63",
  year    = "1998",
  eprint  = "funct-an/9604004",
  archivePrefix = "arXiv"
}

@inproceedings{Costa:2024wks,
    author = "Costa, Davi and others",
    title = "{Simons Lectures on Categorical Symmetries}",
    eprint = "2411.09082",
    archivePrefix = "arXiv",
    primaryClass = "math-ph",
    month = "11",
    year = "2024"
}

@article{Okada:2024qmk,
    author = "Okada, Masaki and Tachikawa, Yuji",
    title = "{Noninvertible Symmetries Act Locally by Quantum Operations}",
    eprint = "2403.20062",
    archivePrefix = "arXiv",
    primaryClass = "hep-th",
    doi = "10.1103/PhysRevLett.133.191602",
    journal = "Phys. Rev. Lett.",
    volume = "133",
    number = "19",
    pages = "191602",
    year = "2024"
}

@article{Bhardwaj:2017xup,
    author = "Bhardwaj, Lakshya and Tachikawa, Yuji",
    title = "{On finite symmetries and their gauging in two dimensions}",
    eprint = "1704.02330",
    archivePrefix = "arXiv",
    primaryClass = "hep-th",
    reportNumber = "IPMU-17-0049",
    doi = "10.1007/JHEP03(2018)189",
    journal = "JHEP",
    volume = "03",
    pages = "189",
    year = "2018"
}

@article{Cordova:2018cvg,
    author = "C{\'o}rdova, Clay and Dumitrescu, Thomas T. and Intriligator, Kenneth",
    title = "{Exploring 2-Group Global Symmetries}",
    eprint = "1802.04790",
    archivePrefix = "arXiv",
    primaryClass = "hep-th",
    doi = "10.1007/JHEP02(2019)184",
    journal = "JHEP",
    volume = "02",
    pages = "184",
    year = "2019"
}

@article{Benini:2018reh,
    author = "Benini, Francesco and C{\'o}rdova, Clay and Hsin, Po-Shen",
    title = "{On 2-Group Global Symmetries and their Anomalies}",
    eprint = "1803.09336",
    archivePrefix = "arXiv",
    primaryClass = "hep-th",
    reportNumber = "SISSA 10/2018/FISI, SISSA-10-2018-FISI",
    doi = "10.1007/JHEP03(2019)118",
    journal = "JHEP",
    volume = "03",
    pages = "118",
    year = "2019"
}

@article{Molina-Vilaplana:2025vzt,
    author = "Molina-Vilaplana, Javier and Sierra, Germ{\'a}n and Zhang, H. C.",
    title = "{Information Loss in Generalized Symmetry Breaking}",
    eprint = "2509.24625",
    archivePrefix = "arXiv",
    primaryClass = "quant-ph",
    month = "9",
    year = "2025"
}

@article{Casini:2025lfn,
    author = "Casini, Horacio and Magan, Javier M.",
    title = "{A generalization of the DHR theorem for higher form symmetries}",
    eprint = "2511.21810",
    archivePrefix = "arXiv",
    primaryClass = "hep-th",
    month = "11",
    year = "2025"
}

@article{Shao:2025mfj,
    author = "Shao, Shu-Heng and Sorce, Jonathan and Srivastava, Manu",
    title = "{Additivity, Haag duality, and non-invertible symmetries}",
    eprint = "2503.20863",
    archivePrefix = "arXiv",
    primaryClass = "hep-th",
    reportNumber = "MIT-CTP/5853, YITP-SB-2025-06",
    doi = "10.1007/JHEP08(2025)009",
    journal = "JHEP",
    volume = "08",
    pages = "009",
    year = "2025"
}

@article{Bisognano:1975ih,
    author = "Bisognano, J. J and Wichmann, E. H.",
    title = "{On the Duality Condition for a Hermitian Scalar Field}",
    doi = "10.1063/1.522605",
    journal = "J. Math. Phys.",
    volume = "16",
    pages = "985--1007",
    year = "1975"
}

@article{gabbiani1993operator,
  title={Operator algebras and conformal field theory},
  author={Gabbiani, Fabrizio and Fr{\"o}hlich, J{\"u}rg},
  journal={Communications in mathematical physics},
  volume={155},
  number={3},
  pages={569--640},
  year={1993},
  publisher={Springer}
}

@article{Kawahigashi:1999jz,
      author         = "Kawahigashi, Yasuyuki and Longo, Roberto and Muger,
                        Michael",
      title          = "{Multiinterval subfactors and modularity of
                        representations in conformal field theory}",
      journal        = "Commun. Math. Phys.",
      volume         = "219",
      year           = "2001",
      pages          = "631-669",
      doi            = "10.1007/PL00005565",
      eprint         = "math/9903104",
      archivePrefix  = "arXiv",
      primaryClass   = "math-oa",
      SLACcitation   = "%%CITATION = MATH/9903104;%%"
}

@article{Longo:1994zza,
    author = "Longo, Roberto",
    title = "{A duality for Hopf algebras and for subfactors. 1.}",
    doi = "10.1007/BF02100488",
    journal = "Commun. Math. Phys.",
    volume = "159",
    pages = "133--150",
    year = "1994"
}

@book{etingof2016tensor,
  title={Tensor categories},
  author={Etingof, Pavel and Gelaki, Shlomo and Nikshych, Dmitri and Ostrik, Victor},
  isbn={9780691088662},
  lccn={2001027847},
  series={Mathematical Surveys and Monographs},
  url={http://www-math.mit.edu/~etingof/tenscat.pdf},
  volume={205},
  year={2016},
  publisher={American Mathematical Soc}}

@article{PhysRevD.10.2445,
  title = {Confinement of quarks},
  author = {Wilson, Kenneth G.},
  journal = {Phys. Rev. D},
  volume = {10},
  issue = {8},
  pages = {2445--2459},
  numpages = {0},
  year = {1974},
  month = {Oct},
  publisher = {American Physical Society},
  doi = {10.1103/PhysRevD.10.2445},
  url = {https://link.aps.org/doi/10.1103/PhysRevD.10.2445}
}

@article{haag1962postulates,
  title={Postulates of quantum field theory},
  author={Haag, Rudolf and Schroer, Bert},
  journal={Journal of Mathematical Physics},
  volume={3},
  number={2},
  pages={248--256},
  year={1962},
  publisher={AIP Publishing}
}

@article{Doplicher:1971wk,
    author = "Doplicher, Sergio and Haag, Rudolf and Roberts, John E.",
    title = "{Local observables and particle statistics. 1}",
    doi = "10.1007/BF01877742",
    journal = "Commun. Math. Phys.",
    volume = "23",
    pages = "199--230",
    year = "1971"
}

@article{Doplicher:1973at,
      author         = "Doplicher, Sergio and Haag, Rudolf and Roberts, John E.",
      title          = "{Local observables and particle statistics. 2}",
      journal        = "Commun. Math. Phys.",
      volume         = "35",
      year           = "1974",
      pages          = "49-85",
      doi            = "10.1007/BF01646454",
      SLACcitation   = "%%CITATION = CMPHA,35,49;%%"
}

@article{Fredenhagen:1988fj,
    author = "Fredenhagen, K. and Rehren, Karl-Henning and Schroer, B.",
    title = "{Superselection Sectors with Braid Group Statistics and Exchange Algebras. 1. General Theory}",
    reportNumber = "PRINT-89-0027 (BERLIN)",
    doi = "10.1007/BF01217906",
    journal = "Commun. Math. Phys.",
    volume = "125",
    pages = "201",
    year = "1989"
}

@article{Landau:1937obd,
    author = "Landau, L. D.",
    editor = "ter Haar, D.",
    title = "{On the theory of phase transitions}",
    doi = "10.1016/B978-0-08-010586-4.50034-1",
    journal = "Zh. Eksp. Teor. Fiz.",
    volume = "7",
    pages = "19--32",
    year = "1937"
}

@misc{davidovich2013arithmeticmodularcategories,
      title={On Arithmetic Modular Categories}, 
      author={Orit Davidovich and Tobias Hagge and Zhenghan Wang},
      year={2013},
      eprint={1305.2229},
      archivePrefix={arXiv},
      primaryClass={math.QA},
      url={https://arxiv.org/abs/1305.2229}, 
}

\end{document}